\documentclass[a4paper]{aa}

\RequirePackage[utf8]{inputenc}
\RequirePackage[T1]{fontenc}
\usepackage[english]{babel}

\usepackage{amsmath}
\usepackage{amssymb}

\usepackage{multirow}
\usepackage{placeins}
\usepackage{float}

\usepackage{siunitx}

\usepackage{graphicx}
\usepackage[dvipsnames]{xcolor}

\usepackage{url}
\usepackage{xspace}

\usepackage{hyperref}
\hypersetup{colorlinks=true, linktocpage=true, pdfstartpage=3,
            pdfstartview=FitV, breaklinks=true, pdfpagemode=UseNone,
            pageanchor=true, pdfpagemode=UseOutlines, plainpages=false,
            bookmarksnumbered, bookmarksopen=true, bookmarksopenlevel=1,
            hypertexnames=true, pdfhighlight=/O, urlcolor=RoyalBlue,
            linkcolor=RoyalBlue, citecolor=RoyalBlue}

\usepackage{aas_macros}
\bibpunct{(}{)}{;}{a}{,}{,}

\usepackage[nameinlink]{cleveref}

\usepackage{catoptions}

\AtBeginDocument{%
}
\newcommand{\Autoref}[1]{\autoref{#1}}

\newcommand{\numb}[1]{#1}
\newcommand{\skybot}{\texttt{SkyBoT}\xspace}
\newcommand{\sm}{\texttt{SkyMapper}\xspace}
\newcommand{\sdss}{\texttt{SDSS}\xspace}
\newcommand{\dr}{\texttt{DR17}\xspace}
\newcommand{\stripe}{\texttt{Stripe82}\xspace}
\newcommand{\smss}{\texttt{SMSS}\xspace}
\newcommand{\gaia}{\texttt{Gaia}\xspace}
\newcommand{\panstarrs}{\texttt{PanSTARRS}\xspace}
\newcommand{\rocks}{\texttt{rocks}\xspace}
\newcommand{\ssodnet}{\texttt{SsODNet}\xspace}

\newcommand{\filtu}{\ensuremath{u}\xspace}
\newcommand{\filtv}{\ensuremath{v}\xspace}
\newcommand{\filtg}{\ensuremath{g}\xspace}
\newcommand{\filtr}{\ensuremath{r}\xspace}
\newcommand{\filti}{\ensuremath{i}\xspace}
\newcommand{\filtz}{\ensuremath{z}\xspace}

\newcommand{\colorug}{\ensuremath{u}-\ensuremath{g}\xspace}
\newcommand{\colorur}{\ensuremath{u}-\ensuremath{r}\xspace}
\newcommand{\colorui}{\ensuremath{u}-\ensuremath{i}\xspace}
\newcommand{\coloruz}{\ensuremath{u}-\ensuremath{z}\xspace}

\newcommand{\colorgr}{\ensuremath{g}-\ensuremath{r}\xspace}
\newcommand{\colorgi}{\ensuremath{g}-\ensuremath{i}\xspace}
\newcommand{\colorgz}{\ensuremath{g}-\ensuremath{z}\xspace}

\newcommand{\colorri}{\ensuremath{r}-\ensuremath{i}\xspace}
\newcommand{\colorrz}{\ensuremath{r}-\ensuremath{z}\xspace}

\newcommand{\coloriz}{\ensuremath{i}-\ensuremath{z}\xspace}

\begin{document}

\newcommand\smimages{417,223\xspace}   %
\newcommand\smsearch{7,255,066\xspace}  %
\newcommand\smsearchasteroids{815,678\xspace}  %
\newcommand\smmeasurements{1,236,504\xspace}  %
\newcommand\smasteroids{240,506\xspace}  %

\newcommand\sdssfieldsdr{841,283\xspace}  %
\newcommand\sdssfieldsstripe{660,477\xspace}  %
\newcommand\sdsssearchdr{1,226,585\xspace}  %
\newcommand\sdsssearchstripe{1,039,525\xspace}  %
\newcommand\sdsssearchasteroids{604,293\xspace}  %
\newcommand\sdssmeasurements{5,700,887\xspace}  %
\newcommand\sdssasteroids{536,648\xspace}  %
\newcommand\sdsscolorepochs{1,199,732\xspace}  %
\newcommand\sdssobsrows{1,199,813\xspace}  %
\newcommand\mbobsfraction{95.0\%\xspace}
\newcommand\mbastfraction{94.0\%\xspace}

\newcommand\coloredasteroidssdss{485,268\xspace}  %
\newcommand\coloredasteroidsm{152,070\xspace}  %
\newcommand\commonasteroids{71,218\xspace}  %
\newcommand\totalasteroidcolors{566,120\xspace}  %
\newcommand\smsscolorpairs{867,967\xspace}  %

\newcommand\totalprocessed{484,956\xspace}  %
\newcommand\totalclassified{262,346\xspace}  %
\newcommand\totalunclassified{303,774\xspace}  %
\newcommand\totalrejected{222,610\xspace}  %
\newcommand\classifiedfraction{54.1\%\xspace}  %
\newcommand\unclassifiedfraction{45.9\%\xspace}  %
\newcommand\totalsingleclass{259,100\xspace}  %
\newcommand\totalpairclass{3,246\xspace}  %
\newcommand\scxfraction{86.6\%\xspace}  %
\newcommand\featuresfour{332,345\xspace}
\newcommand\featuresthree{96,460\xspace}
\newcommand\featurestwo{56,151\xspace}
\newcommand\trainingsamplesize{1,862\xspace}  %

\title{Asteroids in full color: a unified \sdss-\sm catalog and taxonomy}
\titlerunning{Asteroid colors from \sdss and \sm}
\author{A. Sergeyev\inst{\ref{inst:OCA},\ref{inst:KHA},\ref{inst:LIRA}}\thanks{\email{alexey.v.sergeyev@gmail.com}}
\and B. Carry\inst{\ref{inst:OCA}}
\and F. Tinaut-Ruano\inst{\ref{inst:OCA}}
\and C. Wolf\inst{\ref{inst:ANU1}, \ref{inst:ANU2}}
\and C. Onken\inst{\ref{inst:ANU1}, \ref{inst:ANU2}}
\and I. Slyusarev\inst{\ref{inst:KHA}}
}
\institute{
  Universit\'e C{\^o}te d'Azur, Observatoire de la C{\^o}te d'Azur, CNRS, Laboratoire Lagrange, France \label{inst:OCA}
\and V.N. Karazin Kharkiv National University, 4 Svobody Sq., Kharkiv, 61022, Ukraine \label{inst:KHA}
\and LIRA, Universit\'e Paris Cit\'e, Observatoire de Paris, Universit\'e PSL, Sorbonne Universit\'e, CNRS, 5 place Jules Janssen, Meudon, 92195, France \label{inst:LIRA}
\and Research School of Astronomy and Astrophysics, Australian National University, Canberra, ACT, Australia \label{inst:ANU1}
\and Centre for Gravitational Astrophysics, Australian National University, Canberra, ACT, Australia \label{inst:ANU2}
}

\abstract
{Broadband colors from wide-field surveys are the main source of taxonomic information for most asteroids. Merging surveys in a common photometric system increases the size and homogeneity of color catalogs. The near-ultraviolet (near-UV) \filtu\ band helps to separate the primitive complexes and is an indirect probe of aqueous alteration.}
{We aim to build a homogeneous catalog of asteroid colors from \sdss\ \dr, \stripe, and \sm\ DR4, and to derive probabilistic taxonomic classifications and phase-color trends.}
{Asteroids were identified with \skybot\ ephemerides, and stationary and spurious sources were removed. The \sm\ colors were transformed into the \sdss\ system and averaged with the \sdss\ colors. We classified the asteroids into ten taxonomic complexes with a Bayesian classifier based on four colors, and tested it by cross-validation against spectroscopic classes. Phase-color slopes were fitted to repeated \sdss\ observations.}
{The catalog provides \sdss-system colors for \totalasteroidcolors\ asteroids (\coloredasteroidssdss\ from \sdss\ and \coloredasteroidsm\ from \sm, with \commonasteroids\ in common). Of the \totalprocessed\ asteroids with at least two color indices, \totalclassified\ (\classifiedfraction) received a taxonomic label. The S, C, and X complexes account for \scxfraction of them. The complexes recover the expected albedo ordering and the radial compositional gradient of the main belt, although the classifier does not use albedo. The \colorug\ color separates the C complex into groups with a flat near-UV continuum and with near-UV absorption consistent with hydrated silicates. The \colorug\ phase slope is steepest for the silicate group and smallest for the primitive group. In \colorgr\ the primitive and X groups become bluer with phase angle. At faint magnitudes, members of the narrow complexes are increasingly assigned to broader ones.}
{The catalog is a resource for population studies of asteroid compositions, families, and surface evolution. Individual asteroids with a rare-complex label require spectroscopic confirmation.}


\date{Accepted for publication in Astronomy \& Astrophysics}

\maketitle

\section{Introduction}\label{sec:intro}

Broadband survey photometry has become a central resource for asteroid compositional studies because spectroscopy, although richer in diagnostic detail, remains available for only a small and highly selected fraction of the known population (e.g., \citealt{1984-PhD-Tholen}; \citealt{2009Icar..202..160D}; \citealt{2022A&A...665A..26M}). Over the last decade, the observational landscape has changed substantially. The Sloan Digital Sky Survey (\sdss) \citep{2000AJ....120.1579Y} provides the definitive reference point for the legacy five-band archive in the North,
SkyMapper DR4 \citep{2024PASA...41...61O} extends comparable coverage across most of the southern sky, and Gaia DR3 \citep{gaia3-spectra} has added low-resolution reflectance spectra for more than \numb{60,000} small bodies.

These developments have also renewed attention to the blue and near-ultraviolet (near-UV) part of asteroid reflectance spectra. Physically, this wavelength range is sensitive to Fe$^{3+}$ charge-transfer absorptions in hydrated silicates and related alteration products, so depressed near-UV reflectance can trace aqueous alteration in primitive asteroids \citep{1996M&PS...31..321H, 2018arXiv180901148C, 2023A&A...672A.189T}. Gaia-based analyses have shown both that the near-UV must be carefully calibrated and that, once corrected, it carries diagnostically useful information for primitive populations, including behavior linked to hydration-related absorptions and taxonomic structure that is compressed in redder optical colors \citep{2023A&A...669L..14T, 2024A&A...686A..76T, 2026A&A...711A.167T}. More broadly, recent survey-based studies have already demonstrated the value of combining SDSS, SkyMapper, Gaia, and literature data for taxonomic inference on large samples, including radial-distribution and collisional-family analyses of primitive asteroids \citep{2023A&A...672A.189T, 2025A&A...693A.140T}, taxonomic studies of thousands of planet-crossing asteroids \citep{2023AA...679A.148S}, family-scale compositional analyses in the main belt \citep{2024AA...688A.221B}, and large Gaia-based classifications \citep{2026FrASS..1374478D}.

Despite this progress, the available resources remain fragmented across photometric systems and classification products.
Merging them is not a matter of concatenation. Colors of the same asteroid differ between surveys by more than the photometric uncertainty until they are transformed onto a common system, and a taxonomic label derived in one system does not carry over to another. That leaves room for a homogeneous optical color catalog in a common system that preserves the discriminating power of the \filtu band while remaining directly comparable to the widely used \sdss color space. Such a resource is timely not only for studies of compositional gradients, collisional families, and surface evolution, but also as a bridge to the Vera C. Rubin Observatory Legacy Survey of Space and Time (LSST). Over its ten-year baseline, LSST is expected to deliver $ugrizy$ photometry for several million Solar System objects, more than an order of magnitude beyond the sample presented here \citep{2025AJ....170...99K}.

In this work,
we present a homogeneous catalog of asteroid colors derived from a full reprocessing of \sdss \dr, \sdss \stripe, and \sm \texttt{DR4} observations,
transformed onto a common \sdss-based photometric system and complemented with probabilistic taxonomic classifications in four-dimensional color space.
This study updates our previous catalogs based on \sdss and \sm \texttt{DR3} \citep{SergeyevCarry2021, Sergeyev2022} and is not merely a merger of these products.
It uses updated Minor Planet Center (MPC) orbital information and ephemerides, the 90-month temporal baseline of the new \sm \texttt{DR4} release (2014-03 to 2021-09, 23 months longer than DR3), an improved \sdss extraction and cleaning pipeline, and \filtu-band photometry, which neither of these two catalogs used in its analysis. Processing both surveys through a unified pipeline yields a larger and internally consistent catalog for downstream compositional and dynamical studies.

The paper is organized as follows. In \Autoref{sec:data} we summarize the survey datasets. In \Autoref{sec:extraction} we describe the source extraction, validation, and cleaning procedures. In \Autoref{sec:color} we present the computation of colors and reflectances. In \Autoref{sec:taxonomy} we describe the taxonomic classification method and the resulting class distribution. In \Autoref{sec:discussion} we discuss the properties of the catalog in the context of previous work. Our conclusions are given in \Autoref{sec:conclusions}.

\section{Datasets}\label{sec:data}

\begin{figure}
    \centering
    \includegraphics[width=0.5\textwidth]{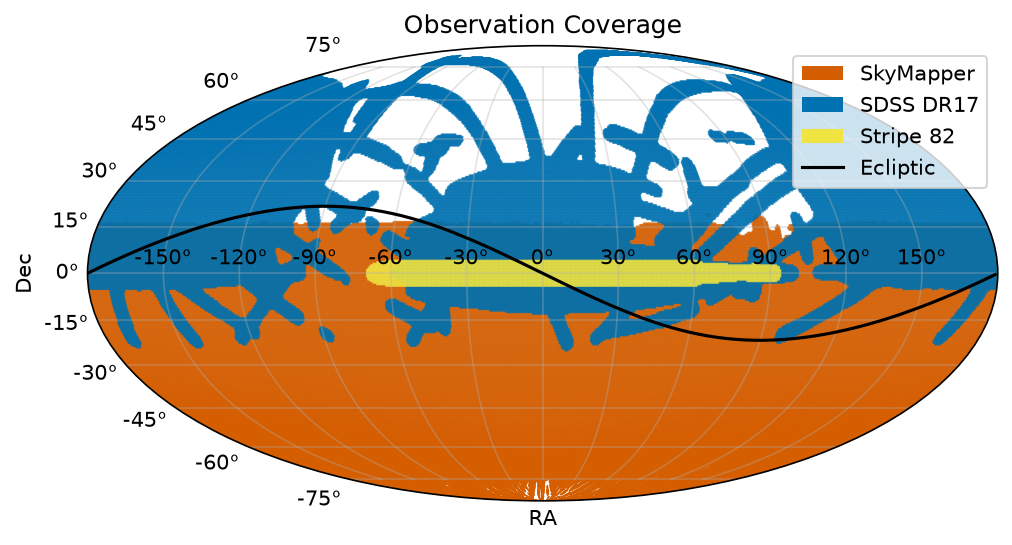}
    \caption{Sky coverage of the \sm DR4 (orange), \sdss DR17 (blue), and \sdss Stripe 82 (green) surveys in equatorial coordinates. The black line indicates the ecliptic plane.
	}
    \label{fig:coverage}
\end{figure}

In this study, we utilize two major optical sky surveys, \sm and the Sloan Digital Sky Survey (\sdss), which complement each other in hemisphere coverage
(\autoref{fig:coverage}).

\subsection{\sm}

The \sm Southern Survey (\smss), hereafter \sm, is a wide-field survey of the southern sky. It uses the 1.35-m telescope at Siding Spring Observatory with six filters: \filtu, \filtv, \filtg, \filtr, \filti, \filtz \citep{2018PASA...35...10W}. In this work, we utilize the latest Data Release~4 (DR4), which comprises \numb{\smimages} images covering about \numb{5.7} square degrees each, and includes \numb{15} billion source detections. The associated \texttt{photometry} table provides calibrated magnitudes and astrometric solutions for each detected source. We opted to re-extract the \sm data rather than reusing the DR3 dataset from \citet{Sergeyev2022} because DR4 extends the observing baseline beyond the early-2019 limit of DR3 to September 2021 and roughly doubles the number of processed images \citep{2024PASA...41...61O}. The new extraction yielded \numb{\smmeasurements} observations of \numb{\smasteroids} asteroids, compared with \numb{880,528} observations of \numb{205,515} asteroids in the DR3 dataset. This increase includes \numb{563} observations of \numb{339} still unnumbered asteroids with a provisional designation of 2021 or later, while improved orbital solutions for known asteroids allowed us to recover additional observations more accurately.
The \sm\ \filtu\ and \filtv\ magnitudes were already released with the DR3 catalog of \citet{Sergeyev2022}, but were not used in its analysis. Here they are combined into a predictor of the \sdss\ \filtu\ magnitude (\Autoref{sec:color_comp}).

\subsection{Sloan Digital Sky Survey (\sdss)}

The Sloan Digital Sky Survey \citep{2000AJ....120.1579Y} uses a 2.5-m telescope with five broadband filters: \filtu, \filtg, \filtr, \filti, \filtz. \sdss has mapped a significant portion of the northern sky, avoiding the Galactic plane, and has taken nearly simultaneous exposures in each filter. It provides calibrated magnitudes and precise astrometry for all detected sources. While \sdss data has been used extensively for asteroid studies in previous works \citep[e.g.,][]{2001-AJ-122-Ivezic, SergeyevCarry2021}, in this study we re-extracted the \sdss data from Data Release 17 (DR17) to take advantage of the improved orbital solutions for known asteroids and to apply our refined extraction and cleaning procedures described in Sect.~\ref{sec:extraction}. The released table includes \numb{35,642} epochs of \numb{17,425} still unnumbered asteroids with a provisional designation of 2021 or later. We also added \filtu-band data, which was not included in our previous \sdss-based catalog \citep{SergeyevCarry2021}. The band is present in the SDSS Moving Object Catalog itself \citep{2001-AJ-122-Ivezic}, but its low signal-to-noise ratio led most taxonomic analyses to discard it, as discussed in \Autoref{sec:discussion}.

\section{Source extraction and validation}\label{sec:extraction}

\subsection{Identifying asteroid candidates}

We used the \skybot\ service\footnote{\url{https://ssp.imcce.fr/webservices/skybot/}}
\citep{2008-ACM-Berthier} to predict asteroid positions at the observing time and pointing of every image of both surveys, and to list the objects falling inside the field of view. We restricted candidates to predicted visual magnitudes brighter than \numb{23} in the \sdss\ and \sm\ images
to ensure that the measured signal exceeded a conservative detection threshold and to limit the rate of false associations.

The \skybot\ service was queried for each of the \numb{\sdssfieldsdr} fields of the \sdss\ \dr\ and \numb{\sdssfieldsstripe} fields of \stripe. An \sdss\ field covers the same sky area in all five bands, so each query returns a single predicted position per asteroid and per field crossing, hereafter a candidate epoch, which potentially yields up to five band measurements (the small timing offsets between bands introduced by the drift-scan mode are discussed in \Autoref{sec:sdss_extraction}). The search returned \numb{\sdsssearchdr} candidate epochs in \dr\ and \numb{\sdsssearchstripe} in \stripe, corresponding to \numb{\sdsssearchasteroids} unique asteroids in the two catalogs combined. Note that the \dr\ and \stripe\ catalogs are not
fully independent. They were produced with different preprocessing procedures, so we analyzed them separately.

In contrast, each \sm\ exposure is acquired in a single filter. The query of the \numb{\smimages} \sm\ DR4 images therefore returned \numb{\smsearch} single-band candidate epochs of \numb{\smsearchasteroids} unique asteroids. These positions were predicted for the start of each exposure, and we moved them along the predicted apparent motion to mid-exposure, the epoch reported for each detection. The \sdss\ and \sm\ candidate counts are consequently not directly comparable, the former referring to five-band field crossings and the latter to individual band exposures.

\begin{table}
  \caption{Filter wavelengths and numbers of retained photometric measurements in the \sm\ and \sdss\ surveys.}
  \centering
  \begin{tabular}{lrrrr}
         & \multicolumn{2}{c}{\sm} & \multicolumn{2}{c}{\sdss} \\
  \cline{2-3}\cline{4-5}
  Filter & $\lambda_{\mathrm{cen}}$ & $N$ & $\lambda_{\mathrm{eff}}$ & $N$ \\
         & [nm] & & [nm] & \\
  \hline
  \filtu &   350 &    10,149 & 355.7 &   901,958 \\
  \filtv &   384 &    20,820 &    -- &        -- \\
  \filtg &   510 &   335,478 & 482.5 & 1,124,159 \\
  \filtr &   617 &   326,363 & 626.1 & 1,367,979 \\
  \filti &   779 &   385,796 & 767.2 & 1,241,203 \\
  \filtz &   916 &   157,898 & 909.7 & 1,065,588 \\
  \hline
  Total & -- & \numb{\smmeasurements} & -- & \numb{\sdssmeasurements} \\
\end{tabular}

  \tablefoot{The counts are individual asteroid measurements retained after the cleaning described in this section. The \sm\ values are the filter central wavelengths of \citet{2024PASA...41...61O}. The \sdss\ values are the effective wavelengths of \citet{1996AJ....111.1748F}, their Table 2a, defined as the response-weighted mean wavelength including atmospheric extinction at \numb{1.2} airmasses. The effective wavelength of a filter of finite width has no unique definition. That paper lists three conventions, which differ by up to \numb{11}~nm for the \sdss\ bands. The two surveys therefore follow different conventions, and the two wavelength columns locate the filters rather than provide directly comparable quantities. For \sdss, a measurement was rejected if its photometric uncertainty exceeded \numb{1} mag, or if the band position did not follow the apparent motion of the asteroid, which identifies bands in which the object was not detected and the position defaults to that of the \filtr\ band. The \filtr\ band is the reference of that test and cannot be rejected by it. For \sm, the counts are those remaining after the removal of stationary sources and the outlier clipping.}
    \label{tab:detections}
\end{table}

\subsection{\sdss extraction and cleaning}\label{sec:sdss_extraction}

We extracted all \sdss\ sources from the \texttt{photoObjAll} catalogs within a $6\arcsec$ radius around the predicted asteroid positions. This yielded \numb{1,818,026} sources from \dr\ and \numb{1,744,350} sources from \stripe.

\begin{figure}
\centering
\includegraphics[width=0.45\textwidth]{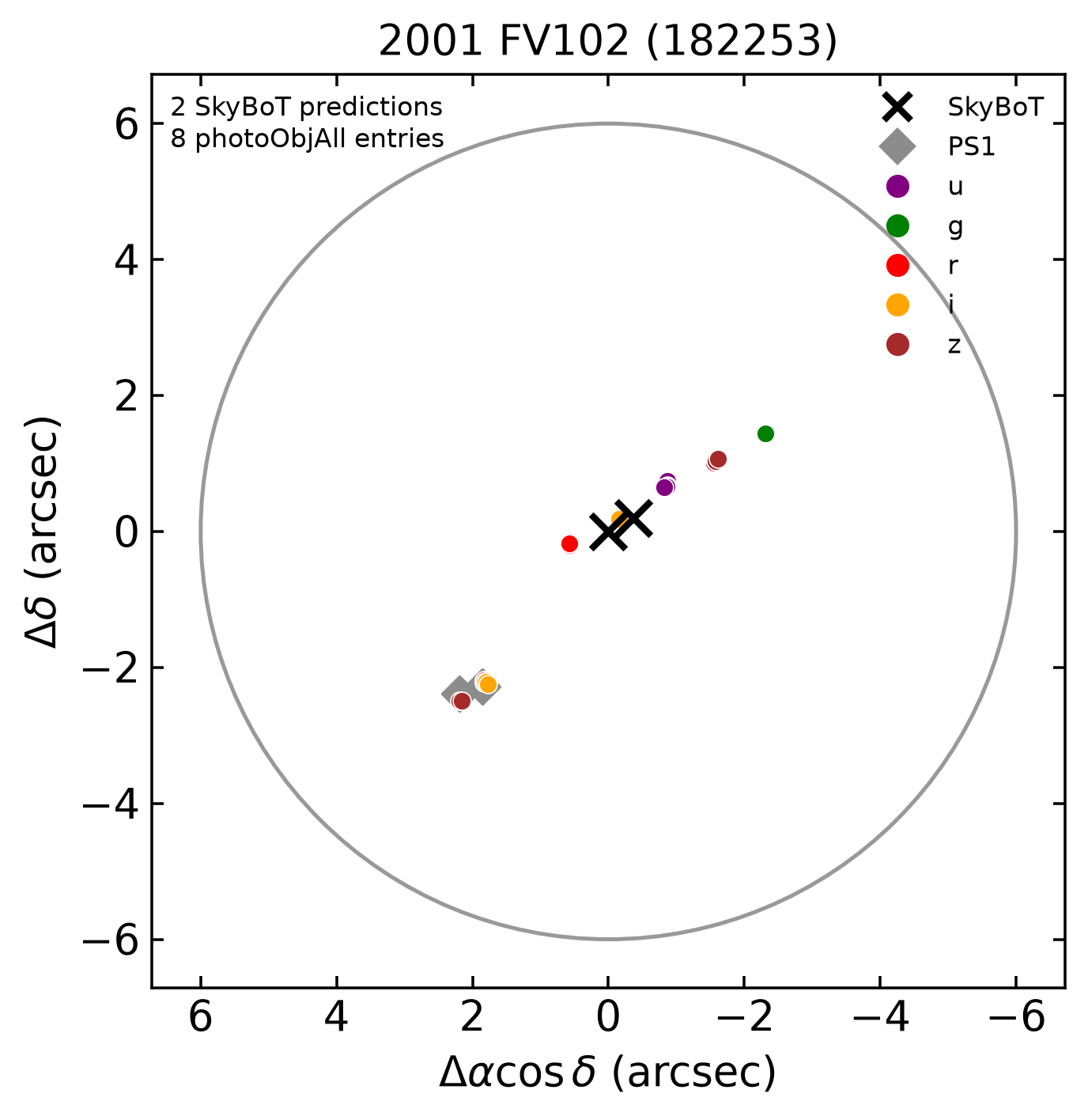}
\caption{Raw \sdss\ extraction around asteroid 2001 FV102 (182253). The example shows why the individual \texttt{photoObjAll} matches must be merged before use. Positions are offsets from the \skybot\ prediction. North is up and east is to the left.
 The gray circle is the $6\arcsec$ search aperture.
  Black crosses are the \skybot\ predicted positions. Two are present because this asteroid falls in two adjacent, overlapping fields of the same run, each of which was queried separately.
  Colored circles are the positions of the five bands of every \texttt{photoObjAll} entry found inside the aperture, reconstructed from their per-band positional offsets, with the color giving the filter. Eight entries were returned here.
  Six of them are duplicate detections of the asteroid: because the \sdss\ camera crosses the five filters in the order \filtr, \filti, \filtu, \filtz, \filtg\ within about five minutes, its band detections are strung out along its apparent path in that same order, and the duplicate entries repeat almost the same five positions.
  The remaining two entries belong to a stationary interloper, whose five bands instead coincide within the symbol size and which matches the \panstarrs\ DR2 sources shown as gray diamonds. Such matches are rejected before the merging step.
  }
\label{fig:sdss_extraction}
\end{figure}

The \sdss\ images are obtained in drift-scan mode with a sidereal scan rate of $15\arcsec\,\mathrm{s}^{-1} \times \cos(\delta)$ \citep{1998AJ....116.3040G}, resulting in slightly different observation times for the same object in different filters. For moving objects, whose apparent positions change between these observations, detections obtained in different bands may not be associated by the pipeline. Consequently, the \sdss\ pipeline may produce multiple entries for the same sky object across the five photometric bands with small variations in the measured positions or magnitudes. The initial extraction therefore yielded multiple candidate sources for many predicted asteroid positions, including duplicate entries and spurious matches with background objects.

To remove background objects from the \sdss data, stationary sources were selected from the \panstarrs DR2 catalog \citep{2016arXiv161205560C} requiring at least \numb{three} detections within a $6\arcsec$ search radius. We found \numb{210,053} and \numb{214,358} stationary sources in the \dr\ and \stripe\ fields, respectively.

The \sdss\ \dr\ and \stripe\ detections were merged with a clustering-based procedure.
It returns one multi-band photometric measurement per asteroid and per \sdss\ run.
The candidates were prepared in three steps.
First, the sentinel value $-9999.0$, used in the \sdss\ archive to flag missing photometry, timing and morphology, was converted to a missing value.
A band was then retained only if its magnitude, its uncertainty, its observation time and its two positional offsets were all present.
Second, the band observation times were placed on a common scale.
The \sdss\ clocks are TAI-based while the ephemerides are computed in UTC, so both releases were converted.
For \dr\ we converted the per-band \texttt{TAI} column of \texttt{photoObjAll}.
\stripe\ has no such column, so we rebuilt the epoch from the \texttt{Field} table.
Its \texttt{mjd} refers to a fixed row of the field rather than to the detection.
We therefore shifted it by $r_\mathrm{row} \times 0.0263 - 27.1$~s, where $r_\mathrm{row}$ is the row coordinate of the detection.
Both constants were measured on the \numb{513,602} detections that the two releases share across their \numb{70} common runs, rather than assumed.
The first agrees to \numb{0.3}\% with the nominal drift-scan cadence of $0.396/15$~s per row, the ratio of the pixel scale in arcseconds to the scan rate in arcseconds per second \citep{1998AJ....116.3040G}.
The second is not nominal.
\texttt{Field.mjd} refers to a moment about \numb{27}~s into the scan, near row \numb{1028} of \numb{1489}, and a crossing time reconstructed without it runs late by that amount.
Third, candidates lying within $2\arcsec$ of one of the stationary sources defined above were discarded.
The surviving candidates were then grouped by asteroid and by \sdss\ run.
Each group therefore collects every \texttt{photoObjAll} entry returned for the same object in the same scan.
This includes the duplicate entries produced in the overlap between consecutive fields (\Autoref{fig:sdss_extraction}).

For each group, the measured positional offsets in the individual \sdss\ bands were corrected for the apparent motion of the asteroid.
Every offset was shifted by $-\mu\,\Delta t$, where $\mu$ is the \skybot\ predicted proper motion and $\Delta t$ is the time elapsed since the \filtr\ band observation of the same entry.
The detections of a genuine moving object are thereby brought to a common reference time, at which they should coincide.

The same correction provides a quality test for each individual band.
Projecting the measured offset onto the direction of apparent motion converts it into the time interval that the offset implies.
Comparing this with the interval actually elapsed since the \filtr\ band exposure tells whether the band position followed the asteroid.
We accepted the band when the two agree to better than \numb{35}\%, and rejected it otherwise.
The test is internal to \sdss\ and needs no ephemeris beyond the direction of motion.
It has no power where the expected displacement falls below the centroid noise, and we left the band undecided when that displacement is smaller than $0.45\arcsec$.
The \filtr\ band is the reference and is never tested.
The tolerance is a compromise between the centroid noise and the expected displacement. It makes the acceptance window \numb{35}\% of that displacement, or $\pm0.158\arcsec$ at the $0.45\arcsec$ floor, where the centroid is also noisiest.
The outcome does not depend on the exact value. Widening the tolerance from \numb{20} to \numb{60}\% moves the rejected fraction only from \numb{22.2} to \numb{16.7}\% of the measurements the test can decide, and doubling it from \numb{25} to \numb{50}\% changes the verdict for \numb{2}--\numb{7}\% of them, depending on the band.
About a fifth of the band measurements the test can decide fail it at the adopted tolerance.
The rejected population is the one the test is meant to find. Its median photometric uncertainty is \numb{0.57} mag against \numb{0.13} mag for the accepted bands, and its median magnitude is \numb{23.0} against \numb{21.4}.
These are non-detections, whose flux was integrated at the \filtr\ band position, up to $3\arcsec$ from the asteroid for a fast mover against a $1.4\arcsec$ point-spread function (PSF).

The corrected positions were then clustered with the \texttt{DBSCAN} algorithm \citep{Ester1996}, as implemented in
\texttt{scikit-learn}\footnote{\url{https://scikit-learn.org}} \citep{scikit-learn}.
The clustering radius was set to the larger of $0.5\arcsec$ and the distance traveled in two minutes by the fastest candidate of the group.
The minimum cluster size was two detections.
We kept the cluster containing the largest number of bands that passed the motion test defined above.
Ties were broken by the cluster population, then by the smallest mean scatter, then by the smallest distance to the \filtr\ band position.
Ranking on population alone is not safe here.
An undetected band reports the \filtr\ band position, so after the motion correction it lands at $-\mu\,\Delta t$, one band step from the origin.
Consecutive undetected bands are therefore one step apart, while the clustering radius is the motion over two minutes, which exceeds that step for every object of our sample.
Undetected bands thus always group together, and where they outnumber the genuine detections the most populated cluster is the one that did not move.
When \texttt{DBSCAN} returned no cluster at all, we kept only the single detection closest to the \filtr\ band position.

Within the retained cluster, detections that failed the motion test were discarded.
The exception is a band in which every available detection failed, which we kept and flagged rather than lose.
When several of the remaining detections were available in a given band, the representative measurement was the one minimizing the score
\begin{equation}
  S = \frac{d}{\tilde{d}} + 0.5\,\frac{\sigma}{\tilde{\sigma}} + 0.5\,\left(m - m_\mathrm{min}\right).
  \label{eq:band_score}
\end{equation}
Here $d$ is the distance to the center of the cluster, $m$ is the PSF magnitude and $\sigma$ is its uncertainty.
A tilde denotes the median over the detections available in that band, and $m_\mathrm{min}$ is the brightest of their magnitudes.
The three terms therefore favor a detection that is spatially consistent with the cluster, precise, and bright.
The score alone would not suffice, which is why the motion test is applied before it.
A non-detection is measured at a fixed position with the full aperture, so it is frequently the brighter and the more precise of the candidates, which is what the last two terms reward.
The selected entry may differ from one band to the next, so the metadata of the merged measurement were taken from the entry chosen by the largest number of bands.
This approach provides a robust merged \sdss\ measurement for each asteroid epoch while rejecting spurious matches and preserving reliable multi-band photometry for the subsequent color analysis.

We also flagged each band by the difference between its observed and predicted magnitude, following \citet{SergeyevCarry2021}. That criterion is applied when the colors are formed (\Autoref{sec:color}), so it does not enter the counts below. After rejecting measurements with an uncertainty above \numb{1} mag and those failing the band-motion test, we retained \numb{\sdssmeasurements} measurements of \numb{\sdssasteroids} asteroids (see \Autoref{tab:detections}).

\subsection{\sm extraction and cleaning}

For each predicted asteroid position in \sm, sources were extracted from the \texttt{photometry} table \citep{2024PASA...41...61O} within the larger of $3\arcsec$ and the \skybot\ positional uncertainty. Stationary background objects were removed using the cross-identifications already provided in the \sm\ DR4 \texttt{master} table. A candidate was discarded when its \texttt{master} counterpart lay within $3\arcsec$ of a \gaia\ DR3 source \citep{gaia3-survey} or within $3\arcsec$ of a CatWISE2020 source \citep{2021ApJS..253....8M}. The second criterion is needed because \gaia\ is limited to $G \approx 21$ mag, while some long-exposure \sm\ images reach fainter limits. The residual stationary contamination is small: only \numb{274} of the retained detections (\numb{0.02}\%) are associated with a \texttt{master} object that combines ten or more detections spread over more than one day, the signature of a genuine stationary source. We did not include an additional \panstarrs $3\pi$ veto for the main \sm cleaning because PS1 overlaps only the northern part of the \sm footprint, which would introduce a declination-dependent purity/completeness selection.

Spurious matches and photometric outliers were then removed by sigma clipping of the photometric residuals.
For each detection, we computed the magnitude residual \(\Delta m = m_{\rm SM} - V_{\rm SkyBoT}\) between the measured \sm magnitude and the \skybot-predicted magnitude (VMag). Because these residuals exhibited a magnitude-dependent trend, we fitted a smoothing spline to the running median, computed in windows \numb{1.5} mag wide in steps of \numb{0.5} mag, and subtracted this trend from the residuals.

Detections whose detrended residual exceeded five times the standard deviation of all residuals in the given filter were rejected. Finally, only detections within $2\arcsec$ of the predicted mid-exposure position were retained.

After these cleaning steps, \numb{\smmeasurements} detections of \numb{\smasteroids} asteroids remained (see \Autoref{tab:detections}). The difference between the predicted and detected numbers of asteroids arises from the permissive magnitude limit adopted in the \skybot queries.
 The search threshold was set to $V = 23$ mag, whereas the effective depth of \sm is typically closer to 21 mag and depends on the filter and exposure time.

\subsection{Combined cleaned photometric sample}

The combined cleaned \sdss and \sm photometric sample spans a broad range of dynamical populations (\Autoref{tab:dynamical_classes}). The three main-belt classes dominate, comprising \mbobsfraction of the observations and \mbastfraction of the unique asteroids listed in the table. Nevertheless, the sample also includes substantial populations of Hungarias, Trojans, Mars crossers, Hildas, and near-Earth asteroids, together with smaller samples of Kuiper-belt objects, Centaurs, and comets.
This strong imbalance should be considered when comparing results among dynamical classes, particularly for the least populated groups. Detailed breakdowns of the numbers of observations and unique asteroids by dynamical class and filter are provided in \Autoref{sec:data_summary} (see \Autoref{tab:observations_by_class_filter} for the observations and \Autoref{tab:asteroids_by_class_filter} for the unique asteroids, respectively).

The photometry presented here uses a standard PSF pipeline and is not optimized for the fast apparent motion of near-Earth asteroids (NEAs). Therefore, for more accurate NEA photometry, we refer the reader to the dedicated treatment of \citet{2023AA...679A.148S}. A trailed source fitted with the stationary PSF loses flux. For a Gaussian PSF of width $\sigma$ and a trail of length $L$, the fitted flux is the fraction $R=(2\sqrt{\pi}\,\sigma/L)\,\mathrm{erf}\left(L/4\sigma\right)$ of the total. In \sdss\ the five bands share one exposure time of \numb{53.9}~s, so the trail is the same in every band, and a color is biased only through the band dependence of the PSF width. With the median width of $1.4\arcsec$ in \filtr\footnote{\url{https://classic.sdss.org/dr7/}} and a Kolmogorov scaling $\mathrm{FWHM}\propto\lambda^{-1/5}$ to the other bands, the adjacent colors are biased by at most \numb{0.005} mag at $60\arcsec\,\mathrm{h}^{-1}$, although the PSF magnitudes themselves are several hundredths of a magnitude too faint. For \sm\ we measured the loss directly from the difference between the PSF and Petrosian magnitudes of bright detections. It grows at the same rate in \filtg, \filtr, \filti, and \filtz, so the transformed colors change by less than \numb{0.002} mag up to $120\arcsec\,\mathrm{h}^{-1}$. The released tables flag every epoch with an apparent rate above $60\arcsec\,\mathrm{h}^{-1}$ (\Autoref{sec:appendix}). The flag concerns fewer than 2\% of the epochs in each survey. Above $120\arcsec\,\mathrm{h}^{-1}$ it concerns almost only NEAs and Mars crossers.

\begin{table}
  \caption{Dynamical-class distribution of the combined \sdss and \sm photometric sample.}
  \centering
  \begin{tabular}{lrr}
  \hline\hline
  Dynamical class & N observations & N asteroids \\
  \hline
  NEA          &    18,182 &    2,454 \\
  Mars-Crosser &    73,953 &    7,942 \\
  Hungaria     &   113,836 &   13,154 \\
  MB-Inner     & 2,087,106 &  176,797 \\
  MB-Middle    & 2,831,260 &  233,855 \\
  MB-Outer     & 2,752,741 &  217,199 \\
  Cybele       &    45,232 &    3,336 \\
  Hilda        &    42,441 &    3,325 \\
  Trojan       &    89,246 &    8,270 \\
  Centaur      &     2,576 &      153 \\
  KBO          &    17,265 &    1,042 \\
  Comet        &     1,716 &      188 \\
  \hline
  Total        & 8,075,554 &  667,715 \\
  \hline
\end{tabular}

  \tablefoot{Observations are individual measurements counted per filter, and asteroids are the unique objects of each dynamical class, counted as the union of the two surveys. The \sdss\ measurements precede the per-band rejection of \Autoref{tab:detections}, so the total exceeds the one given there.}
  \label{tab:dynamical_classes}
\end{table}

\begin{figure*}
  \centering
  \includegraphics[width=\textwidth]{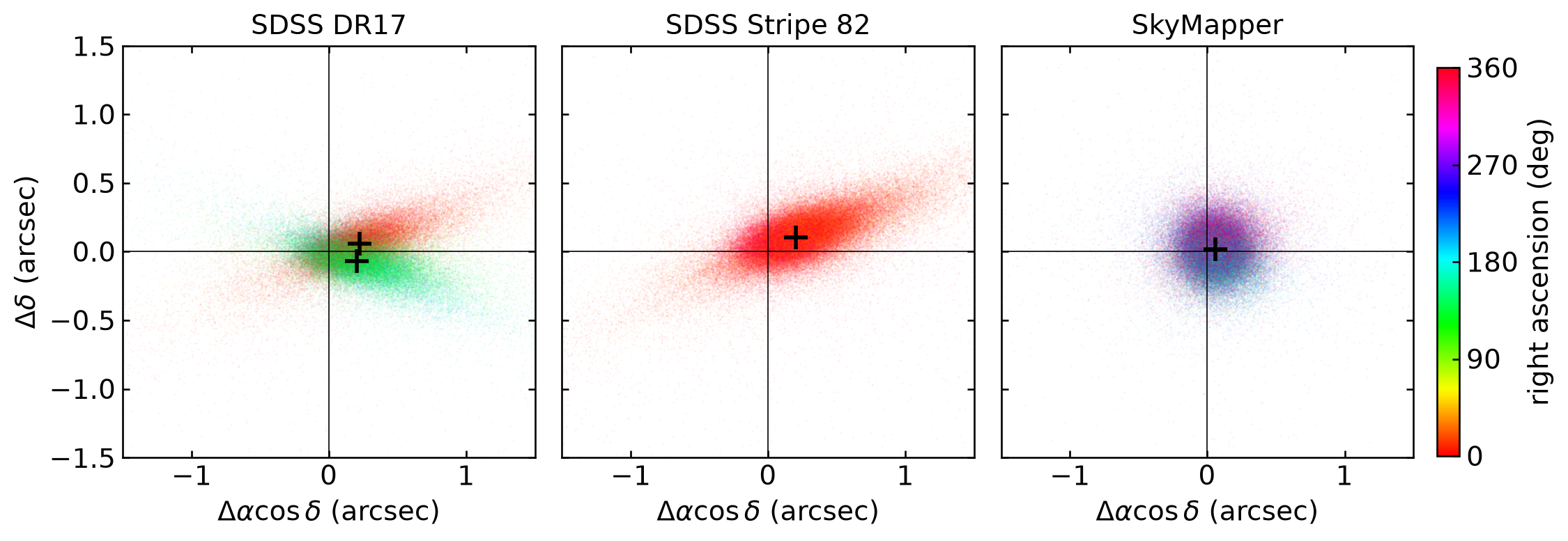}
  \caption{Positional offsets of matched asteroids from the \skybot\ ephemerides. The offsets are observed minus predicted, for \sdss\ \dr\ (left), \sdss\ \stripe\ (middle), and \sm\ (right). The color scale indicates the right ascension of the objects. Crosses show the median offset of each sample of \protect\autoref{tab:sdss_astrometry}, with the \dr\ groups at $RA \approx 0^\circ$ and $RA \approx 180^\circ$ marked separately and colored to match the points beneath them. Only predictions with a reported uncertainty below $0.2\arcsec$ are shown. The \sdss\ panels are after the epoch correction of \protect\Autoref{sec:astrometry}, and the \sm\ predictions refer to mid-exposure.
	}
  \label{fig:astrometry}
\end{figure*}

\subsection{Astrometry}\label{sec:astrometry}

Figure~\ref{fig:astrometry} compares the \skybot-predicted positions with the observed positions of matched asteroids in \sdss \dr, \sdss \stripe, and \sm. For the \dr sample, the distribution of positional offsets is clearly bimodal, and the two components correlate with the right ascension of the fields (color scale in \Autoref{fig:astrometry}):
detections at $RA \approx 0^\circ$ and $RA \approx 180^\circ$ cluster around distinct centroids. The \stripe sample, confined to the celestial equator around $RA \approx 0^\circ$, shows a single component.

An offset of this kind can have two origins: timing errors and frame differences.
They can be told apart because they respond differently to the apparent motion of the object.
An error in the epoch at which the ephemeris is evaluated displaces the prediction along the object's own velocity vector, by an amount proportional to its apparent rate. A difference between the two astrometric frames displaces it by an amount set by position on the sky, whatever the rate. We therefore modeled both coordinates together,
\begin{equation}\label{eq:astrometry_split}
  \Delta\alpha^{*} = A_{RA^*} + B\,\mu_{\alpha^*}, \qquad
  \Delta\delta = A_{Dec} + B\,\mu_{\delta},
\end{equation}
with a single epoch term $B$ shared between the two coordinates. Two points of method matter. The frame term $A$ must be left free to vary across the sky while $B$ is fitted, because it does vary, and that variation is the result of this section. Holding $A$ to one constant pushes it into $B$ instead. We therefore fit $A$ independently in cells of $10^\circ \times 5^\circ$, and take the uncertainties from a bootstrap over cells rather than over individual measurements. We also restrict the sample to predictions whose \skybot\ uncertainty is below $0.2\arcsec$, rather than to small residuals, which would truncate a distribution whose center is not at zero.

Ephemerides are referred to the UTC epoch of the exposure of each band, which matters because the five \sdss\ bands cross the focal plane $71.7$~s apart in the drift-scan mode and a single prediction cannot serve all of them. Excluding the band non-detections identified in \Autoref{sec:sdss_extraction}, the fitted epoch term is below $4$~s in every sample and every band (\autoref{tab:sdss_astrometry}), under $0.04\arcsec$ at a typical main-belt rate, so what remains is not a timing effect.

The frame term is not small, and it carries the structure seen in \Autoref{fig:astrometry}. In right ascension it is near-constant across the surveyed sky, $A_{RA^*} \approx +0.23\arcsec$ in all three samples. In declination it changes sign with right ascension, $+0.056\arcsec$ near $RA \approx 0^\circ$ against $-0.071\arcsec$ near $RA \approx 180^\circ$. This produces the bimodality of the \dr\ distribution, and leaves \stripe, confined to $RA \approx 0^\circ$, with a single component matching the corresponding \dr\ group. Repeating the fit in bins of fixed declination preserves the sign reversal, so the dependence is on right ascension. No epoch term can reproduce such a pattern, since any timing error must scale with the apparent rate.

The whole pattern is described by a single rigid rotation between the \sdss\ imaging astrometric frame and the International Celestial Reference System (ICRS), in which \skybot\ computes its ephemerides. Fitting the three components of a small rotation $\vec{\epsilon}$ to the cell means of both releases at once gives $(-11 \pm 3, -87 \pm 3, +232 \pm 4)$~mas, that is a rotation of $248$~mas about an axis tilted by $88$~mas from the celestial pole. It reduces the vector RMS of the systematic field from $177$ to $46$~mas.

The legacy \sdss\ imaging astrometry is tied to UCAC/Tycho-era reference catalogs, and star-catalog-dependent zonal errors of tens to hundreds of milliarcseconds are known to affect asteroid astrometry \citep{2015Icar..245...94F,2020Icar..33913596E}. The amplitude found here, $\approx 250$~mas, falls within that range and is consistent with a small rotation of the \sdss\ astrometric frame relative to the ICRS.
 We do not correct for it, and it sets the astrometric accuracy floor of the catalog. The rotation has little effect on the identification of the asteroids. Only two steps of the extraction compare an \sdss\ position with an external frame, the $6\arcsec$ search radius around the \skybot\ prediction and the $2\arcsec$ exclusion around stationary \panstarrs\ sources, whose astrometry is tied to \gaia. All later steps compare \sdss\ positions with one another, and a common rotation cancels there. Applying the correction would move only \numb{0.10}\% of the retained \filtr-band detections outside the search radius, and could reverse the exclusion of fewer than \numb{0.5}\% of them. The residual scatter is elongated along the direction of motion and grows with the ephemeris uncertainty reported by \skybot, as expected when the dominant error mode of a prediction is along-track.

\begin{table*}
  \caption{Positional offsets between the \skybot\ predictions and the \sdss\ observations.}
  \centering
  \begin{tabular}{l c c c r}
  \hline\hline
  Sample & $A_{RA^*}$ & $A_{Dec}$ & $B$ & $N$ \\
         & [arcsec] & [arcsec] & [s] & \\
  \hline
  \dr, $RA \approx 0^\circ$ & $+0.241\pm0.007$ & $+0.056\pm0.003$ & $-1.0\pm1.0$ & 52,258 \\
  \dr, $RA \approx 180^\circ$ & $+0.221\pm0.005$ & $-0.071\pm0.002$ & $-3.8\pm0.6$ & 54,933 \\
  \stripe & $+0.221\pm0.005$ & $+0.102\pm0.004$ & $-0.9\pm0.4$ & 132,131 \\
  \hline
\end{tabular}

  \tablefoot{The offsets are separated by their dependence on the apparent motion of the asteroid (Eq.~(\ref{eq:astrometry_split})). $A_{RA^*}$ and $A_{Dec}$ are the frame terms, which do not depend on the apparent rate. $B$ is the epoch term, fitted jointly for both coordinates with $A$ free in cells of $10^\circ \times 5^\circ$. Only predictions with a reported uncertainty below $0.2\arcsec$ are used. Uncertainties are from a bootstrap over sky cells.}
  \label{tab:sdss_astrometry}
\end{table*}

The \sm\ positions show a single, nearly round distribution of offsets from the mid-exposure \skybot\ predictions. Its median offset is $+0.059\arcsec$ in $\Delta\alpha^{*}$ and $+0.019\arcsec$ in $\Delta\delta$. The median separation is \numb{0.197}$\arcsec$ for all detections and \numb{0.187}$\arcsec$ for predictions with an uncertainty below $0.2\arcsec$. For the latter the scatter is \numb{0.164}$\arcsec$ along the direction of motion and \numb{0.152}$\arcsec$ across it. The \sm\ DR4 world coordinate system is derived from Gaia DR2 sources, with a reported median offset of only 0.13\arcsec\ relative to Gaia DR3 \citep{2024PASA...41...61O}. The \sm\ astrometry is therefore consistent with the \skybot\ reference frame at the level of a few hundredths of an arcsecond. A small displacement along the motion remains for fast objects. In the same subsample its median above $60\arcsec\,\mathrm{h}^{-1}$ is \numb{0.06}$\arcsec$, equivalent to about \numb{3}~s.

\section{Colors}\label{sec:color}

\subsection{Epoch colors and averaging}\label{sec:color_epoch}

After data cleaning, we derived asteroid colors from magnitude differences for all possible filter pairs in the relevant photometric system. For the \sdss data, colors
$c_{xy}$ between filters $x$ and $y$
were computed at the epoch level from the same observation by subtracting the PSF magnitudes
($m_x$, $m_y$)
in each pair of filters,
$$
c_{xy}=m_x-m_y,
$$
with uncertainties propagated as
$$
\sigma_{xy} = \sqrt{\sigma_x^2+\sigma_y^2}.
$$
Pairs affected by the photometric quality flags used in the cleaning stage were set to missing values. This produced epoch-level colors for the ten \sdss filter combinations from \filtu, \filtg, \filtr, \filti, and \filtz.

The \filtu\ magnitudes were corrected before the colors were formed. The band acceptance criterion of \Autoref{sec:extraction} retains a faint \filtu\ measurement mainly when it came out bright, which leaves the surviving \filtu\ too bright and \colorug\ too blue toward faint objects. We subtract this offset per epoch as a function of the \filtr\ magnitude of the same exposure. The released epoch table reports the measured \filtu\ magnitude, and the mean colors of the object table are built from the corrected values.

For \sm, the filters are not observed simultaneously. We therefore used only pairs of measurements obtained in different filters within \numb{20} minutes of each other. The color uncertainty was computed by quadrature from the two magnitude errors, and repeated estimates of the same color for the same asteroid were combined with inverse-variance weights. When these estimates scattered more than their uncertainties allow, we multiplied the uncertainty of their mean by the square root of the reduced $\chi^2$. A color without a direct pair was derived, where possible, from the other measured colors of the same asteroid by weighted least squares. Such colors make up \numb{2}\% of the \sm\ values of the four colors used in the classification.
Averaged over the pairs of each asteroid, the median separation is \numb{3.0} minutes for \colorug, \numb{2.1} minutes for $u-v$ and \numb{3.9} minutes for $v-g$, and the 90th percentile stays below \numb{11} minutes.
A Monte Carlo estimate based on the measured filter separations and on the period and peak-to-peak amplitude distributions of the Asteroid Lightcurve Database (LCDB) \citep{2009-Icarus-202-Warner} gives median absolute rotation-induced offsets of a few millimagnitudes, and 90th-percentile offsets of \numb{0.009}--\numb{0.017} mag for the adjacent colors.
The model, its inputs, and the five choices that enter it are set out in \Autoref{sec:rotation_mc}.
Rotational contamination is therefore statistically smaller than the photometric uncertainty for most retained pairs, but it can be appreciable for fast or high-amplitude rotators and for observations close to the \numb{20}-minute cutoff. The \sdss\ bands are not simultaneous either, and the same estimate applies to them. Rotation changes far fewer labels than the photometric noise does (\Autoref{sec:rotation_mc}).

For each asteroid and each color index, we combined the available measurements using a robust weighted-average procedure. Ranking the $n$ available values, we retained those between the $\left(\lfloor n/4 \rfloor + 1\right)$-th and the $\lceil 3n/4 \rceil$-th order statistic, inclusive. This discards the extreme quartiles for $n \geq 4$ and leaves the sample untouched for $n \leq 3$. The mean color was then computed from the retained measurements using inverse-variance weights, $w_i = 1/\sigma_i^2$, where $\sigma_i$ is the uncertainty of the individual color measurement. The uncertainty of the averaged color was estimated as
$
\sigma_{\mathrm{col}} = \dfrac{1}{\sqrt{N_{\mathrm{ret}}}}\left(\sum_i w_i\right)^{-1/2},
$
where the sum is taken over the $N_{\mathrm{ret}}$ retained measurements. We also stored $N_{\mathrm{ret}}$ for each color index.
This procedure yielded a catalog of \numb{\coloredasteroidssdss} unique asteroids with averaged colors from \sdss, and \numb{\coloredasteroidsm} asteroids from \sm.

\subsection{Transformation of \sm\ colors to the \sdss\ system}\label{sec:color_comp}

To account for the differing photometric systems of the two surveys (see \Autoref{fig:color_transformations} left panel), we transformed the \sm colors into the \sdss system before merging the catalogs. The transformation was calibrated from the synthetic color table used in the \sm documentation. For each color \(c\), the corresponding \sm and \sdss synthetic colors were compared and a robust linear relation
$
c_{\mathrm{SDSS}}=a\,c_{\mathrm{SM}}+b
$
was fitted with the \citet{medianregress} median estimator. For non-adjacent colors, the synthetic color was constructed by adding the adjacent color terms in the relevant system, for example \(u-r=(u-g)+(g-r)\).
The \filtu-based colors were treated separately, because the \sdss\ \filtu\ band is broader than its \sm\ counterparts (\Autoref{fig:color_transformations}, left panel).
Its half-transmission range, \numb{3280}--\numb{3855}~\AA, is covered by the \sm\ \filtu\ (\numb{3300}--\numb{3700}~\AA) and \filtv\ (\numb{3700}--\numb{3950}~\AA) filters together, whereas \sm\ \filtu\ alone misses its red half.
We therefore used the mean of the two \sm\ bands, $(u+v)/2$, as the predictor of the \sdss\ \filtu\ magnitude.
Combining the two bands as a mean of magnitudes, a mean of fluxes or a sum of fluxes is equivalent here, as these differ by a constant that the fitted intercept absorbs.
The calibration of the \sdss\ \colorug\ relation used \numb{1,057} asteroids retained after outlier rejection, yielding a robust residual dispersion of \numb{0.079} mag. In the final sample, the same predictor fitted again gives \numb{0.078} mag, against \numb{0.093} mag for \sm\ \filtu\ alone, and a free two-parameter fit gives the two bands comparable weights.
All four \filtu\ relations were calibrated on asteroids observed by both surveys rather than on the synthetic library, because the Balmer jump at \numb{3646}~\AA\ falls between the \sm\ \filtu\ and \filtv\ bands and distorts the stellar relation in a way that does not apply to asteroids.
Fitted with uncertainties on both axes, they improve on the synthetic relations by \numb{15}--\numb{29}\% in cross-validated dispersion.
The coefficients used for all ten color combinations are listed in \Autoref{tab:sm2sdss}. The fits and their validity ranges in asteroid color space are shown in \Autoref{fig:color_transformations} (right panel).

\begin{figure}
\centering
\includegraphics[width=0.45\textwidth]{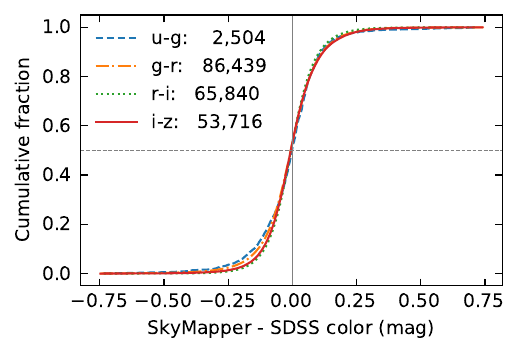}
\caption{Cumulative distributions of the residuals between the transformed \sm\ and the \sdss\ colors. The sample consists of the asteroids observed by both surveys. The residual is defined as the transformed \sm\ color minus the \sdss\ color, the vertical line marks zero residual, and the legend gives the number of asteroids compared for each color index. The dashed horizontal line at a cumulative fraction of \numb{0.5} marks the median, so the crossing of each curve with it is the median residual of that index.}
\label{fig:color_transform_residuals_cdf}
\end{figure}

The uncertainty of each transformed \sm color was scaled by the absolute value of the fitted slope. As an empirical validation, we compared the transformed \sm colors with the corresponding \sdss colors for asteroids observed by both surveys. The median residuals of the four adjacent colors in \Autoref{fig:color_transform_residuals_cdf} are close to zero. Larger offsets remain in \colorgi\ and \colorgz\ (\Autoref{sec:color_merged}). The optical \colorgr and \colorri residuals exhibit similar, relatively narrow distributions. In contrast, the \coloriz and \colorug residuals are broader, which is consistent with the larger photometric uncertainties of all-sky objects caused by lower CCD sensitivity in the \filtz and \filtu bands.

Two calibration steps enter the \colorug\ colors, and we propagated both by bootstrap with the classifier held fixed. In each of the four \filtu-band relations of \Autoref{tab:sm2sdss} the slope and the intercept are almost perfectly anti-correlated, so the transformed color is much better determined than either coefficient. Its uncertainty stays below \numb{0.02} mag over the range of the predictor. The dispersion of \numb{0.079} mag in \colorug\ quoted above is therefore dominated by the photometric noise of the two surveys rather than by the transformation. Redrawing the coefficients changes the label of fewer than 1\% of the asteroids whose \colorug\ comes from \sm\ alone, and of a negligible fraction of all asteroids with a \colorug\ color. The statistical uncertainty of the magnitude-dependent \filtu\ correction of \Autoref{sec:color_epoch} changes fewer than \numb{0.1}\% of the labels. This does not test the assumption behind the correction, that the full set of \filtu\ measurements is unbiased. For scale, applying the correction at all changes fewer than 1\% of the labels at $H<14$ and 6--7\% at $H>16$.

\begin{table}
  \caption{Linear transformation coefficients from \sm\ to \sdss\ colors.}
  \centering
  \begin{tabular}{lrr}
    Color & Slope & Intercept \\
    \hline
    $u-g$ & 0.95986 & 0.09646 \\
    $u-r$ & 1.08517 & 0.07660 \\
    $u-i$ & 1.02427 & 0.16528 \\
    $u-z$ & 1.05981 & 0.10483 \\
    $g-r$ & 1.46426 & 0.02768 \\
    $g-i$ & 1.16341 & 0.06456 \\
    $g-z$ & 1.15309 & 0.06751 \\
    $r-i$ & 0.83172 & 0.00516 \\
    $r-z$ & 0.90612 & $-0.00083$ \\
    $i-z$ & 1.05958 & $-0.00094$ \\
    \hline
  \end{tabular}
  \tablefoot{For each color, the transformed color is \(c_{\mathrm{SDSS}}=a\,c_{\mathrm{SM}}+b\), where \(a\) is the slope and \(b\) is the intercept. The \filtu-based relations were fitted on the asteroids observed by both surveys, with the mean of the \sm\ \filtu\ and \filtv\ bands as the predictor, so their \(c_{\mathrm{SM}}\) is \((u+v)/2-x\) rather than \(u-x\). The remaining relations were fitted on the synthetic library.}
  \label{tab:sm2sdss}
\end{table}

\subsection{Merged color catalog}\label{sec:color_merged}

The two survey catalogs contain \numb{\commonasteroids} asteroids in common. After transforming the \sm colors to the \sdss system, we concatenated the \sdss epoch-level colors and the transformed \sm colors. For each asteroid and each of the ten color indices, the final color was recomputed from all available survey measurements with the same trimmed inverse-variance procedure described above. Mean colors with an uncertainty of \numb{1} mag or more were discarded. The combined catalog records the weighted mean color, its uncertainty, the number of retained measurements, the contributing survey identifiers, and the adopted dynamical class.

Small systematic differences between the surveys remain after the transformation, and some of them depend on phase angle (\Autoref{sec:phase_color}). We measured them on the asteroids observed by both surveys, using colors with uncertainties below \numb{0.1} mag in each survey. The median \sm\ minus \sdss\ differences in \colorgr, \colorri, and \coloriz\ are below \numb{0.01} mag in absolute value, and they stay below \numb{0.02} mag in all phase-angle intervals up to $30^\circ$. They are larger in \colorgi\ and \colorgz, \numb{$-0.030$} and \numb{$-0.044$} mag. In the merged colors of the same asteroids these two offsets relative to \sdss\ decrease to \numb{$-0.005$} and \numb{$-0.007$} mag. For colors derived from \sm\ alone, systematic offsets of similar magnitude may persist. These make up \numb{8}\% of the \colorgi\ and \numb{5}\% of the \colorgz\ colors. These two indices are not used in the classification. In \colorug\ the difference reaches about \numb{0.02} mag for the C complex, but \sm\ contributes to fewer than 1\% of these colors.

These offsets are smaller than the median catalog uncertainties, but they can exceed the formal uncertainty of the best-measured objects. Removing the measured differences from the four classification colors would change about 1\% of all labels, and about 5\% of the labels of asteroids with \sm\ data. We did not apply this correction because the origin of the differences is not identified. The released uncertainties do not include this term.

The final merged color catalog contains \numb{\totalasteroidcolors} asteroids and is available through the Strasbourg Astronomical Data Center (CDS)\footnote{\url{https://cdsarc.cds.unistra.fr/viz-bin/cat/J/A+A/}}. For each object, the catalog provides the asteroid identifier, the survey provenance, the dynamical class, the averaged colors in the \sdss system, their uncertainties, and the number of measurements contributing to each color.

\begin{figure*}
\centering
\includegraphics[width=0.9\textwidth]{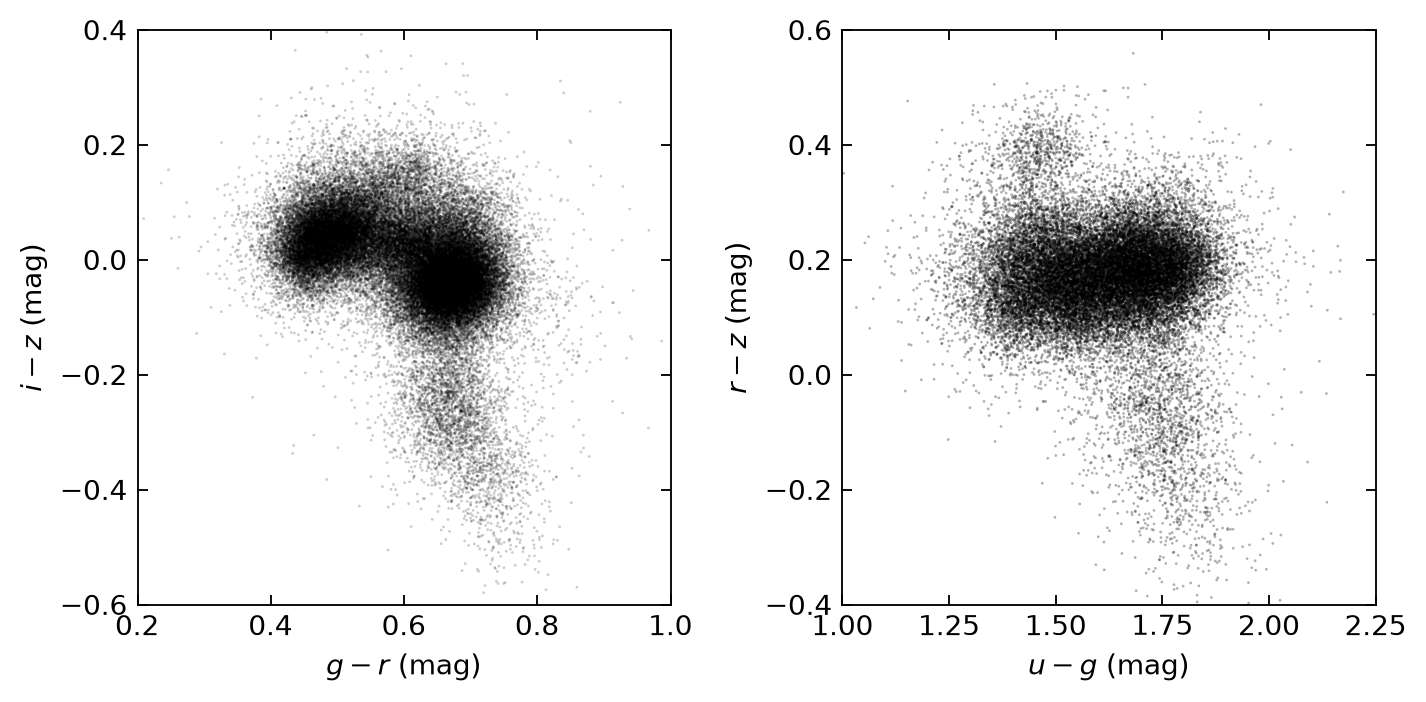}
\caption{Distribution of the final weighted colors in the merged \sdss-system catalog. Left: \coloriz\ versus \colorgr\ for the \(55\,960\) asteroids with uncertainties below \(0.03\) mag in both colors. Right: \colorrz\ versus \colorug\ for the \(29\,869\) asteroids with uncertainties below \(0.05\) mag in both colors.}
\label{fig:combined_colors_weighted}
\end{figure*}

\begin{figure}
\centering
\includegraphics[width=0.45\textwidth]{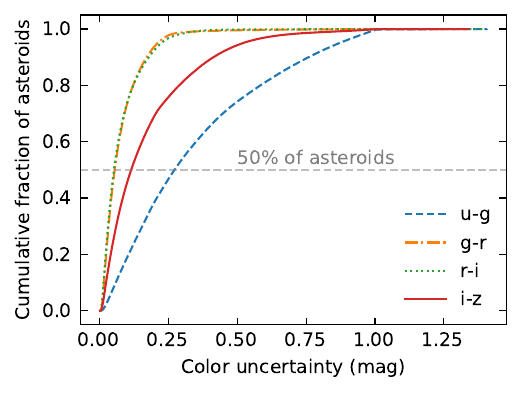}
\caption{Cumulative distributions of the uncertainties of the final weighted adjacent-color indices in the merged catalog. Each curve gives the fraction of asteroids with a color uncertainty below the value on the horizontal axis.}
\label{fig:color_uncertainty_cdf}
\end{figure}

The distribution of the final weighted colors is illustrated in \Autoref{fig:combined_colors_weighted}. The color-color diagrams show the expected overall structure of asteroid colors, with several well-defined concentrations that show the intrinsic diversity of asteroid composition. The cumulative uncertainty distributions in \Autoref{fig:color_uncertainty_cdf} show that \colorgr and \colorri are the most precisely measured adjacent colors, with median uncertainties of about \(0.05\) mag. The median uncertainties increase to about \(0.11\) mag for \coloriz and \(0.27\) mag for \colorug, reflecting the lower photometric precision in the \filtz band and especially in the \filtu band.

\section{Taxonomic classification}\label{sec:taxonomy}

Asteroid taxonomic classification is based on spectral properties that can be inferred from photometric colors or reflectance spectra.
The most widely used taxonomic schemes are those of
\citet{1984-PhD-Tholen}, \citet{2002Icar..158..146B}, \citet{2009Icar..202..160D}, and \citet{2022A&A...665A..26M}.
The Tholen taxonomy combines visible spectrophotometry with albedo information. The Bus taxonomy relies on visible reflectance spectra and drops the albedo, and the Bus-DeMeo taxonomy extends it to the near-infrared. All three are based on a principal-component analysis, followed by a partly subjective partitioning of the principal-component space into discrete classes. The most recent scheme \citep{2022A&A...665A..26M} moved toward a probabilistic classification that can account for incomplete observations, measurement uncertainties, and additional physical parameters such as albedo. Although all taxonomies are broadly consistent for the major complexes, they differ in the degree of subdivision and in the class definitions, because they are based on different datasets, wavelength ranges, and classification parameters.

In this work we adopt a deliberately simple and reproducible scheme. We group the published taxonomic classes into ten broad complexes (\Autoref{sec:training_sample}), model each complex as a multivariate Gaussian distribution in the four-dimensional (\colorug, \colorgr, \colorri, \coloriz) \sdss-system color space, and assign every asteroid a probabilistic classification with a Bayesian classifier that accounts for per-object measurement uncertainties and missing colors (\Autoref{sec:classification_method}, \Autoref{sec:rejection}).

\subsection{Training sample}\label{sec:training_sample}

The training sample was built by cross-matching spectroscopic taxonomy labels from ground-based observations with photometric colors from the combined \sdss and \smss catalog. Taxonomic labels were retrieved using the \rocks\footnote{\url{https://github.com/maxmahlke/rocks}} package,
which queries the \ssodnet
service\footnote{\url{https://ssp.imcce.fr/webservices/ssodnet/}}
\citep{2023A&A...671A.151B}.
The taxonomic classifications compiled by that service from the Tholen, Bus, Bus--DeMeo, and Mahlke schemes
\citep{1984-PhD-Tholen, 2002Icar..158..146B, 2009Icar..202..160D, 2022A&A...665A..26M}
were harmonized into broad complex labels and consolidated into the ten complexes used here: S, C, B, X, D, V, L, K, A, and Q (\Autoref{tab:complexes}).
The grouping follows \citet{2022A&A...665A..26M} for the visible--near-infrared classes and \citet{1984-PhD-Tholen} for the remainder.
The Tholen M and P classes were grouped with X. In the absence of albedo information they are degenerate in reflectance, and albedo is what separates them.
The E class was mapped to X as well, following the measured colors rather than the reflectance templates.
The Mahlke templates argue for L. In the four-dimensional space of the color indices the E template lies \numb{0.044} mag from the L template and \numb{0.153} mag from the X template.
The colors we measure reverse that ordering. The median colors of the \numb{44} spectroscopic E-type asteroids recovered in our catalog lie \numb{0.040} mag from the median of the M- and P-types and \numb{0.287} mag from the median of the L-types.
Evaluated against the fitted model, those median E colors are closest to the X centroid, at a Mahalanobis distance of \numb{2.2}, and L is not among the five nearest complexes.
Section~\ref{sec:orbital_distribution} shows that the Hungaria region requires this grouping.
The R and O classes were grouped with S, and the Z class was merged into D.
This cross-match provided the candidate training sample used for the cleaning described below.

The hydrated Ch class was kept inside the C complex, and we verified that this is not a loss of information at our photometric precision.
The $0.7\,\mu\mathrm{m}$ absorption band of Ch surfaces is broad and covers the \filtr\ and \filti\ bands almost equally, so it barely affects \colorri.
Among the \numb{384} spectroscopic Ch asteroids recovered in our catalog, the median \colorri\ is \numb{0.125} against \numb{0.128} for the C asteroids, a difference that is not significant ($p=\numb{0.11}$) and that remains insignificant under tighter quality cuts.
The Ch surfaces do separate in the two indices that bracket the band. For colors with uncertainties below \numb{0.05} mag, their median \coloriz\ is redder by \numb{0.026} mag and their median \colorug\ by \numb{0.057} mag, both at $p<\numb{10^{-14}}$, the latter consistent with the near-ultraviolet drop-off expected for hydrated phyllosilicates (\Autoref{sec:hydration}).
These offsets are nevertheless small compared with the spread within each class.
A cross-validated logistic classifier separates Ch from C with an area under the receiver operating characteristic curve, that is the probability that a randomly drawn Ch asteroid is ranked ahead of a randomly drawn C asteroid, of only \numb{0.52} using \colorri, \numb{0.75} using \colorug\ and \coloriz\ together, and \numb{0.77} using all four indices. A value of \numb{0.5} means no separation at all.
In the cross-validation, no selection on these scores recovers more than a few percent of the Ch asteroids at a purity of \numb{80}\%, so Ch cannot be isolated as a separate complex from broadband colors alone.

The Q complex was instead kept separate from S. The two are not degenerate in broadband colors. Their fitted centroids differ by \numb{3.6} standard deviations, mainly in \colorri\ and \coloriz, in the direction expected from the deeper $1\,\mu\mathrm{m}$ band of unweathered ordinary-chondrite material. A cross-validated logistic classifier separates the labeled Q asteroids from S with an area under the receiver operating characteristic curve of \numb{0.82}. Merging Q into S would therefore discard a real, if weak, distinction. The complex holds \numb{3,928} objects, \numb{1.5}\% of the classified sample. S remains the second most probable class for \numb{81}\% of them, because the prior of the S complex is \numb{14} times larger. Searches for Q-type candidates, or for members of any other narrow complex, should therefore use the second most probable class and the released posterior probabilities rather than the assigned label alone.

For each asteroid and each of the four color indices (\colorug, \colorgr, \colorri, and \coloriz), a single best value was adopted. When measurements from both \sdss and \smss were available, the one with the smaller uncertainty was selected. When only one source had a valid measurement, that value was used.

The dataset was then cleaned of outliers through visual inspection in two color--color planes (\coloriz\ vs.\ \colorgr\ and \colorrz\ vs.\ \colorug) independently for each complex except Q. Asteroids flagged as outliers in both projections were removed entirely. Those flagged in only one projection were retained, but the colors of the flagged projection were set to missing values. The final cleaned training sample contains \numb{\trainingsamplesize} asteroids across the ten complexes (\Autoref{tab:complexes}).

The Q complex was fitted to all \numb{44} asteroids of the cross-match with a Q label and at least two measured colors, using extreme deconvolution \citep{2011AnApS...5.1657B}. It estimates the intrinsic mean and covariance of a sample from the measured colors, their uncertainties, and the missing values of each object. Objects outside the 99\% contour of the fit were removed, and the fit was repeated until the selection was stable. To stabilize the covariance we added an inverse-Wishart prior with its mode at the deconvolved covariance of the S complex and a regularization weight equivalent to \numb{20} objects. The fit retains \numb{39} asteroids (\Autoref{tab:complexes}). The Q minus S difference of the fitted centers has the sign and approximate size given by the Bus--DeMeo and Mahlke Q and S templates integrated over the SDSS passbands, closely in \colorri\ and less so in \coloriz.

\begin{table*}
  \caption{Sizes of the cleaned training samples for the ten broad taxonomic complexes used by the classifier.}
  \label{tab:complexes}
  \centering
  \begin{tabular}{lrrrrrrrrrrr}
    \hline\hline
    Complex & S & C & B & X & D & V & L & K & A & Q & Total \\
    \hline
    $N_\mathrm{train}$ & 543 & 630 & 25 & 400 & 60 & 80 & 26 & 15 & 44 & 39 & \trainingsamplesize \\
    \hline
    All four colors & 526 & 419 & 10 & 244 & 57 & 73 & 19 & 10 & 22 & 12 & 1,392 \\
    \hline
  \end{tabular}
  \tablefoot{The Q counts are the objects retained by the fit described in \Autoref{sec:training_sample}.}
\end{table*}

\begin{figure*}
  \centering
  \includegraphics[width=\textwidth]{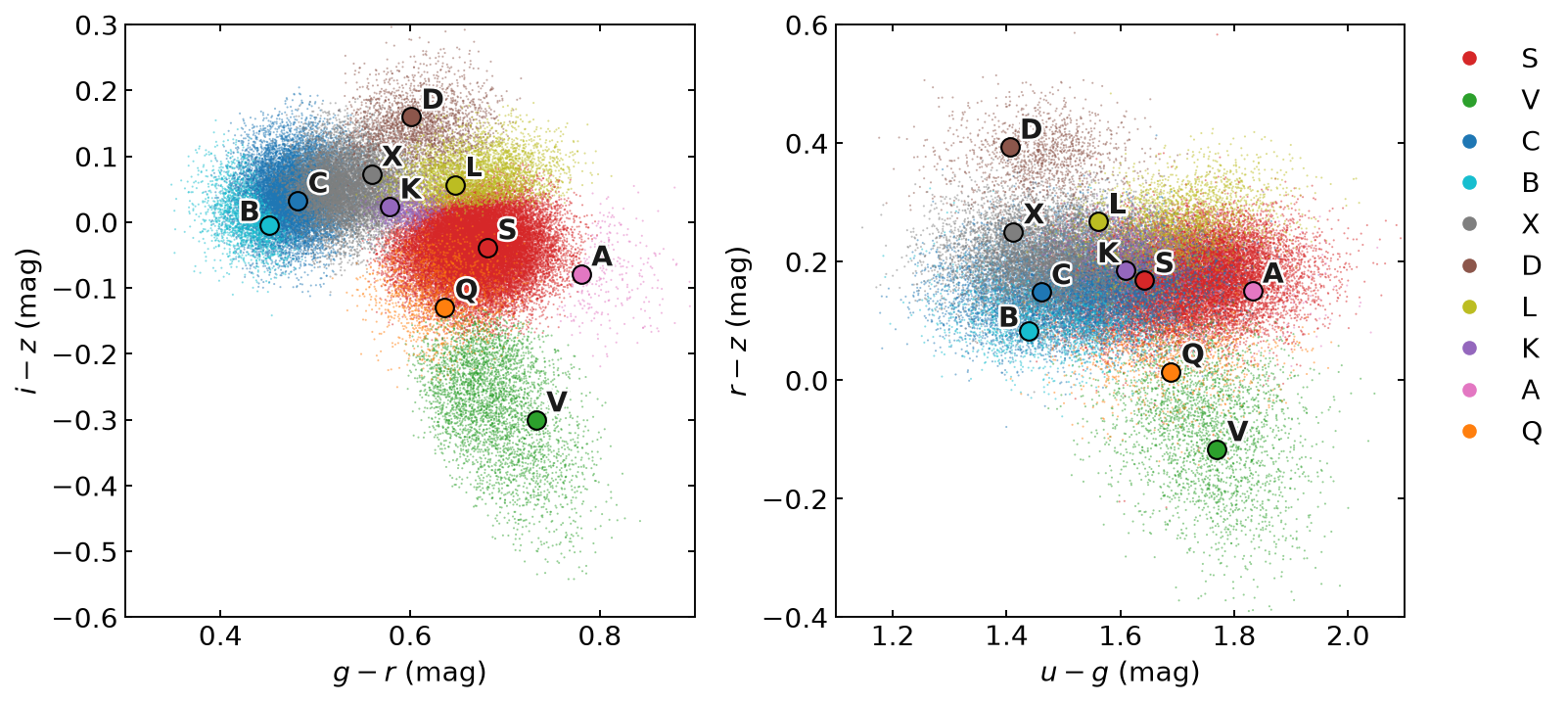}
  \caption{Color--color diagrams of classified asteroids. Left: \coloriz\ vs.\ \colorgr. Right: \colorrz\ vs.\ \colorug. Each point represents one asteroid, color-coded by its assigned taxonomic complex. Large labeled circles show the templates of the ten classes of \citet{2022A&A...665A..26M} that share their names with our complexes, integrated over the \sdss\ passbands. The template colors use the solar spectrum of \citet{2018ApJS..236...47W} and the offsets between the AB and native \sdss\ magnitudes in \filtu\ and \filtz.}
  \label{fig:colors_taxonomy}
\end{figure*}

\subsection{Classification method}\label{sec:classification_method}

We classify objects using a Bayesian generative classifier. Each taxonomic complex is described by a probability distribution in the four-dimensional color space $(\colorug, \colorgr, \colorri, \coloriz)$, and an asteroid is assigned to the complex that most probably produced its observed colors. We modeled the color distribution of each complex~$c$ as a multivariate normal (Gaussian) distribution $\mathcal{N}(\mathbf{x}\mid\boldsymbol{\mu}_c,\boldsymbol{\Sigma}_c)$, where $\mathbf{x}$ is a color vector, the mean vector $\boldsymbol{\mu}_c$ represents the typical (central) colors of the complex, and the $4\times4$ covariance matrix $\boldsymbol{\Sigma}_c$ describes the spread of its members and the correlations between color indices.

For each complex except Q (\Autoref{sec:training_sample}), the mean $\boldsymbol{\mu}_c$ was taken as the column-wise average of the training colors of complex~$c$, skipping missing values. The covariance $\boldsymbol{\Sigma}_c$ was computed from the complete-case rows, that is objects with all four colors available. The prior $\pi_c$, the probability of drawing an object of complex~$c$ before any color is measured, was based on its frequency in the training sample of \trainingsamplesize asteroids (\Autoref{tab:complexes}). To allow for possible selection biases, we increased the weights of B and X by 5 percentage points each and that of L by 1 percentage point. We then normalized all ten weights to sum to one. These increments were chosen heuristically, informed by published studies of the taxonomic distribution of asteroids \citep[e.g.,][]{2013Icar..226..723D, 2014Natur.505..629D, SergeyevCarry2021}. This approach follows the general direction of color- and spectrum-based probabilistic asteroid classifiers, while adopting a deliberately simple Gaussian model suitable for four-dimensional \sdss-system color space \citep{2018-AA-617-Popescu, 2022A&A...664A..51R, 2022A&A...665A..26M}.

Classification of each asteroid proceeds as follows. Let $\mathbf{x}$ denote the observed color vector and $\sigma$ the associated measurement errors, both of which may contain missing values. Only the subset of $d$ observed (non-missing) features is used for classification. The likelihood of the observed colors under class~$c$ is evaluated as
\begin{equation}\label{eq:likelihood}
  \mathcal{L}_c = \mathcal{N}\!\left(\mathbf{x}_\mathrm{obs}\;\middle|\;
    \boldsymbol{\mu}_{c,\mathrm{obs}},\;
    \Sigma_{c,\mathrm{obs}} + \mathrm{diag}(\boldsymbol{\sigma}_\mathrm{obs}^2)\right),
\end{equation}
where $\boldsymbol{\mu}_{c,\mathrm{obs}}$ and $\Sigma_{c,\mathrm{obs}}$ are the mean and covariance of class~$c$ marginalized to the observed dimensions, and $\mathrm{diag}(\boldsymbol{\sigma}_\mathrm{obs}^2)$ is the diagonal matrix of squared measurement uncertainties. This convolution with the measurement error effectively broadens the class distribution for noisier observations, naturally down-weighting uncertain measurements.

The posterior probability of class~$c$ is then obtained via Bayes' theorem:
\begin{equation}\label{eq:posterior}
  P(c \mid \mathbf{x}) = \frac{\pi_c\,\mathcal{L}_c}{\displaystyle\sum_{c'}\pi_{c'}\,\mathcal{L}_{c'}}\,.
\end{equation}

Here the index $c'$ in the denominator runs over all ten complexes, so that the normalization guarantees $\sum_c P(c\mid\mathbf{x})=1$. The computation is performed in log-space with a log-sum-exp normalization to avoid numerical underflow.

The likelihood of Eq.~(\ref{eq:likelihood}) is a normalized density and not a goodness of fit, which fixes how broad and narrow complexes compete. A Gaussian density carries the factor $|\Sigma_{c,\mathrm{obs}} + \mathrm{diag}(\boldsymbol{\sigma}_\mathrm{obs}^2)|^{-1/2}$, so a complex occupying a larger volume of color space has a lower density everywhere.
At equal Mahalanobis distance, that is at equal distance from the complex centroid measured in error-convolved standard deviations (Eq.~(\ref{eq:mahalanobis})), the narrower complex is therefore the preferred label, and a hypothetical complex of infinite spread would claim the lowest probability rather than the highest. This is the behavior one wants, since the alternative would let a sufficiently permissive complex absorb the whole catalog.

The preference is weaker than the class covariances alone would suggest, because the volume term is evaluated on the sum of the class and observational covariances. For most of our objects the observational term dominates that sum and largely equalizes the volumes, so the ranking of the complexes is set by the Mahalanobis distance and by the prior rather than by the class volumes.

\subsection{Rejection criteria}\label{sec:rejection}

Assigning every asteroid to its most probable complex would force a label even onto objects whose colors are poorly measured or genuinely unlike any training complex. To avoid such spurious classifications, we accepted the most probable complex only when the assignment was both \emph{confident} (one complex clearly dominates the posterior) and \emph{compatible} (the colors are statistically consistent with that complex). These requirements are imposed through the two criteria below, and an asteroid is labeled with its best complex~$c$ only if it satisfies both.

\begin{enumerate}
  \item \textbf{Confidence.} The maximum posterior probability must exceed a threshold,
  $P_\mathrm{max} = \max_c P(c\mid\mathbf{x}) \geq 0.5$.
  Since the posterior probabilities sum to unity over the ten complexes (Eq.~(\ref{eq:posterior})), this requires the best complex to be at least as probable as all other complexes combined. The criterion therefore rejects objects whose posterior is shared among several complexes, i.e., those lying in ambiguous, overlapping regions of color space.

  \item \textbf{Compatibility.} The squared Mahalanobis distance \citep{Mahalanobis1936} of the observed colors to the best-matching complex,
  \begin{equation}\label{eq:mahalanobis}
    \begin{split}
    D^2 = (\mathbf{x}_\mathrm{obs} - \boldsymbol{\mu}_{c,\mathrm{obs}})^\top
    \left(\Sigma_{c,\mathrm{obs}}^{\mathrm{tot}}\right)^{-1}
    (\mathbf{x}_\mathrm{obs} - \boldsymbol{\mu}_{c,\mathrm{obs}})
    \\
    \qquad
    \Sigma_{c,\mathrm{obs}}^{\mathrm{tot}} = \Sigma_{c,\mathrm{obs}} + \mathrm{diag}(\boldsymbol{\sigma}_\mathrm{obs}^2),
    \end{split}
  \end{equation}
  must not exceed the 95th percentile of the $\chi^2$ distribution with $d$ degrees of freedom, where $d$ is the number of observed colors. The Mahalanobis distance measures how far, in error-convolved standard deviations, an object lies from the complex centroid while accounting for the correlations between colors. Under the Gaussian model, $D^2$ of genuine members follows a $\chi^2_d$ distribution, so the 95th-percentile cut acts as a one-sided $5\%$ outlier test: it rejects the objects least compatible with even their best-matching complex, such as asteroids with unusual surface compositions or with residual photometric errors that place them outside the color region occupied by the training sample.
\end{enumerate}

Objects satisfying both criteria are labeled with their best complex. Those failing either one are labeled ``U'' (unclassified). Asteroids with fewer than two observed colors are not classified, as too few colors leave the posterior under-constrained. For numerical stability, the covariance in Eq.~(\ref{eq:mahalanobis}) (and in the likelihood of Eq.~(\ref{eq:likelihood})) is regularized by adding a small diagonal term ($10^{-8}$) before inversion.

\subsection{Classification results}\label{sec:classification_results}

The classification procedure described in \Autoref{sec:classification_method} and \Autoref{sec:rejection} was applied to all asteroids in the merged color catalog with at least two of the four adjacent color indices. This left \totalprocessed asteroids for taxonomic classification: \featuresfour with all four color indices available, \featuresthree with three, and \featurestwo with two.

Out of the \totalprocessed asteroids processed, \totalclassified (\classifiedfraction) received a taxonomic label, while the remaining \totalrejected (\unclassifiedfraction) failed one or both of the acceptance criteria defined in \Autoref{sec:rejection}. Asteroids with fewer than two adjacent color indices could not be evaluated at all, so the released catalog carries the label ``U'' (unclassified) for \totalunclassified objects in total. The two cases stay distinguishable there: the posterior probabilities, \texttt{d2} and \texttt{f\_info} are blank only for the objects that were never evaluated. The large unclassified fraction is expected: many faint asteroids have color uncertainties that broaden their error-convolved likelihoods to the point where no single complex dominates the posterior, or their colors place them in ambiguous regions between complexes.

An object can fail the posterior threshold for two different reasons. Its colors may be too uncertain for any complex to dominate, or they may be well measured and sit between two complexes that are spectrally adjacent. The first is noise, the second is a property of the surface, and a single label ``U'' hides the difference. We separate the second case by requiring that the object be well measured and that its two most probable complexes form one of twelve spectrally adjacent pairs, namely C/X, D/X, Q/S, L/X, K/L, L/S, S/V, K/X, K/S, B/C, A/S and Q/V, six of which are named directly by the two-letter classes of \citet{2009Icar..202..160D}. The object must also project onto the segment joining the two class centroids and lie close to it, at a distance compatible with $\chi^2$ on $d-1$ degrees of freedom. \totalpairclass asteroids meet these conditions. They receive a pair label of the form \texttt{c1/c2} and are counted as classified here. The remaining \totalsingleclass classified asteroids carry a single complex.

\Autoref{tab:classification_results} summarizes the distribution of classified asteroids among the ten complexes.
The two most populous complexes are S and C, followed by X. Together these three account for \scxfraction of all classified asteroids, consistent with the known dominance of silicate-rich, carbonaceous, and spectrally featureless objects in the main belt \citep{2013Icar..226..723D}.

\begin{table}
  \caption{Distribution of taxonomic classifications among the \totalclassified classified asteroids.}
  \label{tab:classification_results}
  \centering
  \begin{tabular}{lrr}
  \hline\hline
  Complex & $N$ & Percent \\
  \hline
  S  & 113,417 & 43.2 \\
  C  &  72,976 & 27.8 \\
  X  &  40,830 & 15.6 \\
  D  &   9,932 &  3.8 \\
  V  &   7,649 &  2.9 \\
  L  &   4,631 &  1.8 \\
  Q  &   3,928 &  1.5 \\
  B  &   3,387 &  1.3 \\
  A  &   1,583 &  0.6 \\
  K  &     767 &  0.3 \\
  \hline
  Intermediate &   3,246 &  1.2 \\
  \hline
  Total & \totalclassified & 100.0 \\
  \hline
\end{tabular}

  \tablefoot{The ``Intermediate'' row holds the asteroids lying between two adjacent complexes, which carry a pair label instead of a single one.}
\end{table}

\subsection{Color--color distributions}\label{sec:color_color}

Figure~\ref{fig:colors_taxonomy} shows the color--color diagrams for the classified asteroids in the \coloriz\ vs.\ \colorgr\ and \colorrz\ vs.\ \colorug\ planes. The major complexes occupy distinct but partially overlapping regions of color space \citep{2002-AJ-124-Ivezic, 2013Icar..226..723D, SergeyevCarry2021}. The S-complex asteroids exhibit redder \colorgr\ colors and mildly negative \coloriz\ values, consistent with silicate-rich spectra in which olivine and pyroxene produce the 1-$\mu$m absorption band sampled by the long-wavelength filters. The C and X complexes overlap substantially in \coloriz\ vs.\ \colorgr\ but are better separated in the \colorrz\ vs.\ \colorug\ plane, where ultraviolet information adds discriminating power because C- and X-complex spectra differ systematically in their short-wavelength slope and UV behavior \citep{2011Icar..212..682O, 2003-Icarus-162-Hendrix, Sergeyev2022, 2024A&A...686A..76T}. The V complex stands out with its strongly negative \coloriz\ values, consistent with the deep 1-$\mu$m pyroxene absorption band characteristic of basaltic surfaces \citep{2002-AJ-124-Ivezic, 2009Icar..202..160D, 2023MNRAS.519.2917O}. The D complex occupies the reddest region in both projections, as expected for the very red D-type population concentrated in the outer belt, Hilda, and Trojan populations \citep{2013Icar..226..723D, 2003Icar..164..104E, 2025A&A...702A.193F}.

\section{Discussion}\label{sec:discussion}

\subsection{Comparison to previous surveys}

The accepted classifications are dominated by the S, C, and X complexes, qualitatively matching the broad distributions
 reported by previous SDSS- and Gaia-based studies
 \citep[e.g.,][]{2010AA...510A..43C,2013Icar..226..723D,2026A&A...711A.167T}. Because the surveys have different selection functions, class definitions, and rejection criteria, their raw class fractions are not directly comparable and are not interpreted here as population abundances.

A key distinction of the present catalog is that it merges two independent photometric surveys, \sdss and \smss, into a single homogeneous dataset.
Merging the two surveys primarily increases the number of usable measurements, improves temporal and cadence sampling, and enables an independent cross-survey validation for objects observed by both surveys. It also adds objects, since \smss\ contributes \numb{\coloredasteroidsm} asteroids of which only \numb{\commonasteroids} are also measured by \sdss.
Furthermore, the inclusion of the \filtu-band photometry from both surveys provides ultraviolet color information (\colorug). The \filtu\ band is present in the SDSS Moving Object Catalog 4
\citep{2001-AJ-122-Ivezic, 2002-AJ-124-Ivezic}, but its signal-to-noise ratio is much lower than that of the \filtg, \filtr, \filti, and \filtz\ bands.
It was therefore commonly discarded in taxonomic analyses based on that catalog \citep{2008-Icarus-198-Parker, 2013Icar..226..723D}.
\citet{2010AA...510A..43C} are a notable exception. They retained the \filtu\ flux and showed that it carries taxonomic information.
We also retain it here. The ultraviolet index provides additional discriminating power because near-UV reflectance is sensitive to ferric-iron charge-transfer absorptions associated with hydrated silicates, as well as to UV spectral behavior linked to carbon-rich materials. This is particularly useful for separating low-albedo complexes that are less distinct in the visible alone, especially within the C-B-X region of taxonomic space \citep{2018arXiv180901148C}.

Compared to the SDSS-based taxonomy of \citet{SergeyevCarry2021} and \citet{Sergeyev2022},
which used color-index boundary regions, the present Bayesian Gaussian approach offers several advantages. First, it provides continuous posterior probabilities rather than hard class boundaries, enabling downstream studies to select subsamples at any desired confidence level. Second, the error-convolved likelihood naturally accounts for per-asteroid measurement uncertainties, avoiding the need for a uniform error cut. Third, the Mahalanobis rejection criterion provides a principled mechanism for identifying objects that do not belong to any of the modeled complexes.

\subsection{Classification confidence and completeness}

The \classifiedfraction acceptance rate should be interpreted as a consequence of the purity-oriented criteria defined in \Autoref{sec:rejection}, rather than as the completeness of the color catalog. Objects with ambiguous posteriors or colors incompatible with every modeled complex remain unclassified. Users may construct samples with different purity--completeness trade-offs from the released posterior probabilities and Mahalanobis distances. The catalog also releases, for every evaluated object, the share of the total variance contributed by the complex rather than by the measurement (\Autoref{tab:catalog_colors_taxonomy_columns}). A small value marks a classification carried by the prior rather than by the photometry, which the decision rule itself does not test.

Relaxing these criteria would increase the number of classified asteroids, but also the contamination between neighboring complexes. In particular, a lower posterior threshold would recover more objects near the C/X boundary, while increasing confusion between these spectrally similar classes. Relaxing the Mahalanobis criterion alone does not help the rare complexes, because it is applied only after the most probable class has been chosen, and these complexes are already lost at that step. Their recovery is governed by the class priors, and reweighting them trades purity for completeness. We therefore recommend selecting subsamples on the basis of the reported posterior probabilities and Mahalanobis distances according to the needs of a given science case.

Objects assigned to the ``U'' class arise for two distinct reasons, and the decision rule of \Autoref{sec:rejection} separates them exactly.
Of the \numb{\totalprocessed} processed asteroids, \numb{29.1}\% fail the posterior threshold alone, \numb{13.2}\% fail the Mahalanobis criterion alone, and \numb{3.7}\% fail both. A further \numb{0.7}\% fall below the posterior threshold because they lie between two adjacent complexes and carry a pair label instead.
The first group is the expected one. Its colors are the least precise in the catalog, with a median \colorug\ uncertainty of \numb{0.55} mag against \numb{0.21} mag for the classified objects, and it is the faintest of the four groups. These are the objects that lie in overlapping regions of color space, especially among the C, B, and X complexes, where broadband photometry provides limited discrimination.
The second group behaves in the opposite way. Because $D^2$ is evaluated on the sum of the class and the observational covariance, a large uncertainty moves an object toward acceptance, so only well-measured objects can be rejected as incompatible. The median \colorug\ uncertainty of this group is \numb{0.16} mag, smaller than that of the classified sample, and its median absolute magnitude is comparable.
The largest median standardized residual occurs in \colorug\ (\numb{$-1.09$}), followed by \coloriz\ (\numb{$+0.77$}). The medians in \colorri\ and \colorgr\ are \numb{$-0.48$} and \numb{$+0.16$}. These systematic offsets suggest limitations in the adopted Gaussian representation of the taxonomic complexes. The \sm\ transformation of \Autoref{sec:color_comp} is not the main cause, since only \numb{4.0}\% of this group is measured by \sm\ alone, against \numb{9.4}\% of the classified sample.
A Mahalanobis rejection should therefore not be read as evidence of an unusual composition by itself, because it also reflects how well the fitted Gaussians describe the catalog colors (\Autoref{sec:gaussian_limitations}).
The inclusion of the \colorug index helps reduce the degeneracy between primitive complexes, but does not remove it completely.

These criteria do not act evenly across the complexes, and their effect grows as objects become fainter.
We measured this with a Monte Carlo experiment on the fitted Gaussian model of \Autoref{sec:classification_method}, whose per-complex centroids, covariances, and priors are released with the catalog (\Autoref{sec:appendix}). Objects were drawn from each fitted complex, degraded with color-error vectors resampled from the catalog itself, and passed through the decision rule of \Autoref{sec:rejection} unchanged. The error vectors were drawn from catalog objects sharing the distribution of semi-major axis of the complex under test. This conditioning is necessary because the observed precision depends on heliocentric distance as much as on size. At a fixed absolute magnitude $H$ between \numb{15.5} and \numb{16.5}, an asteroid near $a=\numb{3.2}$~au is observed \numb{1.8}~mag fainter than one near $a=\numb{2.2}$~au, and its \colorug\ uncertainty is three times larger, \numb{0.26} against \numb{0.08}~mag. The resulting recovery rate, defined as the fraction of objects of a given complex that the classifier returns in that same complex, is listed in \Autoref{tab:class_confidence}. The experiment is described in full in \Autoref{sec:recovery_table}, including the number of realizations, the binning, and the resampling rule.

No single limiting magnitude describes the catalog. The decline is gradual, and its steepness differs by more than an order of magnitude between complexes. The broad complexes S and C keep a recovery rate above \numb{0.4} over the whole magnitude range. The narrow ones fall much earlier. L drops below \numb{0.1} beyond $H=\numb{16}$, and K is already down to \numb{0.04} in the 15--16 bin. K never reaches a recovery of one half at any brightness, including the brightest objects in the catalog, and Q reaches it only in the two bins with $H<\numb{15}$.

In the Gaussian simulations, among the objects the classifier accepts, the fraction that truly belongs to the assigned complex stays between \numb{0.58} and \numb{0.98} for every complex except K, which falls to \numb{0.40} for $16<H<17$. The lost objects do not scatter at random. For $16<H<17$ the dominant destination is S for K, L, and Q, taking \numb{44}, \numb{58}, and \numb{34}\% of them, and C for B and X, taking \numb{60} and \numb{31}\%. Narrow complexes lose posterior probability to the broad complex nearest to them in color, which is the mechanism identified in the families of \Autoref{sec:families}.

Part of this effect is geometric rather than spectral. The K complex is concentrated in the Eos region near $a=\numb{3.0}$~au, so at a given size its members are among the faintest objects in the catalog. Its recovery rate is therefore low for two independent reasons, a small separation from S in color and an observing distance that degrades that color.

\begin{figure}
  \centering
  \includegraphics[width=\columnwidth]{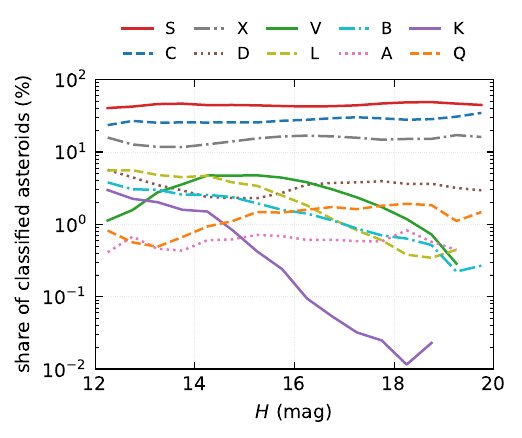}
  \caption{Observed share of each taxonomic complex as a function of absolute magnitude $H$. The shares are fractions of the asteroids with a single-complex classification in each bin. The vertical axis is logarithmic, so that the narrow complexes remain visible. Bins containing fewer than \numb{200} objects are not shown. These are raw catalog fractions, uncorrected for the recovery rates of \protect\Autoref{tab:class_confidence}, and the decline of the narrow complexes toward faint magnitudes reflects the classification rather than the underlying population.}
  \label{fig:complex_share_vs_H}
\end{figure}

Figure~\ref{fig:complex_share_vs_H} shows the consequence in the catalog itself. The shares of S, C, and X stay nearly flat across eight magnitudes, while every narrow complex declines steeply. The K share falls from \numb{3.0}\% at $H\simeq\numb{12}$ to \numb{0.02}\% or less beyond $H=\numb{18}$, and the L share from \numb{5.5}\% to \numb{0.4}\%. The magnitude at which each curve turns over follows the recovery rate of that complex, so the decline is produced by the classification and not by the population. Users of the catalog should treat the shares of the narrow complexes as lower limits at faint magnitudes, and should not read the disappearance of a rare class toward small sizes as a compositional gradient.

We also tested the single-complex decision against held-out spectroscopic labels in the training sample (\Autoref{sec:cross_validation}). Most objects received a single label, and about four in five of those labels agreed with spectroscopy. The narrow complexes behave as in the simulations. The classifier misses many of their members, but the L and Q assignments it makes are mostly correct (\Autoref{tab:spectroscopic_precision}).

For follow-up selection, the posterior of the assigned complex and the identity and probability of its nearest competitor should be considered together. In the validation sample, agreement with spectroscopy rose from about one half for accepted labels with posteriors between 0.5 and 0.6 to almost complete agreement for posteriors of at least 0.9. The pooled rate depends on the class mix. A rare-complex assignment should be treated as a candidate for spectroscopic confirmation.

\subsection{Limitations of the Gaussian model}\label{sec:gaussian_limitations}

Representing each broad taxonomic training group with a single multivariate Gaussian is necessarily a simplification. The X group combines several X-like spectral subclasses, while the S complex spans a continuum of silicate compositions, including variations in olivine-to-pyroxene ratio. These distributions may therefore be non-Gaussian or multimodal. Mixture or hierarchical models could capture this internal structure more faithfully, but would require larger and more uniformly sampled training sets.

For the least populated complexes (K, L, and B), the cleaned sample contains only \numb{15} to \numb{26} asteroids per complex (\Autoref{tab:complexes}), so their covariance matrices are necessarily uncertain. The Q covariance rests on \numb{39} asteroids, \numb{12} of them with all four colors, and it is regularized toward the S covariance (\Autoref{sec:training_sample}). The classification also accounts for measurement uncertainties as described in \Autoref{sec:classification_method}. As a result, assignments to these narrow complexes should be interpreted with particular caution for faint objects: increasing photometric uncertainties can shift posterior probability toward broader neighboring complexes, contributing to the apparent leakage of narrow-class members, such as K-complex asteroids, into X-, C-, or S-like classifications in the color--color and family diagrams (\Autoref{sec:color_color}, \autoref{fig:eos_family}).

The class priors adopted in \Autoref{sec:classification_method} depend on the composition of the training sample and the adopted weight adjustments. Bright S-, C-, and X-complex asteroids are overrepresented in the spectroscopic sample. Therefore, the classifications inherit part of this selection bias, and the complex fractions in \Autoref{tab:classification_results} should not be interpreted as an unbiased census of the population.

A further limitation concerns the \colorug\ index of the \sm\ objects. The \sdss\ \filtu\ band is broader than its \sm\ counterparts, and it spans both the \sm\ \filtu\ and \filtv\ filters. The \sm\ \colorug\ values are therefore not measured directly, but derived through the transformation described in \Autoref{sec:color_comp}. This adds a systematic term to the color index that carries most of the discriminating power between the primitive complexes. Objects classified from \sm\ photometry alone rely on a transformed near-UV index, whereas \sdss\ objects do not.

\subsection{Albedo consistency by taxonomic complex}\label{sec:albedo_consistency}

\begin{figure}
  \centering
  \includegraphics[width=0.45\textwidth]{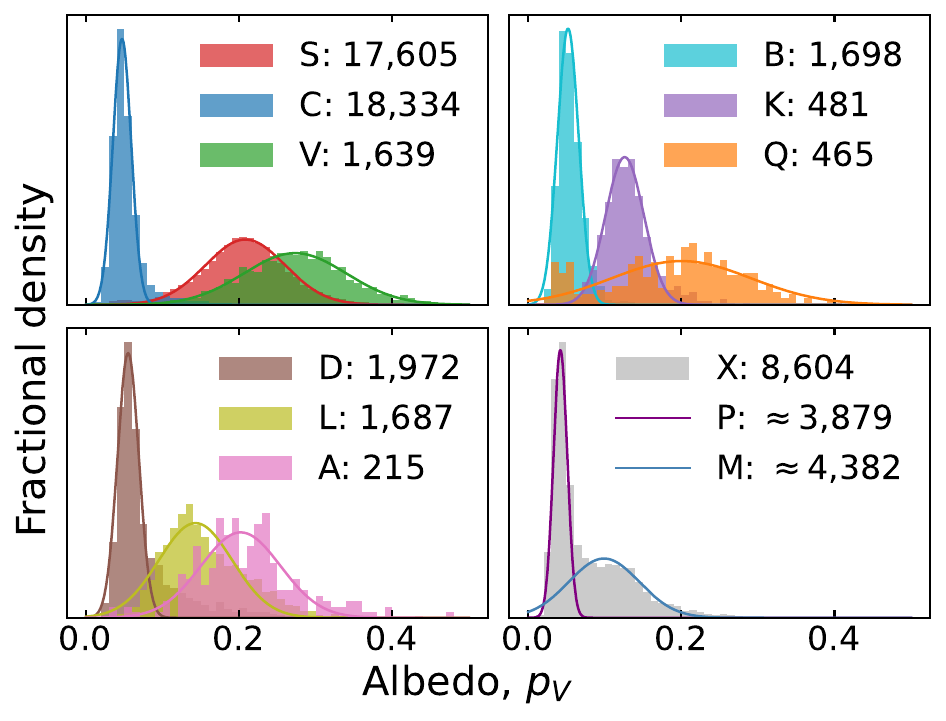}
  \caption{Albedo distributions of classified asteroids by taxonomic complex. The X-complex distribution is shown together with P- and M-type reference distributions to illustrate the broad range of albedos represented by spectrally similar X-like objects.}
  \label{fig:albedo_distributions_by_complex}
\end{figure}

The classifier developed here uses only broadband colors, and visual albedo is not included in the likelihood evaluation or in the rejection criteria.
The albedo distributions therefore provide an independent check on the physical consistency of the inferred populations.
We cross-matched the classified asteroids with geometric-albedo measurements from \citet{2011ApJ...741...68M} and \citet{2023A&A...671A.151B}, and obtained \numb{61,256} matched objects. The distributions and the fits use the \numb{52,700} of them whose assignment rests on the photometry rather than on the prior, that is those with $f_\mathrm{info}>\numb{0.1}$ (\Autoref{sec:appendix}). Figure~\ref{fig:albedo_distributions_by_complex} shows the normalized distribution for each complex, with the match count reported on each histogram. We fitted a Gaussian to each distribution, and \Autoref{tab:albedo_complexes} lists the resulting values.
The classifications recover the albedo ordering expected from thermal-infrared catalogs, and they recover it on the correct absolute scale. Primitive C-, B-, and D-complex asteroids are concentrated at low albedos, between $p_V=\numb{0.047}$ and \numb{0.055}, whereas the silicate-rich S complex and the V, A, and Q complexes occupy systematically brighter distributions, from \numb{0.200} to \numb{0.273} \citep{2011-ApJ-741-Mainzer, 2022A&A...665A..26M}. The L and K complexes lie at intermediate albedos, \numb{0.143} and \numb{0.126}, consistent with their transitional spectral behavior.

\begin{table}
  \caption{Geometric albedo of each taxonomic complex.}
  \label{tab:albedo_complexes}
  \centering
  \begin{tabular}{lrrr}
  \hline\hline
  Complex & $N$ & $p_V$ & $\sigma(p_V)$ \\
  \hline
  S  &  17,605 & 0.208 & 0.052 \\
  C  &  18,334 & 0.047 & 0.012 \\
  B  &   1,698 & 0.052 & 0.014 \\
  X  &   8,604 & \multicolumn{2}{c}{two components:} \\
  \quad P-like  &         & 0.042 & 0.009 \\
  \quad M-like  &         & 0.099 & 0.046 \\
  D  &   1,972 & 0.055 & 0.014 \\
  V  &   1,639 & 0.273 & 0.067 \\
  L  &   1,687 & 0.143 & 0.048 \\
  K  &     481 & 0.126 & 0.025 \\
  A  &     215 & 0.202 & 0.052 \\
  Q  &     465 & 0.200 & 0.091 \\
  \hline
\end{tabular}

  \tablefoot{The values are from a Gaussian fit to the distributions of \Autoref{fig:albedo_distributions_by_complex}. Albedo is not used by the classifier, so these values are an independent check rather than a property of the classification. $N$ is the number of classified asteroids of that complex with a published albedo. $p_V$ is the center of the fitted Gaussian and $\sigma(p_V)$ its width, that is the spread of albedos within the complex and not the uncertainty of the center. The X complex is fitted with two components, so its count is given once and is not divided between them.}
\end{table}

The X complex was introduced by \citet{2002Icar..158..146B} and extended into the near-infrared by \citet{2009Icar..202..160D}. It comprises the X, Xc, Xe, Xk, and Xn classes, which are characterized by broadly similar, largely featureless visible-near-infrared spectra and are defined without using albedo information.
Because the X complex merges the Tholen E-, M-, and P-types once albedo information is removed, a color-only X assignment is by construction albedo-degenerate.
Therefore, a multimodal albedo distribution is expected and clearly visible here for classifications based on X-like visible color.
The grouping adopted here follows the conventional EMP construction. The Tholen E, M, and P classes are all mapped to X (\Autoref{sec:training_sample}). The X complex therefore contains a mixture of E-, M-, and P-like objects, and its albedo distribution reflects that compositional diversity.
We fitted the X-complex albedo distribution with a two-component Gaussian model, which recovers a low-albedo component centered on $p_V=\numb{0.042}$, consistent with P-like objects, and a mid-albedo component centered on $p_V=\numb{0.099}$, consistent with M-like objects (\Autoref{tab:albedo_complexes}). The two overlap substantially, the M-like component being more than four times as wide as the P-like one. This overlap is expected because, by construction, a color-only X assignment is albedo-degenerate and the two populations are separated by albedo alone.
The X histogram must therefore be interpreted in the context of this custom mapping. Individual X-like objects require an externally derived geometric albedo for finer physical interpretation.

\subsection{Near-ultraviolet colors as a proxy for aqueous alteration in the C complex}
\label{sec:hydration}\label{sec:smss_uv}

\begin{figure}
  \centering
  \includegraphics[width=0.45\textwidth]{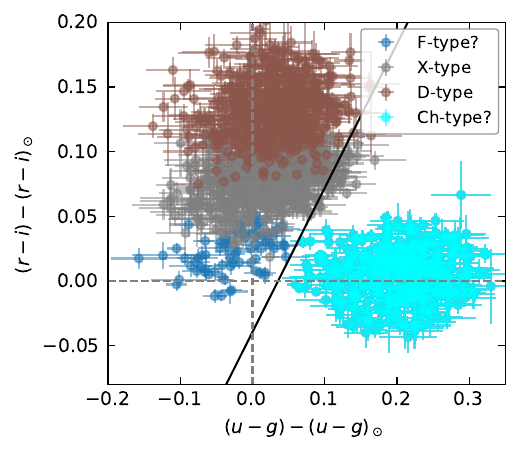}
  \caption{Color--color diagram of C-, X-, and D-complex asteroids. The \colorug\ index is a broadband measure of near-UV suppression relative to the visible continuum. The blue points indicate F-like objects with comparatively flat near-UV continua, while the cyan points indicate C-like objects with stronger near-UV suppression consistent with Fe-bearing hydrated silicates. Following \citet{2023A&A...672A.189T}, the F-like locus should not be interpreted as necessarily anhydrous, because CI/Ryugu-like hydrated material can show shallow near-UV absorption.
  The axes show the wavelength-normalized colors, corrected for the solar color. Only objects with a classification probability above \numb{0.95} and color uncertainties below \numb{0.05} mag are shown. The dashed lines mark the solar color. The solid line is the simple cut used to color the points, placed at \colorug\ $-$ \colorri\ $=\numb{0.04}$ mag. It is a guide to the eye rather than a physically calibrated boundary, and the underlying distribution is continuous across it.
  }
  \label{fig:ug_vs_ri_CXD}
\end{figure}

Aqueous alteration of primitive asteroids can produce phyllosilicates whose spectral effects are seen indirectly at visible and near-ultraviolet wavelengths. The broad, shallow absorption band near $0.7\,\mu\mathrm{m}$, attributed to $\mathrm{Fe}^{2+}$--$\mathrm{Fe}^{3+}$ charge transfer, defines the Ch and Cgh classes, which commonly also exhibit stronger OH absorption near $3\,\mu\mathrm{m}$ \citep{1994-Icarus-111-Vilas, 2012-Icarus-221-Rivkin,2014Icar..233..163F,2015-AJ-150-Rivkin}. The $0.7\,\mu\mathrm{m}$ band is therefore a useful marker of Fe-bearing, CM-like phyllosilicates, but its absence does not imply an anhydrous surface \citep{2023A&A...672A.189T}. However, the $0.7\,\mu\mathrm{m}$ absorption lies between the \filtr and \filti bands, so the \colorri\ index is not a reliable hydration indicator. Our sample confirms this directly. The spectroscopic Ch asteroids are indistinguishable from the C asteroids in \colorri, while separating in \colorug\ and \coloriz\ (\Autoref{sec:training_sample}).

\begin{figure}
  \centering
  \includegraphics[width=\columnwidth]{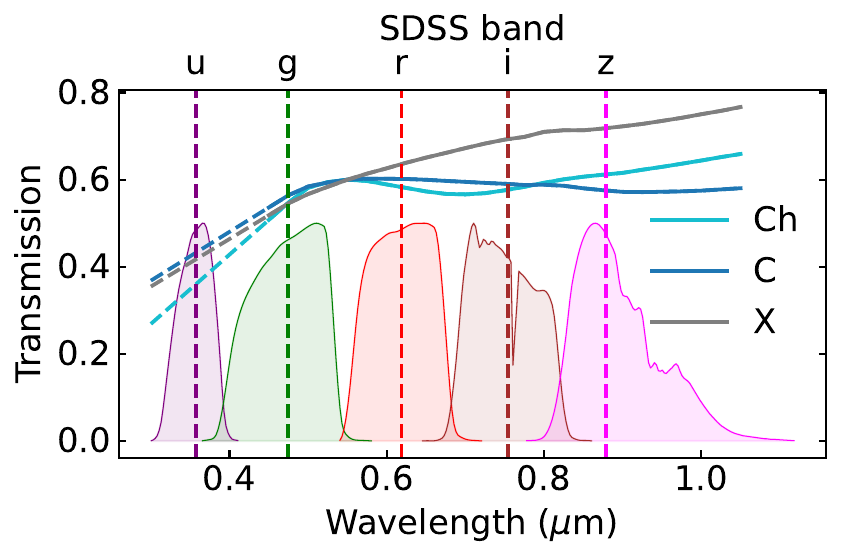}
  \caption{Placement of the \sdss\ filters relative to the visible--near-infrared reflectance spectra of the C and X complexes and the Ch class. Shaded curves are the \sdss\ \filtu, \filtg, \filtr, \filti, and \filtz\ response functions, each normalized to a common peak. The vertical dashed lines and the top axis mark their central wavelengths. Solid lines are the complex template spectra \citep{2022A&A...665A..26M}, normalized near unity and vertically offset (and, for C and Ch, scaled) for clarity. Gray dashed lines extrapolate each spectrum linearly into the near-UV, below the wavelength coverage of the templates. The figure illustrates that the \filtu\ band samples the near-UV region where the hydrated Ch spectrum departs from the C and X continua, motivating the use of the \colorug\ index as an indirect proxy for aqueous alteration (\protect\Autoref{sec:hydration}).}

  \label{fig:sdss_filters_CChX}
\end{figure}

Near-ultraviolet absorption provides a complementary, indirect broadband proxy for hydrated minerals. Reduced near-UV reflectance is commonly associated with Fe--O charge-transfer absorption in altered, iron-bearing materials and correlates statistically with infrared hydration indicators \citep{1996M&PS...31..321H,2023A&A...672A.189T,2024A&A...686A..76T}. In particular, \citet{2023A&A...672A.189T} showed, using the Eight-Color Asteroid Survey (ECAS) and \sdss spectrophotometry together with meteorite spectra, that near-UV absorption correlates with the $2.7\,\mu\mathrm{m}$ OH-band depth. \citet{2025A&A...693A.140T} extended this analysis to primitive collisional families. They found that the near-UV absorption varies systematically from family to family, and that it is particularly sensitive to the interlayer iron of phyllosilicates. This supports the use of the \filtu band, and therefore \colorug, as a tracer of near-UV suppression associated with phyllosilicates (see \Autoref{fig:sdss_filters_CChX}). These features remain indirect indicators of hydration, while quantitative measurements of structural OH or water require spectroscopy in the $2.7$--$3.2\,\mu\mathrm{m}$ region.

After correcting for the solar colors\footnote{\url{https://www.sdss3.org/dr8/algorithms/ugrizVegaSun.php}}, we compared the wavelength-normalized \colorug\ and \colorri\ colors of the C-, X-, and D-complex objects in our catalog (\Autoref{fig:ug_vs_ri_CXD}). The C-complex objects show a qualitative separation into two groups. Objects with a comparatively flat near-UV continuum occupy the region consistent with F-type asteroids in the Tholen taxonomy. Objects with enhanced \colorug\ absorption occupy the region expected for C- and Ch-like surfaces. They are candidates for Fe-rich hydrated material, which only spectroscopy near $0.7\,\mu\mathrm{m}$ and $3\,\mu\mathrm{m}$ can confirm. This group does not separate cleanly into distinct C and Ch classes, but instead likely traces a relatively smooth distribution of altered, iron-bearing surfaces within the C complex.

The two surveys sample this region differently, and the \sm\ filters add to what \sdss\ alone can measure. \sdss\ has one broad \filtu\ band, while \sm\ splits the same range into a narrower \filtu\ and a \filtv. The transformation of \Autoref{sec:color_comp} uses the mean of the two \sm\ bands and therefore discards the color $u-v$ itself, which has no \sdss\ counterpart. On the \numb{420} asteroids of the training sample (\Autoref{sec:training_sample}) that have both an averaged \sdss\ \colorug\ and an \sm\ $u-v$, we found no statistically significant difference in the ability of the two colors to distinguish C from X asteroids. For the \numb{59} C and \numb{77} X asteroids of this sample, the area under the receiver operating characteristic curve is \numb{0.66} for $u-v$ and \numb{0.65} for \colorug. The difference is \numb{0.01}, with a 95\% confidence interval of $[-0.10, +0.12]$. Among all spectroscopically classified asteroids with an \sm\ $u-v$, the primitive complexes form an ordered sequence, bluest for the D complex and reddest for the Ch types, whose spectra show the $0.7\,\mu\mathrm{m}$ band. The Ch types are redder than the C asteroids by \numb{$0.029 \pm 0.006$}~mag. The difference between the ensemble medians is significant, and a redder $u-v$ means a steeper decline toward the near-ultraviolet, the sense expected if the suppression traces aqueous alteration. The spread within each complex is nearly three times that separation, so $u-v$ orders ensembles of a few hundred objects but does not classify a single one.

These near-UV results do not depend on the transformation of the \sm\ colors. \sdss\ alone provides the \colorug\ color of almost all asteroids that have one, and of more than nine in ten of those measured to better than \numb{0.05} mag. Using the objects measured to better than \numb{0.05} mag in each survey separately, the spectroscopic Ch asteroids are redder than the C asteroids in \colorug\ by about \numb{0.05} mag in both \sdss\ and \sm, and in both surveys the 95\% interval excludes zero. In \colorri\ they differ by less than \numb{0.01} mag. The split of the C complex in \Autoref{fig:ug_vs_ri_CXD} is unchanged with \sdss\ colors alone. \sm\ alone measures too few such C asteroids at this precision for a separate test. The ordering of the primitive complexes in $u-v$ uses native \sm\ colors and no transformation at all.

This interpretation should be treated as a broadband photometric proxy rather than direct evidence for structural $\mathrm{OH}$, water abundance, or the hydrated fraction of the sample. The observed separation instead identifies C-complex objects whose near-UV behavior is consistent with altered material. At the same time, F-like objects with shallow near-UV absorption should not be treated as necessarily dry: Ryugu and CI-like materials show that Mg-rich phyllosilicates, magnetite abundance, grain size, organic material, and space weathering can weaken or mask the near-UV signature \citep{2023A&A...672A.189T}. The spread in this region may therefore reflect both hydration state and intrinsic compositional diversity within the broad C complex \citep{2022A&A...665A..26M}.

\begin{table*}
\centering
\caption{Fixed-effect phase-color slopes from SDSS epochs.}
\label{tab:phase_color_slopes}
\setlength{\tabcolsep}{3.5pt}%
\begin{tabular}{lrrrcrrrcrrr}
  \hline\hline
   & \multicolumn{3}{c}{Primitive (C, B, D)} & & \multicolumn{3}{c}{X (E, M, P)} & & \multicolumn{3}{c}{Silicate (S, A, V, Q)} \\
  \cline{2-4}\cline{6-8}\cline{10-12}
  Color & $\beta_c$ & $N_{\mathrm{obs}}$ & $N_{\mathrm{ast}}$ & & $\beta_c$ & $N_{\mathrm{obs}}$ & $N_{\mathrm{ast}}$ & & $\beta_c$ & $N_{\mathrm{obs}}$ & $N_{\mathrm{ast}}$ \\
   & [$10^{-3}$ mag deg$^{-1}$] & & & & [$10^{-3}$ mag deg$^{-1}$] & & & & [$10^{-3}$ mag deg$^{-1}$] & & \\
  \hline
  $u-g$ & $0.68 \pm 0.47$ & $6,953$ & $1,704$ & & $2.80 \pm 0.55$ & $2,329$ & $637$ & & $4.38 \pm 0.25$ & $13,344$ & $3,367$ \\
  $u-r$ & $0.80 \pm 0.41$ & $7,380$ & $1,780$ & & $1.44 \pm 0.72$ & $2,466$ & $667$ & & $4.68 \pm 0.23$ & $14,355$ & $3,535$ \\
  $u-i$ & $2.04 \pm 0.46$ & $7,294$ & $1,764$ & & $3.60 \pm 0.51$ & $2,452$ & $664$ & & $6.74 \pm 0.33$ & $14,288$ & $3,524$ \\
  $u-z$ & $3.40 \pm 0.57$ & $6,349$ & $1,513$ & & $5.74 \pm 0.55$ & $2,125$ & $569$ & & $6.45 \pm 0.31$ & $12,751$ & $3,143$ \\
  $g-r$ & $-0.57 \pm 0.09$ & $53,170$ & $12,062$ & & $-0.63 \pm 0.14$ & $29,655$ & $7,184$ & & $-0.02 \pm 0.05$ & $104,354$ & $23,505$ \\
  $g-i$ & $1.27 \pm 0.09$ & $47,613$ & $10,759$ & & $1.07 \pm 0.15$ & $26,119$ & $6,325$ & & $1.91 \pm 0.06$ & $99,670$ & $22,300$ \\
  $g-z$ & $3.32 \pm 0.19$ & $19,721$ & $4,410$ & & $2.86 \pm 0.25$ & $8,730$ & $2,091$ & & $2.22 \pm 0.09$ & $49,447$ & $11,106$ \\
  $r-i$ & $1.79 \pm 0.07$ & $56,849$ & $12,177$ & & $1.58 \pm 0.09$ & $32,713$ & $7,450$ & & $1.85 \pm 0.04$ & $120,973$ & $25,690$ \\
  $r-z$ & $3.46 \pm 0.13$ & $21,809$ & $4,707$ & & $3.12 \pm 0.27$ & $9,804$ & $2,272$ & & $2.01 \pm 0.09$ & $55,589$ & $11,979$ \\
  $i-z$ & $1.73 \pm 0.13$ & $21,281$ & $4,599$ & & $1.51 \pm 0.22$ & $9,560$ & $2,220$ & & $0.17 \pm 0.10$ & $55,229$ & $11,867$ \\
  \hline
\end{tabular}

  \tablefoot{The slopes were estimated separately for the primitive (C, B, D), X, and silicate (S, A, V, Q) groups. The X complex is listed on its own because it merges the Tholen E, M, and P classes and is therefore not primitive as a whole (\Autoref{sec:albedo_consistency}). Slopes $\beta_c$ are given in units of $10^{-3}$ mag deg$^{-1}$, with bootstrap uncertainties.}
\end{table*}

\subsection{Color variation with phase angle}\label{sec:phase_color}

The catalog spans a broad range of solar phase angles, with most observations below $30^\circ$. We tested for phase-dependent color changes \citep{2012Icar..220...36S, 2019Icar..324...41B, 2021Icar..35414094M} using repeated measurements from a single survey at a time. We use SDSS epochs for the ten-index fit in Table~\ref{tab:phase_color_slopes}. This choice removes any contribution to a slope from a color offset between surveys observing an asteroid at different phase angles. On the same asteroids, \sm\ epoch pairs give systematically different slopes in several optical colors, so we do not combine the surveys in this fit. The effect on the merged colors is given in \Autoref{sec:color_merged}.

For asteroid $j$ observed at epoch $i$, the color was modeled as
\[
c_{ij} = a_j + \beta_c \alpha_{ij} + \epsilon_{ij},
\]
where $c_{ij}$ is the color index, $\alpha_{ij}$ is the phase angle, $a_j$ is an asteroid-specific intercept, and $\beta_c$ is the phase-color slope shared by the asteroids within a given compositional group. The residual term $\epsilon_{ij}$ collects everything the model does not describe. It contains the photometric uncertainty of the epoch color, together with the intrinsic color scatter of the asteroid caused by rotation and by aspect changes. It is assumed to have zero mean and to be uncorrelated with the phase angle. Equivalently, the fit was performed after subtracting the weighted mean color and phase angle of each asteroid,
\[
c_{ij} - \bar{c}_j =
\beta_c\left(\alpha_{ij} - \bar{\alpha}_j\right) + \epsilon_{ij}.
\]
This fixed-effect formulation estimates the phase trend from within-asteroid color changes and avoids bias from the intrinsic color differences among asteroid populations.

Only asteroids with at least two valid epoch-level color measurements whose phase angles differ by at least $3^\circ$ were used for a given color index. We retained positive color uncertainties up to 0.10 mag and used inverse-variance weights with a floor of 0.01 mag. The same weights were used to compute the per-asteroid mean colors and phase angles in the within-asteroid centering.
Because changes in color with phase angle differ among taxonomic complexes \citep{2021Icar..35414094M, 2022A&A...657A..80A, 2024A&A...685A..29A}, we split the sample into three groups: primitive (C, B, D), X, and silicate (S, A, V, Q) asteroids.
The X complex is kept apart rather than folded into the primitive one. It merges the Tholen E, M, and P classes (\Autoref{sec:albedo_consistency}), so only its P-like component is primitive, while the M- and E-like components are not.
Group membership uses single-complex catalog labels with posterior probability above 0.6. For each slope we estimated the uncertainty by resampling whole asteroids 300 times.

\begin{figure*}
  \centering
  \includegraphics[width=\textwidth]{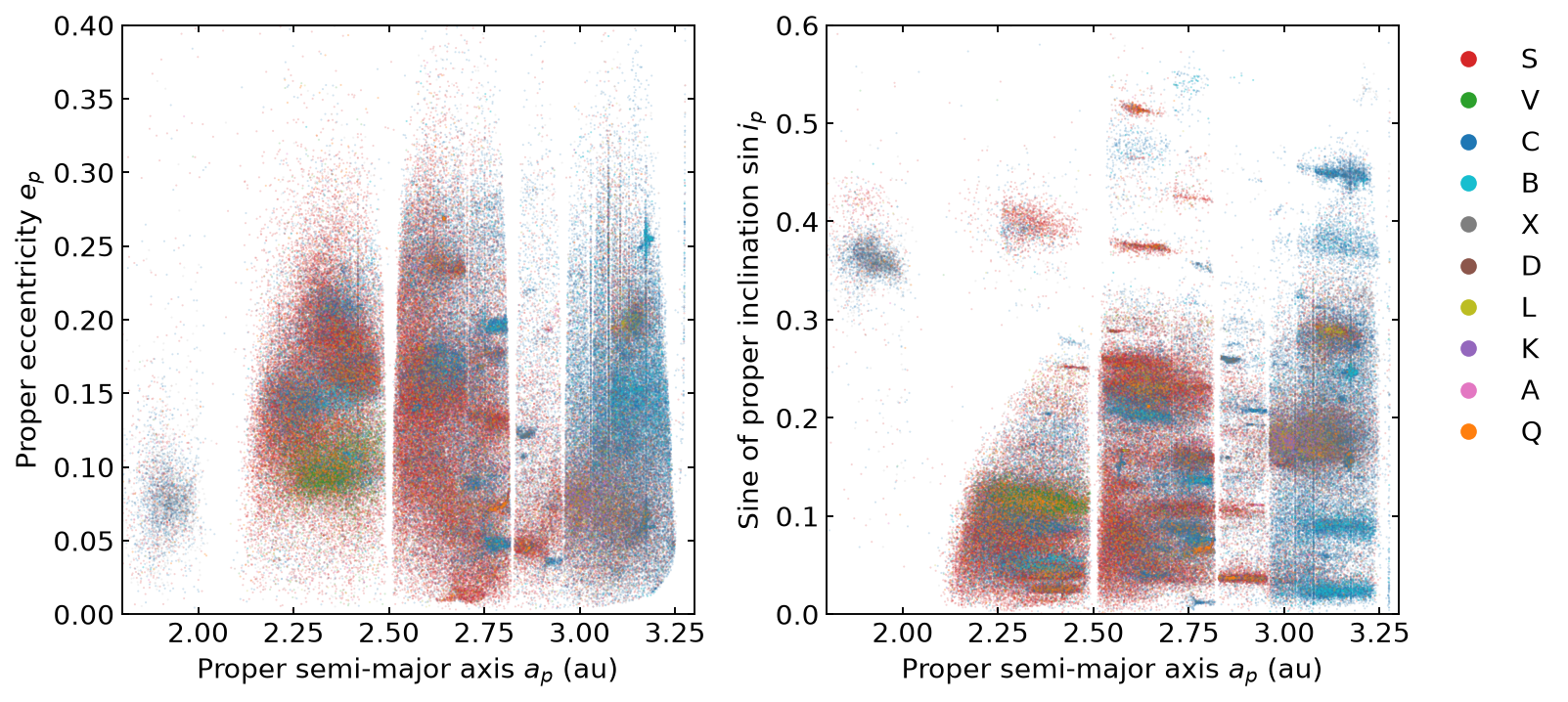}
  \caption{Proper orbital-element distributions of classified asteroids, color-coded by assigned taxonomic complex. Left: proper eccentricity versus proper semi-major axis. Right: sine of proper inclination versus proper semi-major axis.
  }
  \label{fig:asteroid_orbits_by_complex}
\end{figure*}

The sign and magnitude of the phase dependence vary with color (Table~\ref{tab:phase_color_slopes} and Fig.~\ref{fig:phase_color_slopes}). In \colorgr\ the primitive and X groups become bluer with increasing phase angle, while the silicate slope is consistent with zero. The strongest silicate slopes involve the \filtu\ band. In \colorug\ the slope is small for the primitive group, intermediate for X, and largest for the silicate group, $4.38\pm0.25$ mmag deg$^{-1}$. This near-UV contrast is consistent with a stronger phase dependence for silicate-rich surfaces \citep{2012Icar..220...36S, 2019Icar..324...41B, 2021Icar..35414094M, 2022A&A...657A..80A, 2024A&A...685A..29A, 2025Icar..43616577C}.

Fitting S and C separately gives the same contrast. In \colorug\ the S slope is about five times steeper than the C slope (Table~\ref{tab:phase_sc}). The same ordering occurs within both DR17 and Stripe~82. Grouping does affect some indices. For example, the S-only \coloriz\ slope is steeper than the silicate-group value, and the paired 95\% bootstrap interval of the difference excludes zero.

We averaged the catalog colors without a phase correction. To estimate the possible color change across repeated observations, we multiplied each SDSS group slope by the within-asteroid phase-angle span for that index. Across the four adjacent classification indices, the largest change at the median span is below \numb{0.04} mag, for silicate \colorug, and it stays below \numb{0.08} mag at the 90th-percentile span. In the other three indices it is below \numb{0.02} mag at the median span. These values are smaller than the corresponding median catalog uncertainties (\Autoref{sec:color_merged}). Comparison with a spectrum at a different phase angle depends on the difference from the asteroid's mean observing angle. For example, a linear extrapolation from the typical mean observing angle of about $10^\circ$ to zero phase would shift silicate \colorug\ by about \numb{0.05} mag.

\subsection{Orbital distribution of taxonomic complexes}\label{sec:orbital_distribution}

Figure~\ref{fig:asteroid_orbits_by_complex} shows the distribution of the classified asteroids in proper semi-major axis versus eccentricity and inclination.
Proper orbital elements are from \citet{2019EPSC...13.1671N}, retrieved with \ssodnet \citep{2023A&A...671A.151B}.
The diagram recovers the broad radial compositional structure of the main belt: S-complex asteroids dominate much of the inner and middle belt, while the relative contribution of C- and X-complex objects increases toward larger semi-major axes. This trend is consistent with the long-recognized transition from more silicate-rich inner-belt populations to more primitive, lower-albedo material in the outer belt \citep{1982-Science-216-Gradie, 1989-AsteroidsII-Gradie, 2003-Icarus-162-Mothe-Diniz, 2014Natur.505..629D}. This large-scale structure is also consistent with recent Gaia DR3 reflectance-based classifications, which recover the dominance of S-complex objects in the inner and middle belt and the increasing contribution of primitive complexes toward larger heliocentric distances \citep{gaia3-spectra, 2026A&A...711A.167T}.

Several complexes also show localized orbital concentrations. The V complex is concentrated mainly in the inner belt,
 as expected for basaltic asteroids associated with the Vesta region and related dynamical pathways
 \citep{1993-Science-260-Binzel, 1995Icar..115....1X, 2008Icar..198...77M}. D- and L-complex objects are comparatively sparse in the inner belt and are more prominent at larger semi-major axes, where redder primitive populations become more common. The color-coded orbital distribution therefore provides a population-level check on the photometric classifications. The assigned complexes reproduce the expected large-scale compositional gradient and reveal family-like overdensities in proper-element space.

The Hungaria region provides a sharper test of the mapping of the E class onto X (\Autoref{sec:training_sample}). Hungaria asteroids are the classical reservoir of E-type objects, so that mapping predicts an excess of X-complex assignments there and no excess of L. This is what we find. Among the \numb{3547} Hungarias with a single-complex classification the X complex accounts for \numb{45.6}\% of the objects against \numb{15.6}\% in the catalog as a whole, an enrichment of a factor \numb{2.9}, while the L complex accounts for \numb{0.28}\% against \numb{1.84}\%. Of the \numb{27} spectroscopic E-type asteroids that receive a single-complex label, \numb{21} are assigned to X and none to L. Albedo, which the classifier never sees, confirms the identification. The \numb{83} Hungarias assigned to X that have a published albedo have a median $p_V=\numb{0.56}$, against $p_V=\numb{0.05}$ for the X complex as a whole, and \numb{99}\% of them exceed $p_V=\numb{0.30}$. This high median albedo supports the expected enrichment of the region in E-type asteroids.

\subsection{Asteroid families and taxonomic homogeneity}\label{sec:families}

Asteroid families were first recognized as concentrations of asteroids in orbital-element space by \citet{1918-AJ-31-Hirayama} and are interpreted as fragments produced by the collisional disruption of a common parent body \citep{2015-AsteroidsIV-Nesvorny}. For a recent review of their identification and evolution, see \citet{2022CeMDA.134...34N}.
The taxonomic classifications presented here provide a useful diagnostic of the compositional homogeneity of these dynamical groupings.
A family produced by the breakup of a homogeneous parent body should be dominated by a single taxonomic complex, whereas a mixed taxonomic distribution may point to overlapping families, background interlopers, or genuine heterogeneity of the parent body.
Broadband colors have already been used in this way. \citet{2020IAUGA..30...21S} tested 56 large families in the color--albedo plane, combining \sdss\ colors with WISE albedos, and found about a quarter of them to be non-homogeneous. \citet{2023LPICo2851.2338S} applied the same approach to the families dominated by M-type members.

\begin{figure}
  \centering
  \includegraphics[width=0.48\textwidth]{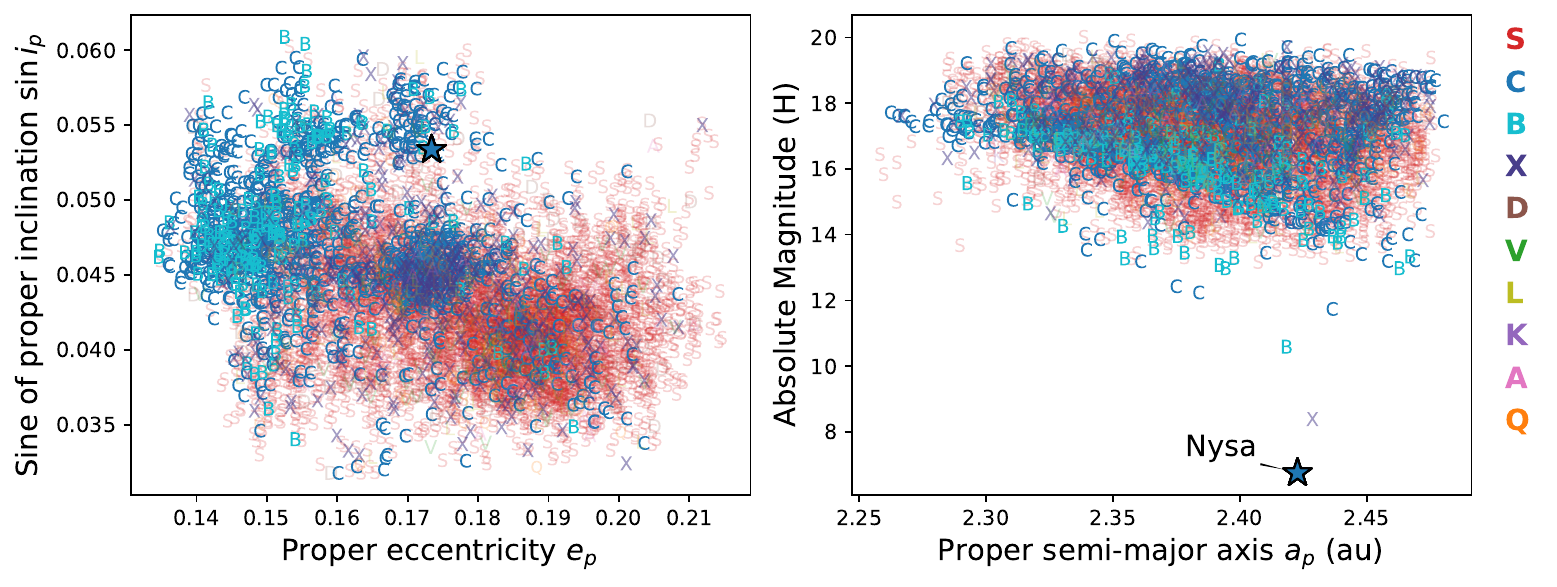}
  \caption{Classified members of the Nysa--Polana complex. Left: sine of proper inclination versus proper eccentricity. Right: absolute magnitude $H$ versus proper semi-major axis. Colors give the taxonomic complex. The star marks (44) Nysa.}
  \label{fig:nysa_polana_family}
\end{figure}

We examined several well-known families by cross-matching the family membership lists of \citet{2024ApJS..274...25N} and \citet{2014Icar..239...46M} with our classified catalog. The Nysa--Polana complex illustrates the value of combining dynamical and taxonomic information. It has long been recognized as an overlapping system rather than a single compositionally homogeneous family \citep{2001Icar..152..225C}, with distinct silicate and primitive groupings superposed in the same proper-element region. Our classification recovers this broad structure: an S-complex population concentrated at larger eccentricities, and a primitive component at lower eccentricities dominated by C- and B-complex objects, corresponding to the Polana--Eulalia complex. These groups occupy partially separated loci that are not cleanly isolated by orbital elements alone (\autoref{fig:nysa_polana_family}). Notably, (44) Nysa itself, an E-type asteroid with a featureless spectrum and high albedo, is assigned to the C complex by our color-only classifier ($p = 0.72$), illustrating the albedo degeneracy of featureless X-like spectra discussed in \Autoref{sec:albedo_consistency}. A re-analysis of the observations of \citet{2016Icar..266...57D} using a solar analog calibrated in the near-UV removed an artificial near-UV absorption and changed the dominant classification of the Polana--Eulalia sample from B to F type \citep{2022A&A...664A.107T}. Our characterization of the primitive components is consistent with dedicated spectroscopic and spectrophotometric studies of the Polana--Eulalia complex \citep{2016Icar..266...57D,2016Icar..274..231P,2022A&A...664A.107T,2025Icar..42516322M}.

\begin{figure}
  \centering
  \includegraphics[width=0.48\textwidth]{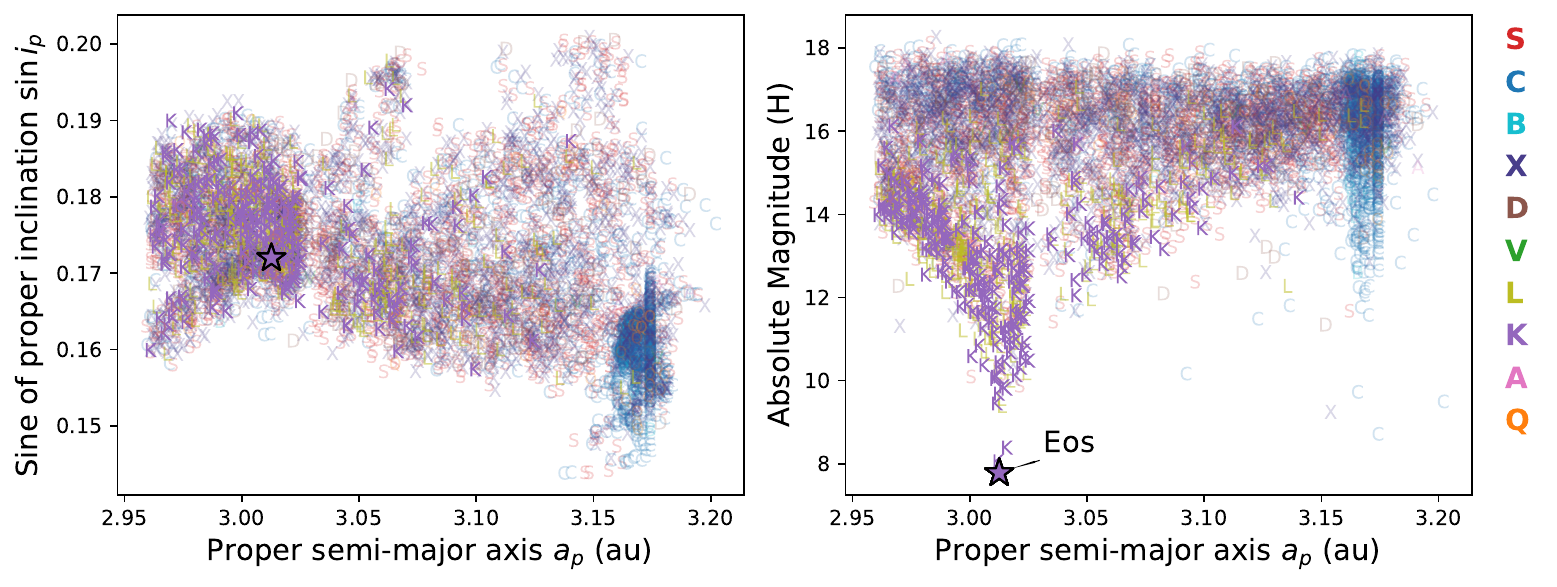}
  \caption{Classified members of the Eos family. Left: sine of proper inclination versus proper semi-major axis. Right: absolute magnitude $H$ versus proper semi-major axis. Colors give the taxonomic complex. The star marks (221) Eos.}
  \label{fig:eos_family}
\end{figure}

The Eos family provides a complementary example. Eos is classically associated with the K-complex
 \citep{2009Icar..202..119C, 2018-Icarus-299-Hanus, 2026A&A...711A.167T}, and the largest member, (221) Eos, is indeed assigned to the K complex in our catalog. Many fainter Eos members, however, are assigned to the broader X and C complexes, while the K classifications are concentrated among the brighter objects (\Autoref{fig:eos_family}). This mixture should not be interpreted as a true compositional gradient. Although it may contain real interlopers, it is partially an artifact of the Bayesian approach: as photometric uncertainties grow, the model inherently biases toward broad complexes with larger color-space volumes (S, C, and X) at the expense of narrower classes such as K.

Nevertheless, part of the C-complex contamination appears to be real. The C-complex members are not distributed randomly over the family, but form a compact concentration near $a \approx 3.17$~au at the outer edge of the Eos region (\autoref{fig:eos_family}). That concentration can be identified. Its median proper elements, $a=\numb{3.169}$~au, $e=\numb{0.062}$, and $\sin i=\numb{0.161}$, coincide with those of the Veritas family, \numb{3.170}, \numb{0.062}, and \numb{0.160}, a C-type family that lies immediately beyond the outer edge of Eos \citep{2003ApJ...591..486N, 2017MNRAS.469.4400C}. The next nearest family is more than an order of magnitude farther away in scaled proper-element distance. The identification is confirmed by two quantities the classification never uses. The \numb{1135} C-complex objects between $a=\numb{3.15}$ and \numb{3.19}~au have a median albedo of \numb{0.050} and median colors that match those of the classified Veritas members to within \numb{0.004}~mag in all
 four indices, whereas the K-complex core of Eos has an albedo of \numb{0.127} and differs in every color. Their median $H$ is also no fainter than that of the remaining C-complex members of Eos, so the concentration is not a product of the magnitude-dependent leakage described above. The outer part of the Eos membership list therefore absorbs a halo of the Veritas family, rather than a primitive component of Eos itself. Halos of this kind are a general property of family membership lists, and the separation between family and background is less sharp than it appears \citep{2018NatAs...2..549D}.

\begin{figure}
  \centering
  \includegraphics[width=0.45\textwidth]{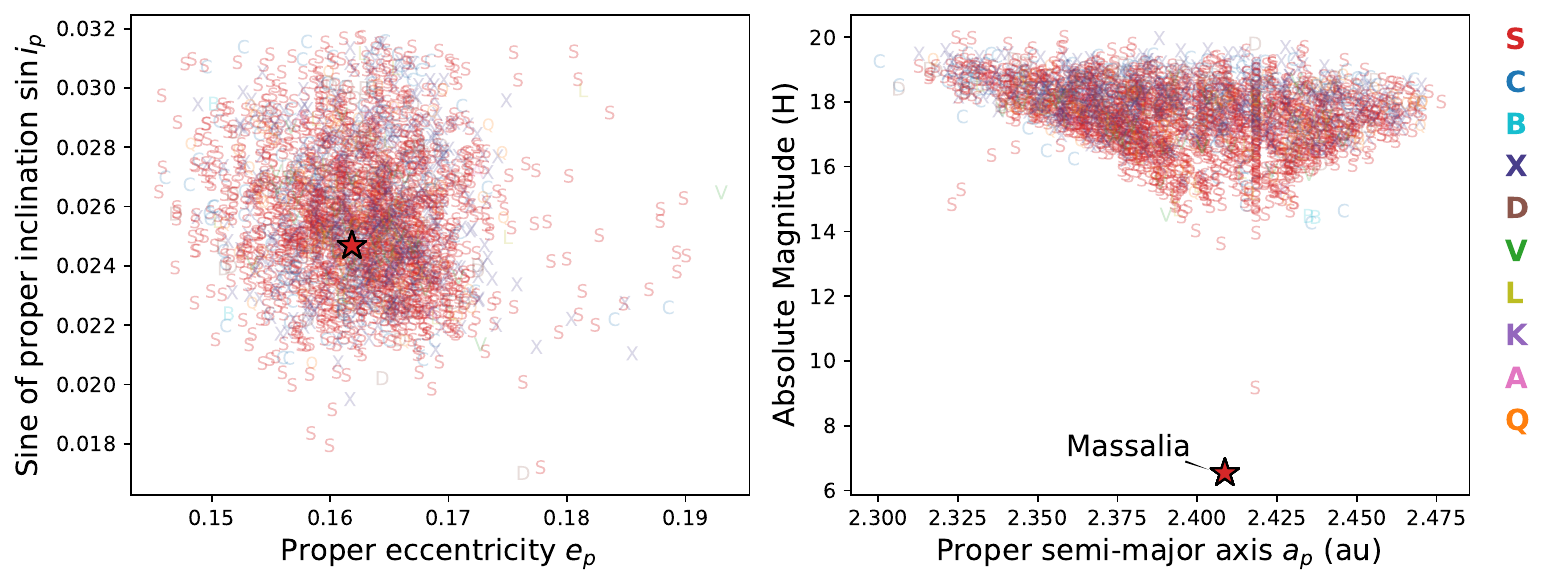}
  \caption{Classified members of the Massalia family. Left: sine of proper inclination versus proper eccentricity. Right: absolute magnitude $H$ versus proper semi-major axis. Colors give the taxonomic complex. The star marks (20) Massalia.}
  \label{fig:massalia_family}
\end{figure}

The Massalia family provides an example of a compositionally homogeneous silicate family. Located in the low-inclination part of the inner belt, it consists of small fragments ejected from the S-type asteroid (20) Massalia, which retains most of the mass of the system \citep{2006-Icarus-182-Vokrouhlicky, 2015-AsteroidsIV-Nesvorny}, and it has recently been identified as the most plausible source of ordinary L~chondrites, the most abundant class of meteorite falls \citep{2024Natur.634..561M}. Our classifications support this homogeneity (\autoref{fig:massalia_family}): (20) Massalia itself is assigned to the S complex with a posterior probability of $0.98$, and S-complex objects account for $\approx 82\%$ of the classified members brighter than $H = 16$, with only sparse C-, X-, and B-complex interlopers. Toward fainter magnitudes, the S-complex share decreases to $\approx 63\%$, mainly in favor of X-complex assignments. As in the Eos family, this trend reflects the uncertainty-driven migration of posterior probability toward broad, featureless regions of color space rather than genuine compositional structure.

\begin{figure}
  \centering
  \includegraphics[width=0.45\textwidth]{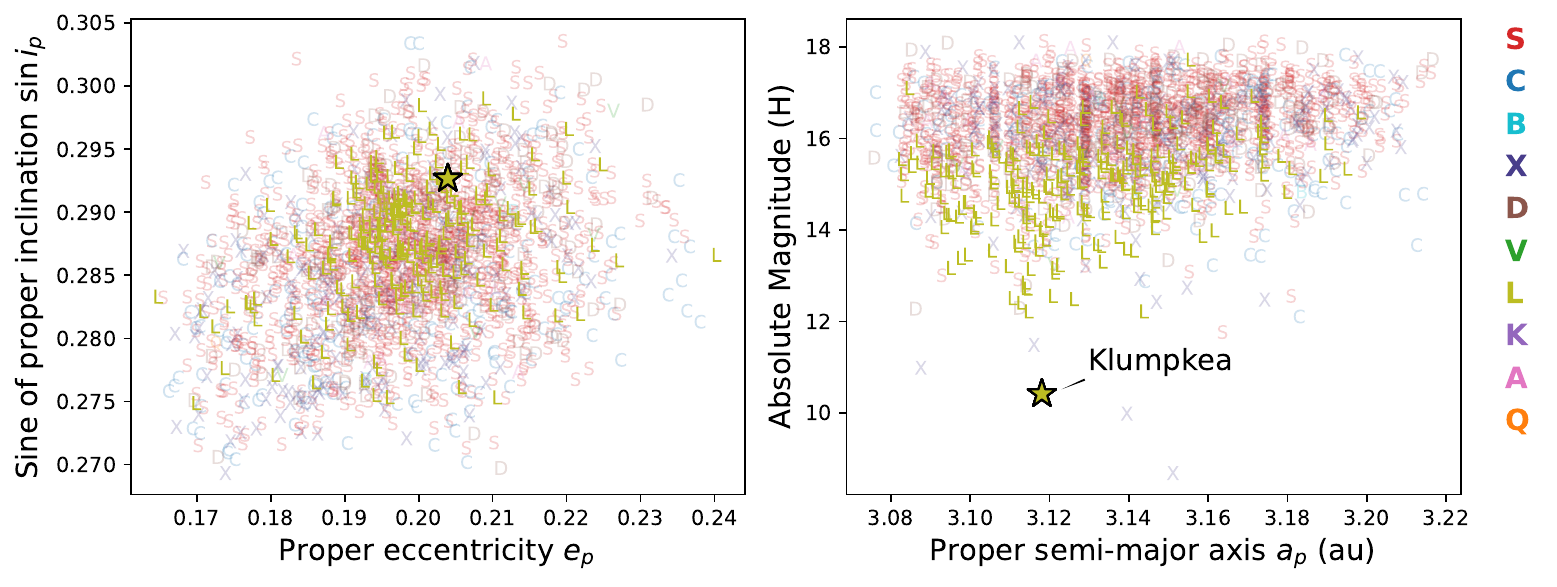}
  \caption{Classified members of the Tirela/Klumpkea family. Left: sine of proper inclination versus proper eccentricity. Right: absolute magnitude $H$ versus proper semi-major axis. Colors give the taxonomic complex. The star marks (1040) Klumpkea, the largest member.}
  \label{fig:tirela_family}
\end{figure}

The Tirela/Klumpkea and Watsonia families include L-type members associated with the Barbarian polarimetric class. The Barbarian behavior was discovered by \citet{2006Icar..180..565C} on (234) Barbara. Barbarians are characterized by unusually extended negative-polarization branches and large inversion angles, typically $25^\circ$--$30^\circ$, and their peculiar polarimetric behavior has been linked to Fe-bearing spinel and calcium--aluminum-rich inclusions
\citep{2008Sci...320..514S,2018Icar..304...31D,2023PSJ.....4...93M,2024ApJ...967L..11G}. This association, however, does not imply that every dynamical member of these families, or every L-type asteroid, is a confirmed Barbarian. Spectral analogs of the Barbarians are found among the CO and CV chondrites, whose calcium--aluminum-rich inclusions supply the spinel required by the polarimetric behavior \citep{2023A&A...676A..94M}.

\citet{2024AA...688A.221B} used Gaia DR3 reflectance spectra to refine the membership of the Tirela/Klumpkea L-type family. Their spectral selection recovered halo members, rejected likely interlopers, and identified a small group of objects incorrectly linked to the family by dynamics alone. In our broadband-color catalog, L-complex assignments are concentrated among the brighter Tirela/Klumpkea members, whereas many fainter objects are assigned to the S, D, C, or X complexes (\autoref{fig:tirela_family}). This behavior is consistent with the difficulty of isolating L-type spectra using visible colors alone, especially in a region where the background includes both redder and low-albedo populations. Tirela/Klumpkea therefore illustrates the complementary role of the present catalog: it can highlight family-scale color structure, but robust L-family membership requires combining broadband colors with spectra, albedos, and proper-element clustering.

\begin{figure}
  \centering
  \includegraphics[width=0.48\textwidth]{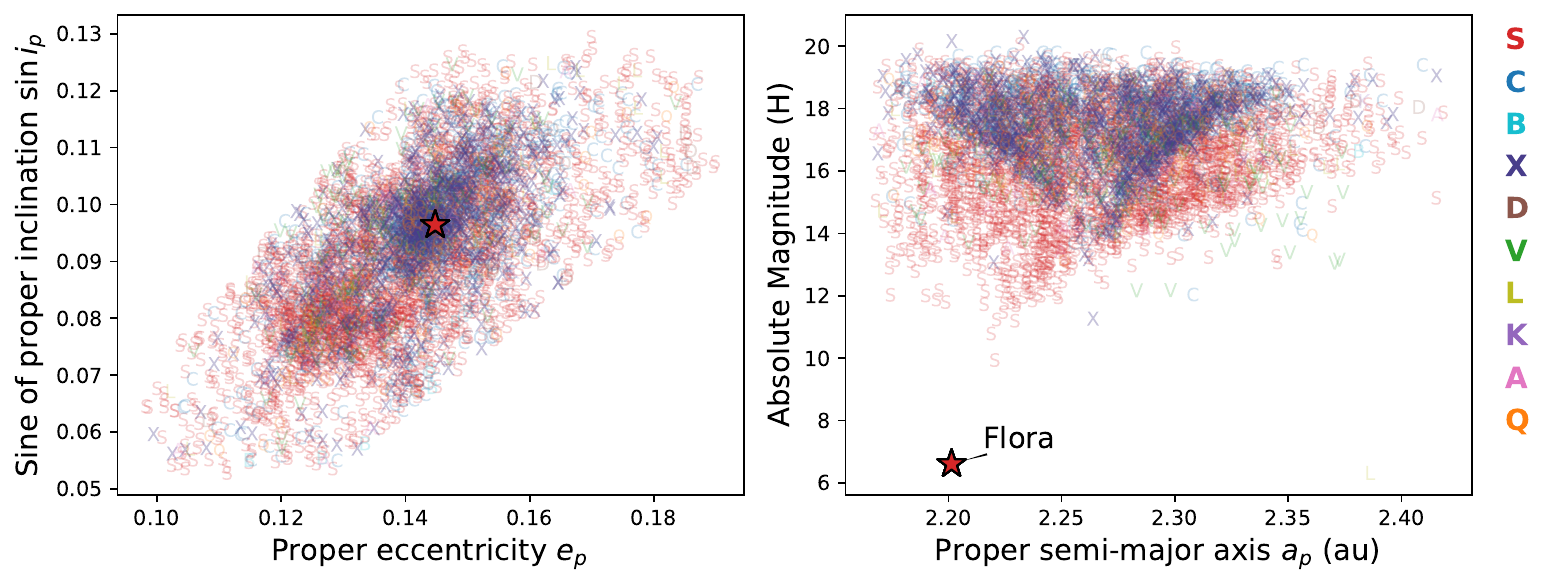}
  \caption{Classified members of the overlapping Flora and Baptistina families. Left: sine of proper inclination versus proper eccentricity. Right: absolute magnitude $H$ versus proper semi-major axis. Colors give the taxonomic complex. The star marks (8) Flora.}
  \label{fig:flora_family}
\end{figure}

The Flora and Baptistina families overlap almost completely in proper-element space. In the family classification of \citet{2015-AsteroidsIV-Nesvorny}, Baptistina is not treated as a separate family, but as a subpopulation of the Flora family. The same grouping is adopted in the more recent family catalogs \citep{2024ApJS..274...25N, 2026Icar..44316768N}. We therefore analyze their merged membership (\autoref{fig:flora_family}). The region is dominated by the S complex, consistent with the classification of (8) Flora itself and with the LL-chondrite-like composition reported for the Flora family \citep{2008Natur.454..858V}. We find no color-based evidence for a compositionally distinct Baptistina component: the taxonomic mixtures of the two membership lists are nearly identical, and the X- and C-complex assignments are concentrated among the faint members (median $H \approx 17.7$) throughout the family core rather than in a spatially distinct group. This lack of contrast agrees with mineralogical studies indicating that the Baptistina parent body has an LL-chondrite-like silicate composition similar to Flora, rather than a carbonaceous one \citep{2011Icar..216..184R}. The sparse V-complex objects scattered across the region are consistent with fugitives from the nearby Vesta family \citep{2008Icar..198...77M}.

The families examined here illustrate a single, quantifiable pattern. In the families associated with narrow complexes, the fraction of members recovered in the expected complex decreases steeply with absolute magnitude: from 14\% to below 1\% for K-types in Eos, and from 37\% to 2\% for L-types in Tirela, between the brightest ($H < 15$) and faintest ($H > 16$) bins. The lost probability migrates almost entirely into the three broad complexes, whose combined share rises in step, from 64\% to 92\% in Eos and from 55\% to 84\% in Tirela. Nysa--Polana, Flora--Baptistina, and Massalia provide the control cases: because their expected compositions already consist of broad complexes, the fraction recovered in the expected complexes stays at 86--93\% across the same bins, with no comparable brightness trend. This contrast indicates that the faint-end class mixtures seen in \autoref{fig:eos_family} and \autoref{fig:tirela_family} are dominated by the systematic leakage of posterior probability from narrow complexes toward the larger color-space volumes of S, C, and X as photometric uncertainties grow (\Autoref{sec:gaussian_limitations}), rather than by compositional gradients, although genuine interlopers contribute at all brightnesses. The two families are not special cases. \Autoref{tab:class_confidence} measures the same effect on the catalog as a whole, \autoref{fig:complex_share_vs_H} shows it in the catalog composition, and both single out K and L as the worst affected. Eos is the extreme case because its position in the outer belt adds an observing distance penalty to an already small color separation.

Family-level taxonomic studies should therefore use the posterior probabilities, color uncertainties, and, where available, albedo or spectroscopic information before interpreting minority classes as physical subpopulations.

\begin{figure}
  \centering
  \includegraphics[width=0.48\textwidth]{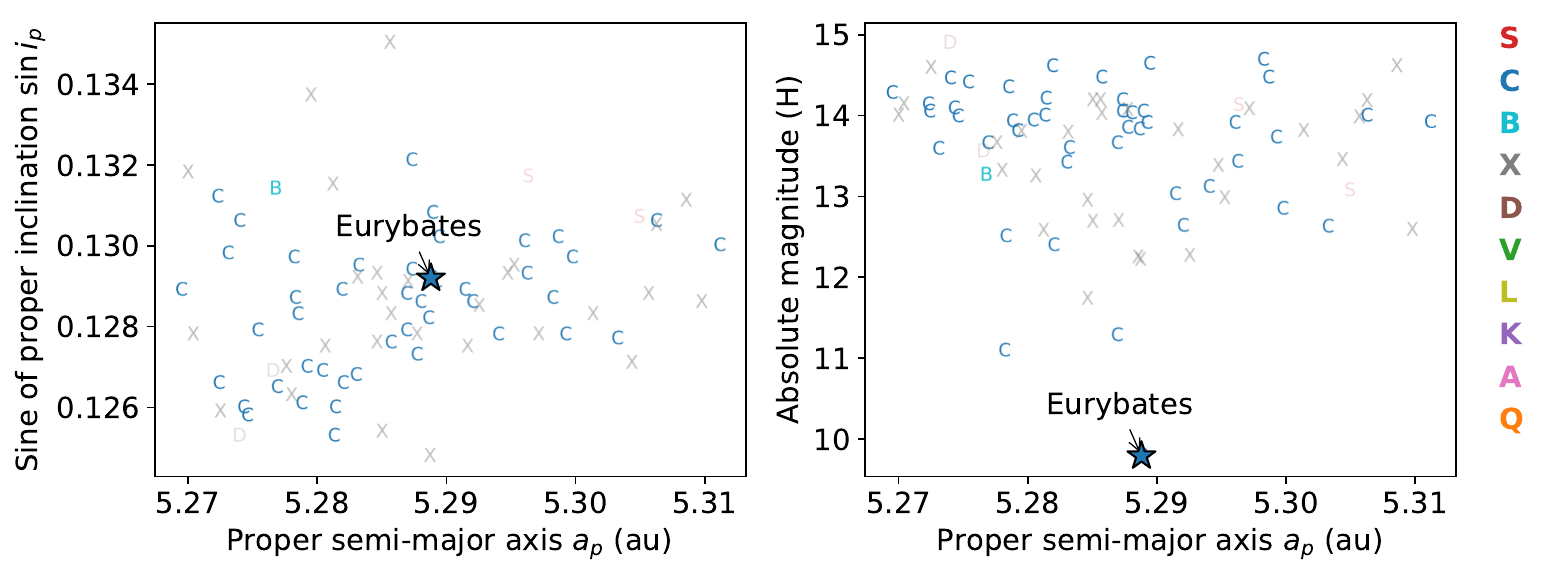}
  \caption{Classified members of the Eurybates family. Left: sine of proper inclination versus proper semi-major axis. Right: absolute magnitude $H$ versus proper semi-major axis. Colors give the taxonomic complex. The star marks (3548) Eurybates.}
  \label{fig:eurybates_family}
\end{figure}

The same test extends beyond the main belt. Eurybates stands out among the Jupiter Trojan families for its C-like members, in a population otherwise dominated by D types \citep{2004Icar..172..221F, 2007Icar..190..622F}. It is also a target of the Lucy mission. Its membership is not covered by the proper-element catalog used above, so both the membership and the proper elements were taken from \ssodnet\ \citep{2023A&A...671A.151B}. Of the \numb{291} members, \numb{173} appear in our color catalog, \numb{157} have enough colors to be evaluated, and \numb{84} are classified (\Autoref{fig:eurybates_family}). The C complex accounts for \numb{57}\% of them, against \numb{13.8}\% among the \numb{2860} classified Trojans of the catalog as a whole, an enrichment of a factor \numb{4.1}. The D complex, which dominates the Trojan population at \numb{36}\%, falls to two objects here. (3548) Eurybates itself is assigned to the C complex. Albedo, which the classifier never uses, agrees with the colors. The classified members that have a published albedo have a median $p_V$ of \numb{0.05}, so the X-complex assignments in this family are P-like rather than the brighter M- and E-like objects that X also contains (\Autoref{sec:albedo_consistency}).

\section{Conclusions}
\label{sec:conclusions}

We have built a homogeneous catalog of asteroid colors from a full reprocessing of \sdss \dr, \sdss \stripe, and \sm DR4 photometry. Asteroid detections were identified from \skybot ephemerides, cleaned against stationary-source contamination, and combined into survey-level and merged color products. The \sm measurements were transformed to the \sdss photometric system, allowing both surveys to be analyzed in a common color space. The final merged catalog contains colors for \numb{\totalasteroidcolors} unique asteroids, including \numb{\coloredasteroidssdss} from \sdss and \numb{\coloredasteroidsm} from \sm, with \numb{\commonasteroids} objects observed in both surveys.

The combined catalog extends the legacy \sdss asteroid color sample in size, in particular by adding \sm measurements of asteroids that \sdss did not observe. It also preserves near-ultraviolet information through the \filtu band and the \colorug index, which provides useful leverage for separating primitive complexes that overlap in redder optical colors. The transformed \sm\ colors agree with \sdss\ measurements of common objects to within about \numb{0.01} mag in the median for the adjacent colors, while larger offsets remain in \colorgi\ and \colorgz.

We also derived probabilistic taxonomic classifications for the subset of asteroids with sufficient color information. Using a Bayesian classifier trained on ten broad taxonomic complexes in the four-dimensional space (\colorug, \colorgr, \colorri, \coloriz), \numb{\totalprocessed} asteroids were processed and \numb{\totalclassified} received accepted classifications. The resulting distribution is dominated by the S, C, and X complexes, which together account for \numb{\scxfraction} of the classified sample. The agreement with the albedo and orbital distributions supports the use of the catalog for population studies. At faint magnitudes, members of narrow complexes are increasingly assigned to broader complexes (\Autoref{tab:class_confidence}). Individual candidates selected for follow-up on the basis of a rare-complex label require spectroscopic confirmation. The precision and recall measured for each complex in the curated spectroscopic sample are given in \Autoref{tab:spectroscopic_precision}.

Several further results follow from these classifications. Within the C complex the near-ultraviolet colors separate objects whose \colorug\ behavior is consistent with aqueously altered material (\Autoref{sec:hydration}). We report that as a broadband photometric proxy and not as direct evidence of structural OH. The narrower \sm\ near-ultraviolet filters order the primitive complexes in the same sense, although the effect is a property of ensembles and does not classify individual objects (\Autoref{sec:smss_uv}). The SDSS phase slopes depend on color and complex. In \colorug\ the S complex reddens more strongly than C. In \colorgr\ the primitive and X groups become bluer, and the silicate slope is consistent with zero. We retained the measured colors when averaging because the change over a typical asteroid's observed phase span is small compared with the median photometric uncertainty (\Autoref{sec:phase_color}).

The catalog products, including epoch photometry, averaged colors, survey provenance, uncertainties, and taxonomic posterior probabilities, are made available through the CDS. They provide a basis for studies of asteroid compositional gradients, family structure, interlopers, and surface evolution, provided that users account for the reported classification confidence and for the intrinsic limitations of broadband photometry, especially for overlapping complexes such as C, B, and X, or for narrow classes such as K and L.

The natural extension of this work is the Vera C. Rubin Observatory's Legacy Survey of Space and Time (LSST), which is expected to deliver multi-band photometry for several million Solar System objects over its ten-year baseline, a sample more than an order of magnitude larger than the catalog presented here \citep{2025AJ....170...99K}. The Bayesian framework of \Autoref{sec:taxonomy} transfers to such a dataset with little structural change: the class likelihoods can be retrained on LSST-system colors, while the error-convolved formulation and the Mahalanobis rejection criterion apply unchanged. Because the classifier handles missing features by marginalization, it is also well suited to the early survey years, when many objects will have incomplete filter coverage.

Two aspects of the present catalog make it directly relevant to that effort. First, the LSST $ugrizy$ system is close to the \sdss system adopted here, so the merged catalog provides both a large external validation sample and a source of empirically defined class parameters that can be transformed to LSST colors in the same way as the \sm photometry was transformed in \Autoref{sec:color}. Second, the \filtu band, whose diagnostic value for primitive complexes is demonstrated here, will be covered by LSST more deeply than by \sdss or \sm, although with a cadence that yields fewer near-simultaneous color pairs. The epoch-pairing approach developed for \sm addresses exactly this situation. The multi-epoch character of the combined data will further enable studies beyond static colors, including rotational color variability and population-level phase reddening, extending the analysis of \Autoref{sec:phase_color} to the $y$ band and to larger phase angles.

\section*{Data availability}
The epoch photometry, the survey-specific color catalogs, the merged SDSS-system color catalog, the taxonomic classifications, and the parameters of the classifier will be available at the CDS via anonymous ftp to cdsarc.cds.unistra.fr or via https://cdsarc.cds.unistra.fr/viz-bin/cat/J/A+A/.

\begin{acknowledgements}
  We thank the teams behind the \sm and \sdss surveys for making their data publicly available. A.~Sergeyev acknowledges support from the French PAUSE program. We also acknowledge the LTE \skybot service for providing reliable ephemerides. This work made use of the scikit-learn \citep{scikit-learn} and Astropy \citep{astropy:2013, astropy:2018, astropy:2022} software packages.

  The national facility capability for SkyMapper has been funded through ARC LIEF grant LE130100104 from the Australian Research Council, awarded to the University of Sydney, the Australian National University, Swinburne University of Technology, the University of Queensland, the University of Western Australia, the University of Melbourne, Curtin University of Technology, Monash University and the Australian Astronomical Observatory. SkyMapper is owned and operated by The Australian National University's Research School of Astronomy and Astrophysics. The survey data were processed and provided by the SkyMapper Team at ANU. The SkyMapper node of the All-Sky Virtual Observatory (ASVO) is hosted at the National Computational Infrastructure (NCI). Development and support of the SkyMapper node of the ASVO has been funded in part by Astronomy Australia Limited (AAL) and the Australian Government through the Commonwealth's Education Investment Fund (EIF) and National Collaborative Research Infrastructure Strategy (NCRIS), particularly the National eResearch Collaboration Tools and Resources (NeCTAR) and the Australian National Data Service Projects (ANDS).

  A special thank you to Khaled, whose excellent meals were a constant source of support.

\end{acknowledgements}

\bibliographystyle{aa}
\bibliography{current}

\newpage
\begin{appendix}
\section{Description of catalogs}\label{sec:appendix}

The machine-readable catalog products associated with this work will be published through the CDS together with the article. We release four complementary tables. The \sdss\ epoch table contains the retained photometry, measured astrometry, observing geometry, and colors for each field crossing. The \smss\ detection table contains one retained single-band measurement per row, while the \smss\ color table links pairs of those detections and reports their native-system colors and, where defined, their \sdss-system transformations. The object table combines the final mean \sdss-system colors with selected physical parameters and the probabilistic taxonomy. The additional file \texttt{taxmodel.json} contains the centroids, covariances, and priors of the ten complexes and the limits of the decision rule. Table~\ref{tab:catalog_products} summarizes the products, and Tables~\ref{tab:catalog_sdssobs_columns}--\ref{tab:catalog_colors_taxonomy_columns} describe their columns.

\begin{table*}[!htbp]
\centering
\footnotesize
\caption{Machine-readable catalog products released with this work.}
\label{tab:catalog_products}
\begin{tabular}{@{}r p{0.17\textwidth} p{0.17\textwidth} r p{0.42\textwidth}@{}}
\hline\hline
ID & File & Row unit & Rows & Description \\
\hline
1 & \texttt{sdssobs.dat} & \sdss\ field crossing & \numb{\sdssobsrows} & Retained multi-band photometry, measured coordinates, observing geometry, release provenance, and epoch colors. \\
2 & \texttt{smssobs.dat} & \smss\ detection & \numb{\smmeasurements} & Retained single-band photometry, measured coordinates, and observing geometry. \\
3 & \texttt{smsscol.dat} & \smss\ filter pair & \numb{\smsscolorpairs} & Native-system colors from accepted detection pairs and their direct \sdss-system transformations where available. \\
4 & \texttt{colors\_taxonomy.dat} & asteroid & \numb{\totalasteroidcolors} & Final mean \sdss-system colors, selected physical parameters, posterior probabilities, and taxonomic results. \\
\hline
\end{tabular}
  \tablefoot{``Row unit'' specifies the physical entity represented by one row.}
\end{table*}

\begin{table}[!htbp]
\centering
\footnotesize
\setlength{\tabcolsep}{3pt}
\caption{Grouped column description of \texttt{sdssobs.dat} (product~1).}
\label{tab:catalog_sdssobs_columns}
\begin{tabular}{@{}r p{0.31\columnwidth} p{0.10\columnwidth} p{0.40\columnwidth}@{}}
\hline\hline
ID & Name & Unit & Description \\
\hline
1 & \texttt{obs\_id} & & \sdss\ epoch identifier. \\
2 & \texttt{sso\_name} & & Asteroid name. \\
3 & \texttt{run} & & \sdss\ run. \\
4 & \texttt{camcol} & & \sdss\ camera column. \\
5 & \texttt{field} & & \sdss\ field. \\
6 & \texttt{phase} & deg & Solar phase angle. \\
7 & \texttt{delta\_geo} & au & Geocentric distance. \\
8 & \texttt{r\_helio} & au & Heliocentric distance. \\
$9+6k$ & \texttt{mjd\_b} & day & UTC epoch. \\
$10+6k$ & \texttt{mag\_b} & mag & PSF magnitude. \\
$11+6k$ & \texttt{e\_mag\_b} & mag & Magnitude uncertainty. \\
$12+6k$ & \texttt{ra\_b} & deg & ICRS right ascension. \\
$13+6k$ & \texttt{dec\_b} & deg & ICRS declination. \\
$14+6k$ & \texttt{release\_b} & & \sdss\ release. \\
$39+2j$ & \texttt{color} & mag & Epoch color repeated per color index. \\
$40+2j$ & \texttt{e\_color} & mag & Epoch color uncertainty, repeated per color index. \\
59 & \texttt{rate} & $\arcsec\,\mathrm{h}^{-1}$ & Apparent rate predicted by \skybot. \\
60 & \texttt{trail\_flag} & & 1 if \texttt{rate} exceeds $60\arcsec\,\mathrm{h}^{-1}$ (\Autoref{sec:extraction}). \\
\hline
\end{tabular}
\tablefoot{The table has one row per cleaned asteroid observation in one \sdss\ field crossing. Columns 9--38 comprise a six-column block repeated for each of the five bands. Columns 39--58 comprise a two-column block repeated for each of the ten epoch colors. The band placeholder \texttt{b} follows the order u, g, r, i, z, with corresponding \(k=0,1,2,3,4\). The color order is u\_g, u\_r, u\_i, u\_z, g\_r, g\_i, g\_z, r\_i, r\_z, i\_z, with corresponding \(j=0,\ldots,9\). The epoch colors are differences of the listed magnitudes. The \texttt{release\_b} codes are D for \sdss\ DR17 and S for \sdss\ Stripe~82. Missing or rejected band measurements and unavailable colors are blank.}
\end{table}

\begin{table}[!htbp]
\centering
\footnotesize
\setlength{\tabcolsep}{3pt}
\caption{Column description of \texttt{smssobs.dat} (product~2).}
\label{tab:catalog_smssobs_columns}
\begin{tabular}{@{}r p{0.28\columnwidth} p{0.10\columnwidth} p{0.43\columnwidth}@{}}
\hline\hline
ID & Name & Unit & Description \\
\hline
1 & \texttt{obs\_id} & & Detection identifier. \\
2 & \texttt{sso\_name} & & Asteroid name. \\
3 & \texttt{filter} & & \smss\ filter. \\
4 & \texttt{mjd} & day & Exposure midpoint (UTC). \\
5 & \texttt{mag\_psf} & mag & PSF magnitude. \\
6 & \texttt{e\_mag\_psf} & mag & PSF-magnitude uncertainty. \\
7 & \texttt{ra} & deg & ICRS right ascension measured at mid-exposure. \\
8 & \texttt{dec} & deg & ICRS declination measured at mid-exposure. \\
9 & \texttt{phase} & deg & Solar phase angle. \\
10 & \texttt{delta\_geo} & au & Geocentric distance. \\
11 & \texttt{r\_helio} & au & Heliocentric distance. \\
12 & \texttt{rate} & $\arcsec\,\mathrm{h}^{-1}$ & Apparent rate predicted by \skybot. \\
13 & \texttt{trail\_flag} & & 1 if \texttt{rate} exceeds $60\arcsec\,\mathrm{h}^{-1}$ (\Autoref{sec:extraction}). \\
\hline
\end{tabular}
  \tablefoot{The table has one row per cleaned single-band \smss\ detection. The primary key \texttt{obs\_id} is referenced by the two observation identifiers in \texttt{smsscol.dat}.}
\end{table}

\begin{table}[!htbp]
\centering
\footnotesize
\setlength{\tabcolsep}{3pt}
\caption{Column description of \texttt{smsscol.dat} (product~3).}
\label{tab:catalog_smsscol_columns}
\begin{tabular}{@{}r p{0.28\columnwidth} p{0.10\columnwidth} p{0.43\columnwidth}@{}}
\hline\hline
ID & Name & Unit & Description \\
\hline
1 & \texttt{sso\_name} & & Asteroid name. \\
2 & \texttt{color\_index} & & Filter difference. \\
3 & \texttt{obs\_id\_1} & & First detection identifier. \\
4 & \texttt{obs\_id\_2} & & Second detection identifier. \\
5 & \texttt{color\_smss} & mag & Native \smss\ color. \\
6 & \texttt{e\_color\_smss} & mag & Native-color uncertainty. \\
7 & \texttt{color\_sdss} & mag & \sdss-system color, where defined. \\
8 & \texttt{e\_color\_sdss} & mag & Transformed-color uncertainty. \\
9 & \texttt{mjd\_mean} & day & Mean UTC epoch. \\
10 & \texttt{delta\_time} & min & Time separation. \\
\hline
\end{tabular}
\tablefoot{The table has one row per accepted pair of \smss\ observations in different filters. Native-system colors are given for every pair. Transformed values are given only where a direct pair-level transformation to the \sdss\ system is defined. Allowed \texttt{color\_index} values are u\_v, u\_g, u\_r, u\_i, u\_z, v\_g, v\_r, v\_i, v\_z, g\_r, g\_i, g\_z, r\_i, r\_z, and i\_z. Direct pair-level transformations are defined for g\_r, g\_i, g\_z, r\_i, r\_z, and i\_z. The transformed fields are blank for all other indices.}
\end{table}

\begin{table}[!htbp]
\centering
\footnotesize
\setlength{\tabcolsep}{3pt}
\caption{Grouped column description of \texttt{colors\_taxonomy.dat} (product~4).}
\label{tab:catalog_colors_taxonomy_columns}
\begin{tabular}{@{}r p{0.18\columnwidth} p{0.08\columnwidth} p{0.55\columnwidth}@{}}
\hline\hline
ID & Name & Unit & Description \\
\hline
1 & \texttt{sso\_name} & & Asteroid name \\
2 & \texttt{dyn\_class} & & Dynamical class \\
3 & \texttt{H} & mag & Absolute magnitude$^\ast$ \\
4 & \texttt{a} & au & Semi-major axis$^\ast$ \\
5 & \texttt{e} & & Eccentricity$^\ast$ \\
6 & \texttt{sin\_i} & & Sine of inclination$^\ast$ \\
7 & \texttt{elem\_type} & & Element type: p (proper) or o (osculating) \\
8 & \texttt{albedo} & & Geometric albedo$^\ast$ \\
9 & \texttt{e\_albedo} & & Albedo uncertainty$^\ast$ \\
$10+3j$ & \texttt{color} & mag & Mean \sdss-system color, repeated per color index \\
$11+3j$ & \texttt{e\_color} & mag & Mean \sdss-system uncertainty, repeated per color index \\
$12+3j$ & \texttt{n\_color} & & Count, repeated per color index \\
40--49 & \texttt{p\_[complex]} & & Posterior probability per physical complex \\
50 & \texttt{class} & & Outcome: A--X if accepted, \texttt{c1/c2} if the object lies between two adjacent complexes, U otherwise. U covers both an object the rule rejected and one with fewer than two adjacent color indices, which could not be evaluated at all$^\dagger$ \\
51 & \texttt{best\_class} & & Highest-posterior physical class (A--X), given only where \texttt{class} is U and the object was evaluated. Elsewhere \texttt{class} already carries it, as the letter itself or as the first element of the pair \\
52 & \texttt{p\_best} & & Posterior probability of the highest-posterior complex \\
53 & \texttt{second\_class} & & Second-highest-posterior physical class \\
54 & \texttt{p\_second} & & Posterior probability of \texttt{second\_class} \\
55 & \texttt{d2} & & Squared Mahalanobis distance to the highest-posterior complex \\
56 & \texttt{f\_info} & & Share of the total variance per color contributed by the complex rather than by the measurement \\
57 & \texttt{release} & & Contributing releases in D, S, M order \\
58--67 & \texttt{lnl\_[complex]} & & Natural logarithm of the likelihood of each physical complex (Eq.~(\ref{eq:likelihood})), on the observed colors only \\
68 & \texttt{trail\_flag} & & 1 if any epoch of the asteroid in \texttt{sdssobs.dat} or \texttt{smssobs.dat} carries the trailing flag \\
\hline
\end{tabular}
\tablefoot{The table has one row per asteroid with at least one final mean \sdss-system color. $^\ast$ Taken or derived from SsODNet. The color order is \colorug, \colorur, \colorui, \coloruz, \colorgr, \colorgi, \colorgz, \colorri, \colorrz, \coloriz, with corresponding \(j=0,\ldots,9\). The complex order is A, B, C, D, K, L, Q, S, V, X. The posterior probabilities are normalized over these ten complexes. U has no probability column. $^\dagger$ For U, columns 40--49, 52--56, and 58--67 are blank if the object was not evaluated and filled if it was rejected. Release codes are D for \sdss\ DR17, S for \sdss\ Stripe~82, and M for \smss\ DR4. The acceptance limit on \texttt{d2} is given in \Autoref{sec:rejection}. \texttt{f\_info} is unity for a perfectly measured object and approaches zero when the photometric uncertainties dominate. The log-likelihoods of one object are comparable between complexes, but not between objects with different sets of colors. For priors $\pi'_c$ of the user's choice the posterior is $\pi'_c L_c/\sum_{c'}\pi'_{c'}L_{c'}$, with $L_c=\exp(\texttt{lnl\_}c)$.}
\end{table}

\section{Observational data summary}\label{sec:data_summary}

\begin{table}
    \centering
    \caption{Numbers of photometric measurements and unique asteroids by dynamical class.}
    \label{tab:summary_dynamical_classes}
    \begin{tabular}{lrrrr}
  \hline\hline
   & \multicolumn{2}{c}{Observations} & \multicolumn{2}{c}{Asteroids} \\
  \cline{2-3}\cline{4-5}
  Class & \sdss & \smss & \sdss & \smss \\
  \hline
  NEA          &    15,148 &     3,034 &    1,809 &      846 \\
  Mars-Crosser &    59,863 &    14,090 &    5,976 &    3,175 \\
  Hungaria     &    93,845 &    19,991 &    9,933 &    5,200 \\
  MB-Inner     & 1,676,294 &   410,812 &  135,452 &   76,772 \\
  MB-Middle    & 2,412,265 &   418,995 &  190,120 &   84,098 \\
  MB-Outer     & 2,409,887 &   342,854 &  183,820 &   66,468 \\
  Cybele       &    38,436 &     6,796 &    2,921 &      905 \\
  Hilda        &    36,159 &     6,282 &    2,888 &      953 \\
  Trojan       &    76,003 &    13,243 &    7,371 &    2,023 \\
  Centaur      &     2,401 &       175 &      136 &       28 \\
  KBO          &    17,033 &       232 &    1,016 &       38 \\
  Comet        &     1,716 &         - &      188 &        - \\
  \hline
  Total        & 6,839,050 & 1,236,504 &  541,630 &  240,506 \\
  \hline
\end{tabular}

  \tablefoot{Observations are individual photometric measurements. The \sdss\ counts precede the per-band rejection applied in \Autoref{tab:detections} and are therefore larger than the totals given there. The \smss\ counts are the same sample in both tables.}
\end{table}

\begin{table}
    \centering
    \caption{Numbers of retained color measurements and unique asteroids by color index.}
    \label{tab:summary_color_indices}
    \begin{tabular}{lrrrr}
  \hline\hline
   & \multicolumn{2}{c}{Measurements} & \multicolumn{2}{c}{Asteroids} \\
  \cline{2-3}\cline{4-5}
  Color & \sdss & \smss & \sdss & \smss \\
  \hline
  u-v  &         - &    15,865 &        - &    3,484 \\
  u-g  &   736,308 &     6,900 &  363,457 &    2,585 \\
  u-r  &   758,487 &     6,009 &  369,997 &    2,334 \\
  u-i  &   744,921 &     7,349 &  364,495 &    2,602 \\
  u-z  &   682,924 &     7,405 &  339,731 &    2,640 \\
  v-g  &         - &    11,943 &        - &    4,637 \\
  v-r  &         - &     9,559 &        - &    3,812 \\
  v-i  &         - &    14,716 &        - &    4,703 \\
  v-z  &         - &    11,997 &        - &    4,491 \\
  g-r  & 1,033,921 &   231,049 &  445,871 &  122,293 \\
  g-i  &   999,813 &   128,453 &  435,078 &   65,446 \\
  g-z  &   875,749 &    58,788 &  394,259 &   34,209 \\
  r-i  & 1,115,409 &   132,647 &  464,508 &   62,060 \\
  r-z  &   901,099 &    62,123 &  398,972 &   33,849 \\
  i-z  &   882,629 &   163,164 &  393,237 &   65,199 \\
  \hline
  Total& 8,731,260 &   867,967 &  485,397 &  152,108 \\
  \hline
\end{tabular}

  \tablefoot{A dash indicates that the color index is not available for that survey.}
\end{table}

\Autoref{tab:summary_dynamical_classes} lists the numbers of measurements and asteroids by dynamical class, and \Autoref{tab:summary_color_indices} lists the numbers of colors by index. \Autoref{tab:observations_by_class_filter} and \Autoref{tab:asteroids_by_class_filter} give the per-filter composition of the same sample by dynamical class. The first table counts retained individual photometric measurements, while the second counts unique asteroids with at least one retained measurement in each filter. Because the same asteroid can be observed in several filters, the unique-object counts are not mutually exclusive across columns.

\begin{table*}
\centering
\caption{Numbers of photometric measurements by dynamical class and filter.}
\label{tab:observations_by_class_filter}
    \begin{tabular}{lrrrrrrr}
  \hline\hline
  Class & u & v & g & r & i & z & Total \\
  \hline
  NEA          &     3,059 &        54 &     3,836 &     3,787 &     4,023 &     3,423 &     18,182 \\
  Mars-Crosser &    12,023 &       247 &    15,577 &    15,778 &    16,396 &    13,932 &     73,953 \\
  Hungaria     &    18,717 &       211 &    24,604 &    24,963 &    24,437 &    20,904 &    113,836 \\
  MB-Inner     &   335,591 &     6,666 &   441,159 &   445,558 &   471,522 &   386,610 &  2,087,106 \\
  MB-Middle    &   482,488 &     6,280 &   595,482 &   596,790 &   618,391 &   531,829 &  2,831,260 \\
  MB-Outer     &   483,201 &     6,566 &   578,171 &   575,329 &   587,293 &   522,181 &  2,752,741 \\
  Cybele       &     7,892 &       335 &     9,285 &     9,317 &     9,668 &     8,735 &     45,232 \\
  Hilda        &     7,356 &       234 &     8,821 &     8,732 &     9,078 &     8,220 &     42,441 \\
  Trojan       &    15,344 &       214 &    18,905 &    18,432 &    19,149 &    17,202 &     89,246 \\
  Centaur      &       482 &         1 &       526 &       537 &       534 &       496 &      2,576 \\
  KBO          &     3,441 &        12 &     3,465 &     3,477 &     3,412 &     3,458 &     17,265 \\
  Comet        &       345 &         - &       345 &       338 &       343 &       345 &      1,716 \\
  \hline
  Total        & 1,369,939 &    20,820 & 1,700,176 & 1,703,038 & 1,764,246 & 1,517,335 &  8,075,554 \\
  \hline
\end{tabular}

  \tablefoot{The sample is that of \Autoref{tab:summary_dynamical_classes}. The \filtv\ band is observed only by \smss, which explains its much lower counts. The final row and column give the marginal totals.}
\end{table*}

\begin{table*}
\centering
\caption{Numbers of unique asteroids by dynamical class and filter.}
\label{tab:asteroids_by_class_filter}
    \begin{tabular}{lrrrrrr}
  \hline\hline
  Class & u & v & g & r & i & z \\
  \hline
  NEA          &     1,800 &        20 &     2,281 &     2,275 &     2,314 &     2,017 \\
  Mars-Crosser &     5,955 &       133 &     7,938 &     7,952 &     7,888 &     6,864 \\
  Hungaria     &     9,844 &       102 &    13,317 &    13,367 &    12,507 &    10,941 \\
  MB-Inner     &   134,553 &     2,576 &   186,582 &   186,000 &   185,383 &   157,876 \\
  MB-Middle    &   188,483 &     2,233 &   245,856 &   245,128 &   239,876 &   210,957 \\
  MB-Outer     &   182,591 &     2,146 &   230,010 &   227,744 &   220,542 &   199,034 \\
  Cybele       &     2,950 &        81 &     3,547 &     3,526 &     3,452 &     3,191 \\
  Hilda        &     2,890 &        59 &     3,548 &     3,511 &     3,451 &     3,160 \\
  Trojan       &     7,349 &        72 &     8,774 &     8,692 &     8,455 &     7,895 \\
  Centaur      &       136 &         1 &       154 &       158 &       155 &       143 \\
  KBO          &     1,012 &         1 &     1,036 &     1,037 &     1,017 &     1,019 \\
  Comet        &       186 &         - &       184 &       178 &       182 &       183 \\
  \hline
\end{tabular}

  \tablefoot{An asteroid is counted in every filter with at least one retained measurement. Because the same asteroid is generally detected in several filters, the per-filter counts are not mutually exclusive and are therefore not summed into a total.}
\end{table*}

\section{Taxonomy classes in color space}

\begin{figure*}
    \centering
    \includegraphics[width=\textwidth]{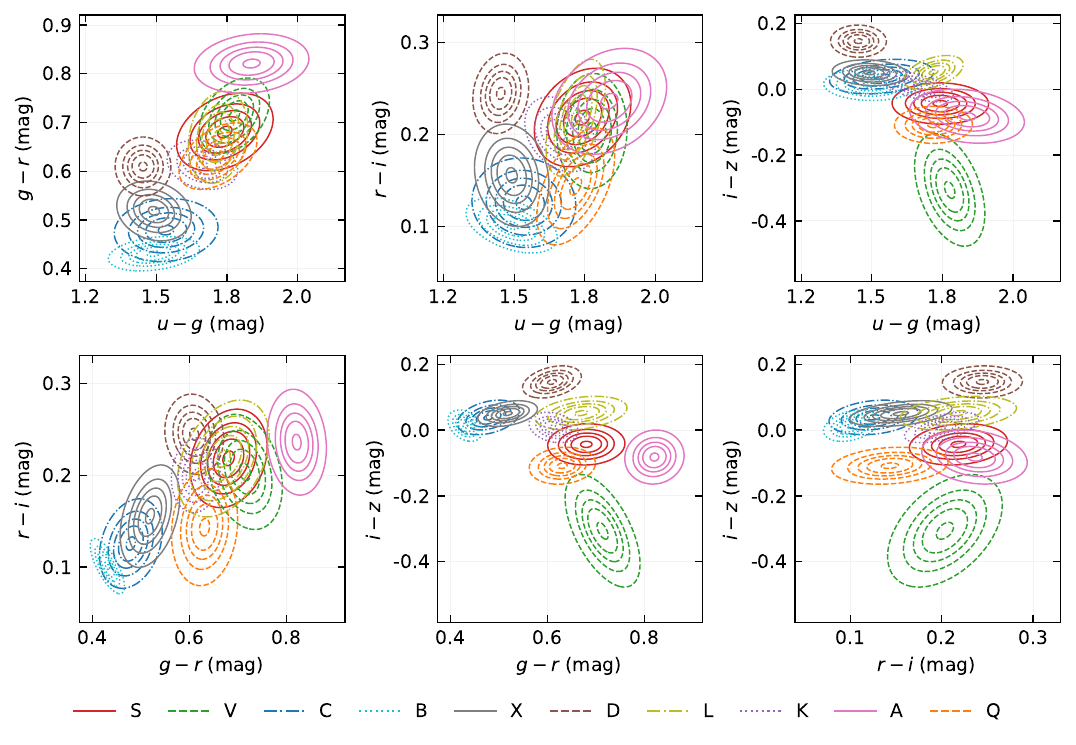}
    \caption{Two-dimensional projections of the ten Gaussian complex models used by the Bayesian classifier. The panels show the six pairwise planes of the four adjacent \sdss\ color indices (\colorug, \colorgr, \colorri, \coloriz). For each complex, nested contours trace its fitted multivariate-Gaussian density at fixed fractions (0.1, 0.3, 0.5, 0.7, and 0.95) of the component peak. The color and line style identify the complex. The silicate complexes (S, V, A, Q) occupy the redder \colorgr\ region, with Q set apart at bluer \colorri\ by its deeper $1\,\mu\mathrm{m}$ band, whereas the primitive C-, B-, and X-like complexes overlap strongly, marking the color-space zones where posterior probabilities are least discriminating.}
    \label{fig:estimated_class_densities}
\end{figure*}

Figure~\ref{fig:estimated_class_densities} shows the Gaussian class models used by the Bayesian classifier projected into two-color planes. The figure is a visual guide to the regions where the broad complexes are well separated and to the overlap zones, such as the primitive C-, B-, and X-like complexes, where posterior probabilities should be interpreted with particular care.

\section{Recovery rate of the taxonomic complexes}\label{sec:recovery_table}

\Autoref{tab:class_confidence} gives the recovery rates summarized in \Autoref{sec:discussion},
complex by complex and in bins of absolute magnitude. They are the quantitative form of the decline
shown in \autoref{fig:complex_share_vs_H}. The experiment behind them is described here.

The classifier is not refitted for this test. The means, covariances, and priors are the published
ones of \Autoref{sec:classification_method}, and the decision rule is the one that produced the
catalog: at least two valid colors, a posterior probability of at least \numb{0.5} for the best
complex, and a Mahalanobis distance within the \numb{95}\% contour of that complex. Before anything
else runs, the vectorized form of that rule is required to reproduce the published labels on more
than \numb{99}\% of a sample of \numb{3000} catalog objects.

For each complex and each bin of absolute magnitude, \numb{20,000} objects are drawn from the fitted
Gaussian of that complex. Each drawn object is then given a color-uncertainty vector taken from a
real catalog object, and is degraded by adding Gaussian noise scaled by that vector. The pattern of
missing colors is resampled together with the uncertainties, so a simulated object can carry only
two or three usable indices exactly as a real one does. The degraded object is passed through the
decision rule unchanged.

The uncertainty vectors are not drawn from the whole magnitude bin. Observed precision depends on
heliocentric distance as much as on size, so each complex is given uncertainties resampled from
objects that share its own distribution of semi-major axis, binned at \numb{1.5}, \numb{2.1},
\numb{2.3}, \numb{2.5}, \numb{2.7}, \numb{2.9}, \numb{3.05}, \numb{3.2}, \numb{3.4}, and
\numb{6.0}~au. That target distribution is measured on the bright end of the catalog itself,
$H<\numb{15}$ and classified, rather than on the spectroscopic training sample. Without this conditioning the outer-belt complexes would be
handed a photometric precision they never have in practice.

The recovery rate of a complex is the fraction of its simulated objects that the classifier returns
in that same complex. The purity quoted in \Autoref{sec:discussion} is obtained from the same
confusion matrix, weighted by the class priors, because the complexes are far from equally
populated and an unweighted matrix would overstate the contribution of the rare ones. The magnitude
bins are $H<\numb{14}$, \numb{14}--\numb{15}, \numb{15}--\numb{16}, \numb{16}--\numb{17},
\numb{17}--\numb{18}, and $H>\numb{18}$. The random seed is fixed, so the numbers are reproducible.

\begin{table}
  \caption{Recovery rate of each taxonomic complex as a function of absolute magnitude.}
  \label{tab:class_confidence}
  \centering
  \setlength{\tabcolsep}{4pt}%
  \begin{tabular}{lrrrrrr}
    \hline\hline
            & \multicolumn{6}{c}{Absolute magnitude $H$} \\
            & \multicolumn{6}{c}{[mag]} \\
    \cline{2-7}
    Complex & $<14$ & 14--15 & 15--16 & 16--17 & 17--18 & $>18$ \\
    \hline
    S & 0.91 & 0.88 & 0.86 & 0.80 & 0.67 & 0.55 \\
    V & 0.89 & 0.84 & 0.76 & 0.61 & 0.40 & 0.21 \\
    C & 0.70 & 0.69 & 0.68 & 0.59 & 0.47 & 0.42 \\
    A & 0.74 & 0.70 & 0.65 & 0.52 & 0.35 & 0.23 \\
    D & 0.81 & 0.70 & 0.54 & 0.29 & 0.13 & 0.09 \\
    X & 0.61 & 0.56 & 0.49 & 0.33 & 0.18 & 0.13 \\
    Q & 0.62 & 0.52 & 0.42 & 0.28 & 0.13 & 0.06 \\
    B & 0.46 & 0.39 & 0.28 & 0.14 & 0.05 & 0.03 \\
    L & 0.52 & 0.36 & 0.22 & 0.08 & 0.02 & 0.01 \\
    K & 0.21 & 0.11 & 0.04 & 0.01 & $<0.01$ & $<0.01$ \\
    \hline
  \end{tabular}
  \tablefoot{Each entry is the probability that an object belonging to the complex of that row is returned in the same complex by the classifier, at the absolute magnitude of that column. Rows are ordered by the mean over the magnitude range. Color uncertainties are resampled from catalog objects with the same distribution of semi-major axis as the complex, so the values include the loss of precision caused by heliocentric distance.}
\end{table}

\section{Color transformations between \sm and \sdss}

\begin{figure*}
    \centering
    \includegraphics[width=0.9\textwidth]{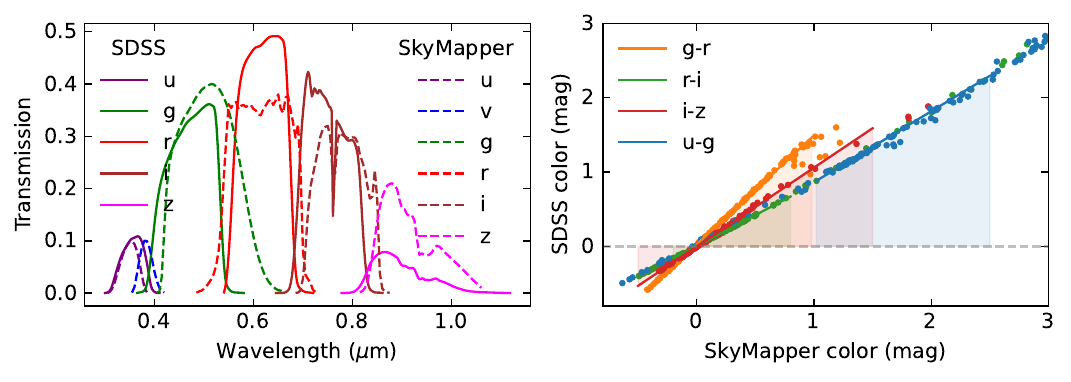}
    \caption{Linear color transformations from the \sm\ to the \sdss\ system. They were applied before the two surveys were merged. \emph{Left:} normalized filter response functions for the \sdss\ (solid) and \sm\ (dashed) surveys. \emph{Right:} \sdss\ versus \sm\ colors of the synthetic library of stellar spectral types used in the \sm\ documentation. Solid lines are the robust (Siegel) linear fits that define the transformation coefficients reported in \protect\Autoref{tab:sm2sdss}, and the shaded bands mark the color ranges over which each transformation is calibrated. Only the relations that do not involve the \filtu\ band are taken from this library. The \filtu-based relations are calibrated instead on the asteroids observed by both surveys, and use the mean of the \sm\ \filtu\ and \filtv\ bands, because the broad \sdss\ \filtu\ band spans both of the narrower \sm\ filters.}
    \label{fig:color_transformations}
\end{figure*}

Figure~\ref{fig:color_transformations} documents the linear transformations used to place \sm colors onto the \sdss system before the two surveys were merged. The plotted relations define the transformation coefficients reported in \Autoref{tab:sm2sdss} and show the asteroid-color range over which the calibration is applied.

\section{Rotation-induced color offsets}\label{sec:rotation_mc}

A color formed from two exposures that are not simultaneous inherits part of the rotational
lightcurve of the asteroid. The estimate quoted in \Autoref{sec:color_epoch} comes from the Monte
Carlo described here.

For a sinusoidal lightcurve observed at a random rotational phase, the offset carried into a color
after the transformation to the \sdss\ system is
\[
\delta c = a\,A \sin\!\left(\frac{\pi \Delta t}{P}\right)\cos\phi ,
\]
where $A$ is the peak-to-peak amplitude, $P$ the rotation period, $\Delta t$ the separation between
the two exposures, $\phi$ a rotational phase drawn uniformly on $[0, 2\pi)$, and $a$ the slope of
the corresponding \sm-to-\sdss\ color relation of \Autoref{tab:sm2sdss}.

Periods and amplitudes are taken from version 4.0 of the Asteroid Lightcurve Database
\citep{2009-Icarus-202-Warner}, keeping only solutions whose quality code $U$ is one of $2-$,
$2$, $2+$, $3-$, or $3$, which are the values the database itself recommends for statistical work,
and requiring both a positive period and a positive amplitude. Cross-matching those against the
main-belt objects of our catalog leaves \numb{15,798} \sm\ asteroids with a reliable period and
amplitude. The amplitude used is the largest published peak-to-peak value, which is the
conservative choice for an unknown observing aspect. Each realization draws one object from that
population, one exposure separation from the measured separations of the survey itself, and one
rotational phase. The quoted statistics come from \numb{750,000} realizations at a fixed random
seed.

\begin{table}
  \caption{Rotation-induced color offsets for the measured \sm\ and \sdss\ exposure separations.}
  \label{tab:rotation_offsets}
  \centering
  \begin{tabular}{lrrrrr}
    \hline\hline
    Color & $\Delta t$ & RMS & $p_{90}$ & $p_{99}$ & $\sigma_{\mathrm{phot}}$ \\
          & [min] & [mag] & [mag] & [mag] & [mag] \\
    \hline
    \multicolumn{6}{l}{\sm} \\
    \colorug & 3.0 & 0.012 & 0.016 & 0.048 & 0.032 \\
    \colorgr & 2.0 & 0.009 & 0.013 & 0.030 & 0.076 \\
    \colorri & 5.0 & 0.011 & 0.017 & 0.041 & 0.048 \\
    \coloriz & 2.0 & 0.006 & 0.009 & 0.022 & 0.054 \\
    \hline
    \multicolumn{6}{l}{\sdss} \\
    \colorug & 2.4 & 0.007 & 0.011 & 0.022 & 0.411 \\
    \colorgr & 4.8 & 0.014 & 0.023 & 0.043 & 0.084 \\
    \colorri & 1.2 & 0.003 & 0.006 & 0.011 & 0.082 \\
    \coloriz & 2.4 & 0.007 & 0.011 & 0.022 & 0.184 \\
    \hline
  \end{tabular}
  \tablefoot{$\Delta t$ is the median separation between the two exposures forming the color.
  RMS, $p_{90}$ and $p_{99}$ describe the distribution of the absolute rotation-induced offset.
  $\sigma_{\mathrm{phot}}$ is the median photometric uncertainty of the same color, for comparison.
  The median absolute offset is \numb{0.0017}--\numb{0.0026} mag for the four \sm\ indices.}
\end{table}

\Autoref{tab:rotation_offsets} gives the result. The offset is smaller than the photometric
uncertainty for most pairs, but the tail is not negligible. The \numb{20}-minute cutoff of
\Autoref{sec:color_epoch} removes the worst pairs without guaranteeing a small offset for any
individual object. At a fixed separation, and before the color transformation is applied, the
probability of an offset larger than \numb{0.05} mag is \numb{0.4}\% at \numb{5} minutes,
\numb{7.4}\% at \numb{10} minutes, and \numb{24.8}\% at \numb{20} minutes.

Five choices enter this estimate and should be kept in mind when using it.
The lightcurve is a single sinusoid, so a doubly periodic lightcurve of the same amplitude would
give a different phase dependence.
The amplitude is taken to be the same in all filters, so by construction the only contribution to a
color is the difference in rotational phase between the two exposures.
The database is an observationally selected sample rather than a debiased one, and it favors
objects with large amplitudes and short periods.
The calculation describes one color built from one pair of exposures, whereas independent repeat
epochs average an offset that has zero mean.
For the transformed \colorug\ the separation of the native \sm\ \filtu\ and \filtg\ exposures is
used as a proxy, while the actual predictor is $(u+v)/2-g$ and is sometimes assembled from
different epochs, so that entry is an order-of-magnitude estimate rather than an exact propagation.
Finally, the model describes an achromatic modulation of the projected shape. Genuine color
heterogeneity across the surface would add a separate contribution that this estimate does not
cover.

The same model applies to \sdss, whose five bands are observed in sequence within about five minutes. \colorgr\ spans the longest interval and \colorri\ the shortest. The \sdss\ block of \Autoref{tab:rotation_offsets} uses the measured \sdss\ separations, the \numb{11,101} main-belt \sdss\ asteroids with a reliable LCDB solution, and $a=1$. The rotational RMS is \numb{0.014} mag in \colorgr\ and smaller in the other colors.

We also measured the effect on the classification. In each of \numb{100} realizations, the merged colors of every evaluated asteroid were perturbed by a rotational offset and the catalog was reclassified with the published model. The offset was built band by band, so that colors sharing a band are correlated, and averaged over the retained epochs of the asteroid. It used the asteroid's own LCDB period and largest amplitude where available, and otherwise a period and amplitude drawn from the catalog asteroids that have one. A realization changes \numb{3.9}\% of the labels, against \numb{31}\% when the colors are instead perturbed by their own photometric uncertainties. Only \numb{0.35}\% of the asteroids change label in more than half of the realizations, and \numb{2.1}\% of those with a period below 4~h or an amplitude of at least \numb{0.5} mag. The posterior probability of the original best complex changes by less than \numb{0.04} for 90\% of the asteroids. Adding the expected rotational variance to the color uncertainties instead changes about 1\% of the labels. The choices listed above enter this estimate as well, and the \sm\ value of an asteroid was treated as a single exposure pair. The released uncertainties therefore describe the photometry alone.

\section{Phase-color slope diagnostics}\label{sec:phase_surveys}

\begin{figure*}
\centering
\includegraphics[width=0.45\textwidth]{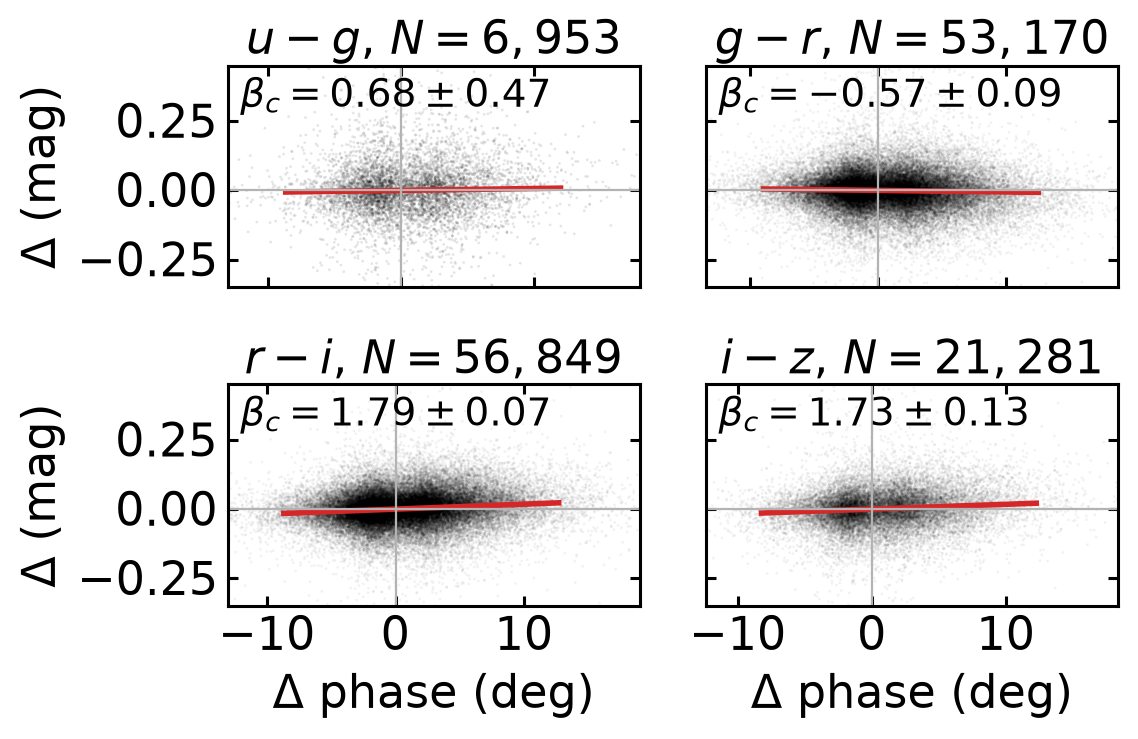}
\includegraphics[width=0.45\textwidth]{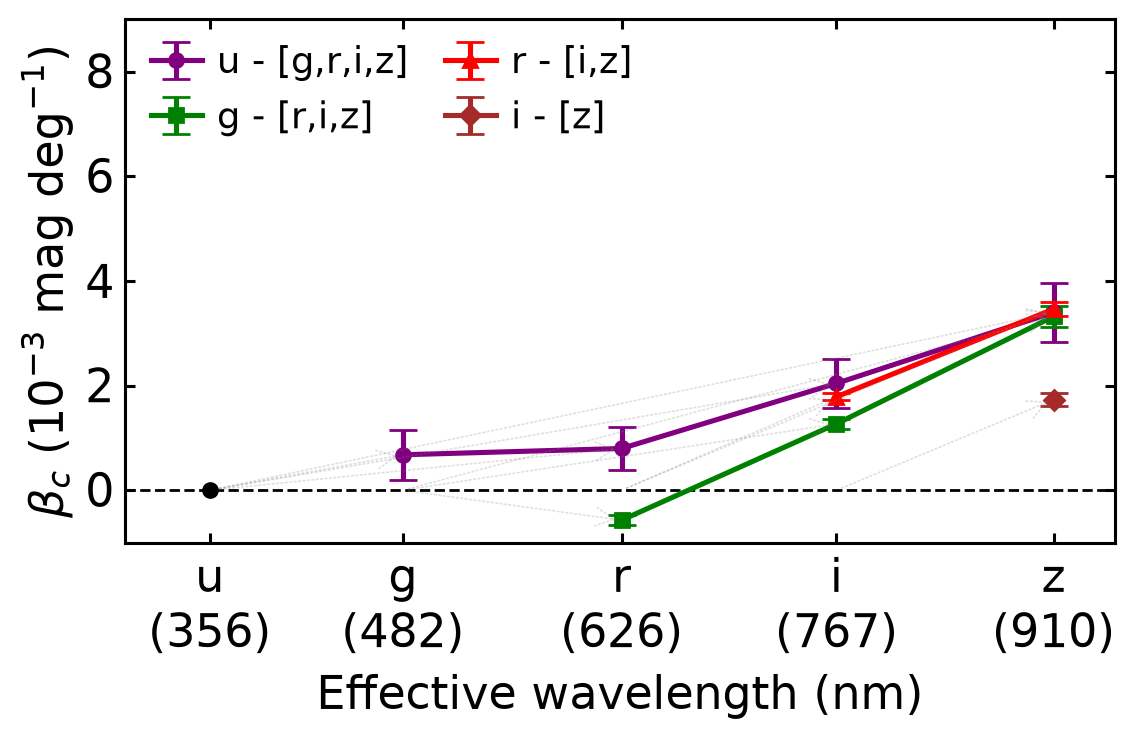}
\\
\includegraphics[width=0.45\textwidth]{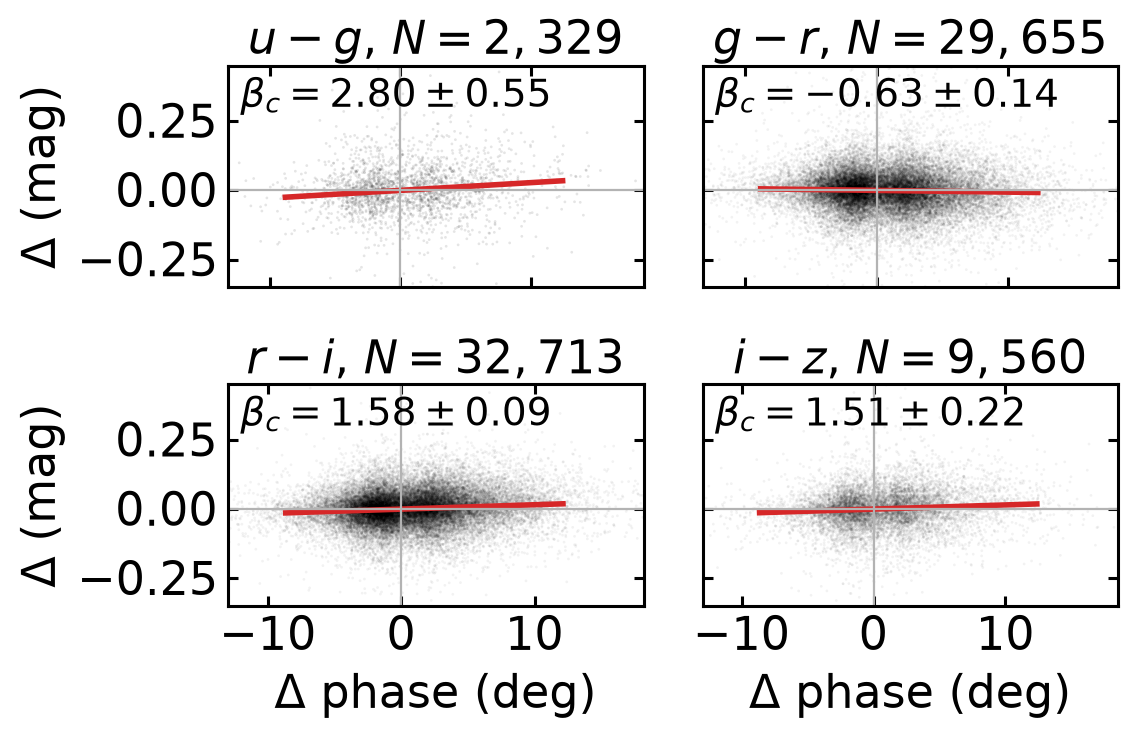}
\includegraphics[width=0.45\textwidth]{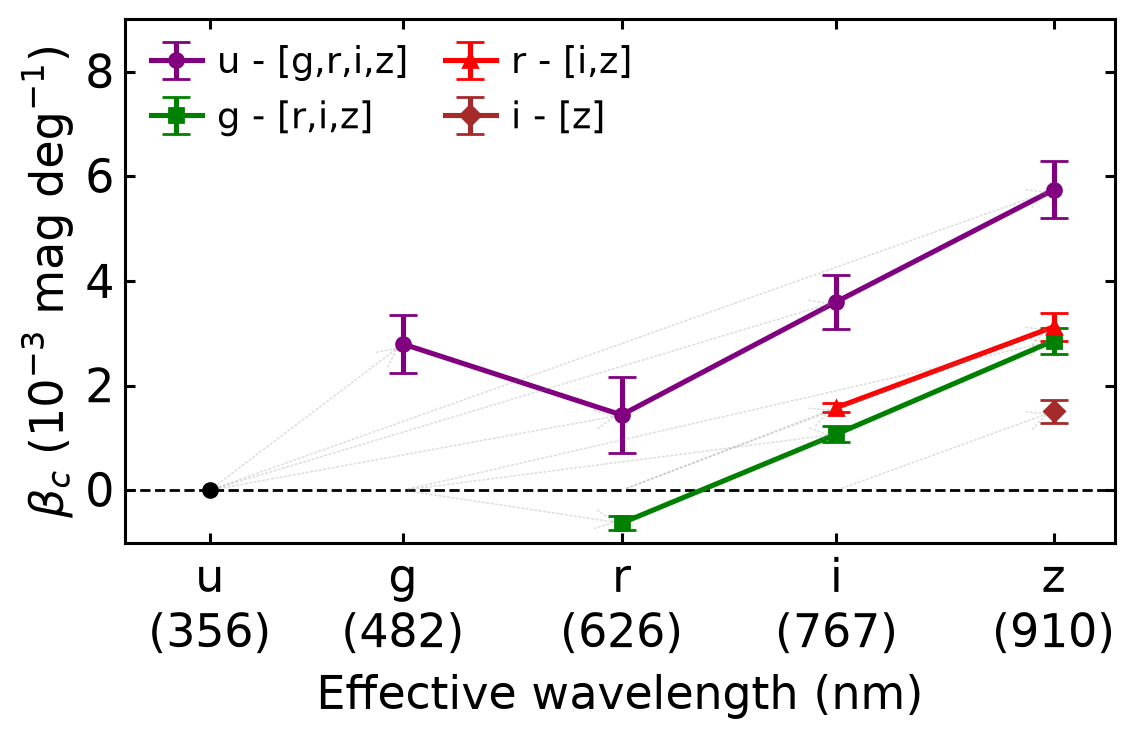}
\\
\includegraphics[width=0.45\textwidth]{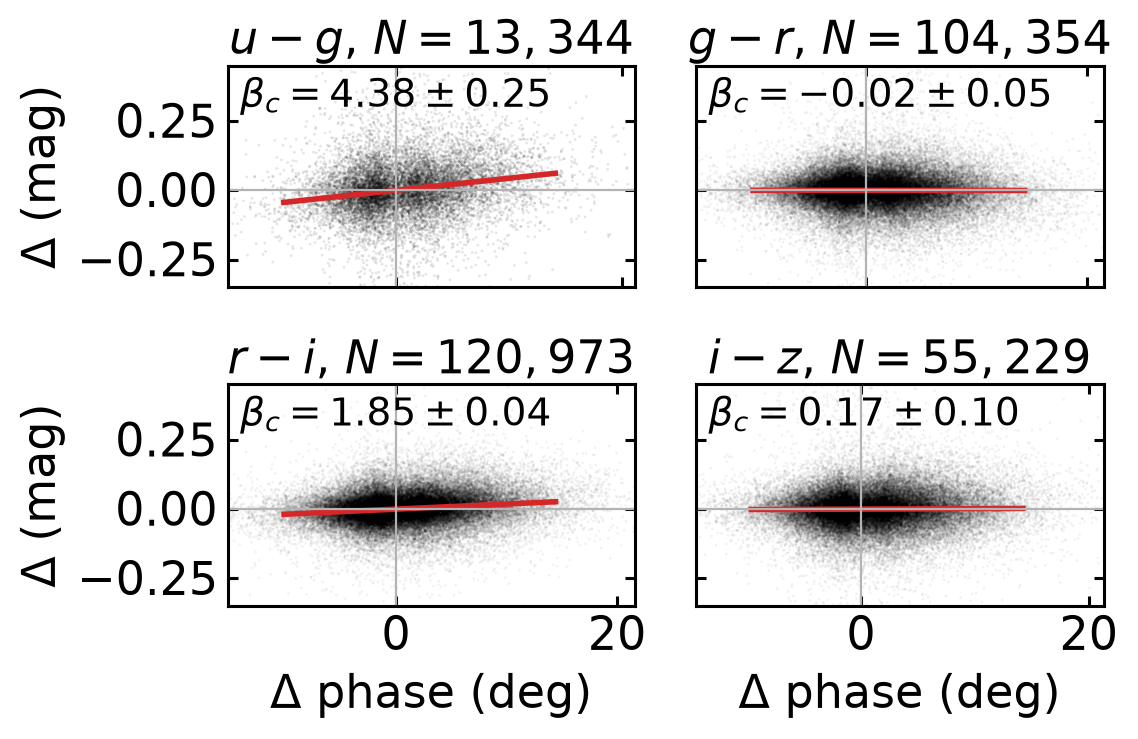}
\includegraphics[width=0.45\textwidth]{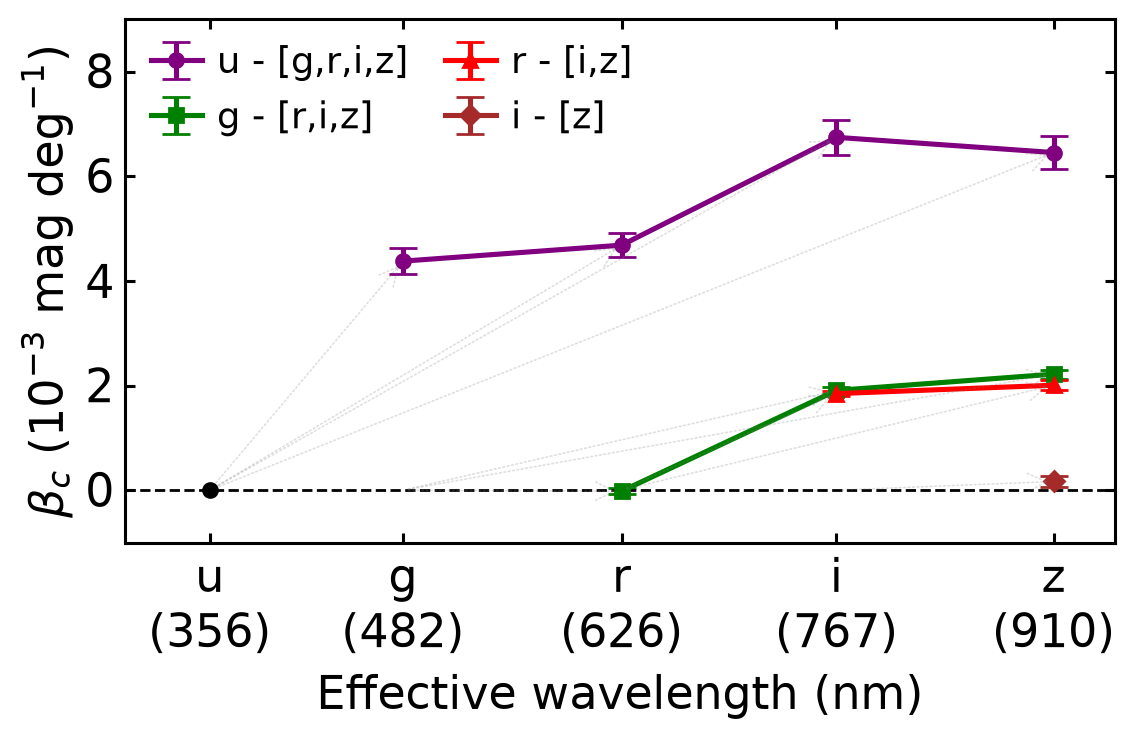}

\caption{
Phase-color slopes from SDSS epochs. The rows show the primitive (C, B, D; top), X (middle), and silicate (S, A, V, Q; bottom) groups.
\emph{Left column:} centered color residuals $c_{ij}-\bar{c}_j$ against centered phase angle $\alpha_{ij}-\bar{\alpha}_j$ for the four adjacent \sdss\ indices. Each point is one epoch color after removal of the per-asteroid weighted mean. The red line is the fixed-effect slope $\beta_c$, annotated in each panel in $10^{-3}$ mag deg$^{-1}$ with its bootstrap uncertainty.
\emph{Right column:} fitted slopes for all ten indices, each placed at the effective wavelength of its redder filter, with marker shape and color identifying the bluer one. Solid lines connect indices sharing a first filter. Gray dotted arrows span the wavelength baseline of each index, and the dashed horizontal line marks zero slope. The black point at \filtu\ is the origin of the \filtu-band arrows, not a measured slope. The three panels share the same vertical scale. Each slope is fitted independently, so the retained samples differ. Error bars are bootstrap uncertainties.
  }
\label{fig:phase_color_slopes}
\end{figure*}

For the individual S and C fits in Table~\ref{tab:phase_sc} we used the same class selection, photometric uncertainty limits, minimum phase span and weighting as in Sect.~\ref{sec:phase_color}, with SDSS epochs only. As a check within SDSS, we retained epochs with both bands from the same reduction. In \colorug\ the S slope remains steeper than the C slope in both DR17 and Stripe~82, although the subsets sample different objects and conditions.

\begin{table}[!htbp]
\centering
\caption{Phase slopes of the S and C complexes fitted to SDSS epochs, in millimagnitudes per degree.}\label{tab:phase_sc}
\begin{tabular}{lll}
\hline
Color & S & C \\
\hline
$u-g$ & $4.51 \pm 0.28$ & $0.84 \pm 0.46$ \\
$u-r$ & $4.72 \pm 0.29$ & $0.73 \pm 0.45$ \\
$u-i$ & $7.00 \pm 0.35$ & $2.17 \pm 0.45$ \\
$u-z$ & $6.78 \pm 0.30$ & $3.73 \pm 0.67$ \\
$g-r$ & $-0.06 \pm 0.06$ & $-0.52 \pm 0.11$ \\
$g-i$ & $1.90 \pm 0.06$ & $1.36 \pm 0.11$ \\
$g-z$ & $2.38 \pm 0.09$ & $3.41 \pm 0.21$ \\
$r-i$ & $1.90 \pm 0.04$ & $1.84 \pm 0.07$ \\
$r-z$ & $2.23 \pm 0.09$ & $3.52 \pm 0.15$ \\
$i-z$ & $0.36 \pm 0.09$ & $1.73 \pm 0.16$ \\
\hline
\end{tabular}

\tablefoot{Uncertainties are standard deviations of 300 asteroid bootstrap estimates.}
\end{table}

\section{Cross-validation against spectroscopic classifications}\label{sec:cross_validation}

\begin{figure}[!htbp]
  \centering
  \includegraphics[width=\columnwidth]{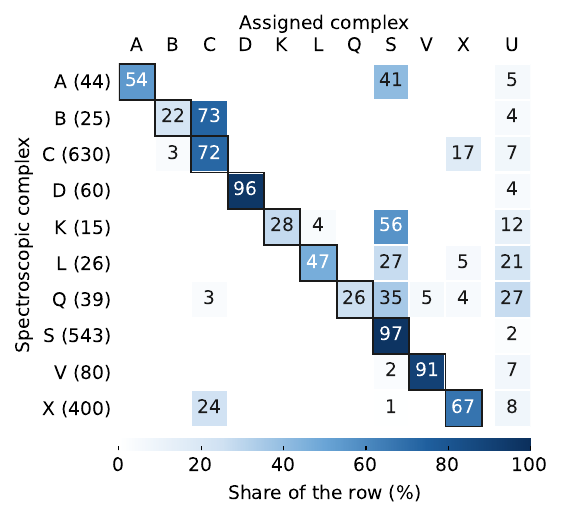}
  \caption{Single-complex assignments for held-out spectroscopically classified asteroids. Rows give the reference spectroscopic complex, with the number of asteroids in parentheses. Each cell gives the percentage of the row averaged over the 20 splits, rounded to an integer. Shares below 0.5\% are left blank. U includes all objects without an accepted single label. Framed cells are correct assignments.}
  \label{fig:spectroscopic_confusion}
\end{figure}

We divided the \trainingsamplesize asteroids of \Autoref{tab:complexes} into five folds stratified by spectroscopic complex. Each asteroid was classified once per split, with the model of \Autoref{sec:classification_method} fitted to the other four folds. We repeated the splits 20 times and applied the single-label acceptance rule of \Autoref{sec:rejection} with the observed colors, missing bands, and photometric uncertainties of each test asteroid. The confusion matrix in Fig.~\ref{fig:spectroscopic_confusion} and the precision and recall in Table~\ref{tab:spectroscopic_precision} therefore describe this selected sample. Pair labels and extrapolation to the faint catalog population were outside this test.

In each training fold we refitted the means, covariances, and class weights of all ten complexes as described in \Autoref{sec:training_sample} and \Autoref{sec:classification_method}. Applied to the whole sample, this procedure reproduces the parameters of the catalog model.

\begin{table}[!htbp]
  \centering
  \footnotesize
  \setlength{\tabcolsep}{2.5pt}
  \caption{Recall and precision in the curated spectroscopic sample.}
  \label{tab:spectroscopic_precision}
  \begin{tabular}{lrll}
\hline
 & Asteroids & Recall & Precision \\
\hline
A & 44 & 0.54 [0.40, 0.68] & 1.00 [1.00, 1.00] \\
B & 25 & 0.22 [0.08, 0.37] & 0.20 [0.07, 0.34] \\
C & 630 & 0.72 [0.69, 0.75] & 0.80 [0.76, 0.83] \\
D & 60 & 0.96 [0.91, 1.00] & 1.00 [1.00, 1.00] \\
K & 15 & 0.28 [0.07, 0.51] & 0.68 [0.27, 0.99] \\
L & 26 & 0.47 [0.29, 0.65] & 0.95 [0.83, 1.00] \\
Q & 39 & 0.26 [0.12, 0.40] & 0.90 [0.69, 1.00] \\
S & 543 & 0.97 [0.96, 0.99] & 0.91 [0.89, 0.93] \\
V & 80 & 0.91 [0.84, 0.96] & 0.97 [0.93, 1.00] \\
X & 400 & 0.67 [0.63, 0.72] & 0.71 [0.66, 0.75] \\
\hline
\end{tabular}

  \tablefoot{Recall is the fraction of all reference members assigned to the correct complex. Precision is the fraction of accepted assignments to that complex that agree with spectroscopy. Brackets give 95\% percentile intervals from 2,000 bootstrap resamples of whole asteroids, keeping all predictions of each asteroid together. When every observed assignment is correct the empirical interval collapses to unity.}
\end{table}

\end{appendix}

\end{document}